\documentclass[aps,prb,reprint,amsmath,amssymb,
floatfix]{revtex4-2}

\usepackage{graphicx}
\usepackage{bm}
\usepackage{hyperref}
\hypersetup{
    colorlinks=true,
    linkcolor=blue,
    citecolor=blue,
    urlcolor=blue
}

\graphicspath{{./}}
\hypersetup{pdftitle={Higher-order exceptional deficiency in isospectral cascades: General construction and feedback geometry},pdfauthor={Shangxuan Li, Xudong Zhang, Bin Guo}}
\newwrite\articleNumbers
\newcommand{\exportArticleNumber}[1]{%
  \ifcsname r@eq:#1\endcsname
    \immediate\write\articleNumbers{\string\ArticleNumber{#1}{\getrefnumber{eq:#1}}}%
  \fi}
\AtEndDocument{%
  \immediate\openout\articleNumbers=article-numbers.def
  \exportArticleNumber{fusion_crit}%
  \exportArticleNumber{Km_exact}%
  \exportArticleNumber{env_slope}%
  \exportArticleNumber{norm_prefactor}%
  \exportArticleNumber{radius_limits}%
  \exportArticleNumber{collision_poly}%
  \exportArticleNumber{independent_sec}%
  \exportArticleNumber{radius_matched}%
  \exportArticleNumber{cost_corner}%
  \exportArticleNumber{sim_noise_c}%
  \exportArticleNumber{cost_ratios}%
  \exportArticleNumber{finite_matched}%
  \exportArticleNumber{complex_matched}%
  \immediate\closeout\articleNumbers
}

\begin{document}

\title{Higher-order exceptional deficiency in isospectral cascades: General construction and feedback geometry}

\author{Shangxuan Li}
\affiliation{Department of Physics, Wuhan University of Technology, Wuhan 430070, China}
\author{Xudong Zhang}
\affiliation{Department of Physics, Wuhan University of Technology, Wuhan 430070, China}
\author{Ya Wen}
\affiliation{Department of Physics, Wuhan University of Technology, Wuhan 430070, China}
\author{Bin Guo}
\thanks{binguo@whut.edu.cn}
\affiliation{Department of Physics, Wuhan University of Technology, Wuhan 430070, China}

\date{\today}

\begin{abstract}
Two cascades can have the same number of coalescing modes at each energy yet respond very differently to the same weak link. We construct exceptional deficiency of arbitrary finite order in one-way cascades of layers with a common simple spectrum. We prove that one Jordan block forms at each energy if and only if every interface couples the corresponding resonant modes. Even Hermitian layers can meet this condition. For a weak return with nonzero loop projection, the number of layers traversed fixes both the number of split modes and the fractional power of the return amplitude. In alternating Hatano--Nelson chains, changing the forward connections at fixed coupling norms can leave this order intact while changing the leading splitting coefficient by a factor exponential in chain length. With uniform interlayer hopping, feedback between corresponding sites at even orders and mirror sites at odd orders preserves every amplification stage. One matched boundary link retains the same exponential rate. Stronger splitting can reduce the range of isolated resonances, and fixing the total site count can reverse the ordering of collision thresholds. Under independent static Gaussian fluctuations of equal variance in all matrix entries, the common susceptibility cancels from the leading differential spectral signal-to-noise ratio. For equal positive forward couplings, positive bias and matched distributed profiles, this linearized ratio is independent of chain length on simple real branches. On a simple nonreal branch, interference can cancel the first-order signal.
\end{abstract}

\maketitle
\raggedbottom
\setlength{\jot}{2pt}
\setlength{\dbltextfloatsep}{14pt plus 2pt minus 2pt}
\setlength{\abovedisplayskip}{5.9pt plus 2pt minus 2pt}
\setlength{\belowdisplayskip}{5.9pt plus 2pt minus 2pt}
\setlength{\abovedisplayshortskip}{0pt plus 2pt}
\setlength{\belowdisplayshortskip}{4pt plus 2pt minus 2pt}

\section{Introduction}
\label{sec:intro}
At an exceptional point (EP), eigenvalues and eigenvectors coalesce~\cite{heiss,ashida}. A generic weak perturbation of a second-order EP splits the eigenvalues in proportion to the square root of its strength~\cite{heiss}. Microwave experiments revealed the branch structure and chirality of EPs~\cite{dembowski,dembowski2}. In photonics, control of gain and loss~\cite{elganainy,ozdemir} enabled tests of EP sensing~\cite{wiersig2014} at second and third order~\cite{chen2017,hodaei2017}. The order counts how many modes coalesce at one energy~\cite{zhong2020}. In a lattice, the number of energies at which this happens also matters. A generalized reflection symmetry can enforce pairwise coalescence throughout a chain, and joining two such chains can produce groups of four~\cite{full}. A perturbation that couples the coalescing modes at many energies could then split a whole band of resonances.

Several routes to higher order are known. Unidirectional coupling can join defective subspaces~\cite{zhong2020,wiersig2022_hier}, and tensor sums can produce higher-order EPs in composite systems~\cite{composite25}. Coalescence across an entire band, termed exceptional deficiency (ED)~\cite{li2026_ed}, can also follow from lattice sum rules in square-root insulators~\cite{bid2026}. In a double chain at ED, second-order poles of the Green's function govern both steady-state and time-dependent response~\cite{lu2026gf}. The response to a perturbation depends on which links it changes~\cite{epgraph} and on the spatial profiles of the modes. The non-Hermitian skin effect (NHSE) concentrates many open-chain eigenstates near a boundary~\cite{yao2018,leeThomale}. In one dimension, point-gap winding~\cite{shen,gong,bergholtz} can connect this localization~\cite{okuma2020,zhangwind,okumaReview} to the spatial growth of Green functions~\cite{zirn,xue1}. Experiments have observed skin accumulation in nonreciprocal~\cite{helbig} and reciprocal~\cite{hofmann} circuits, photonic lattices~\cite{weidemann} and acoustic systems~\cite{zhangac}. A weak boundary link can induce a large spectral shift~\cite{guo}, a mechanism used in topological sensors~\cite{budich2020}. Coupling chains with opposite skin polarizations can also reorganize the spectrum at large sizes~\cite{li2020_cnhse}. The size of a spectral shift alone does not establish a gain in precision~\cite{wiersig2020_pr,wiersig2020}. Fluctuations in the measured observable also matter~\cite{langbein2018,chen2019_qfi}. In a Hatano--Nelson (HN) double chain, biasing the same reverse hopping as the signal changes the spectral response to weak noise from a square-root dependence at ED to a linear dependence away from ED~\cite{li2026_offed}. Operation away from an EP can also be combined with directional amplification~\cite{nhen}.

Successive doubling by reflection~\cite{full} and the hierarchical coupling of selected subspaces~\cite{zhong2020,wiersig2022_hier} leave three questions for a cascade of arbitrary order, including odd orders. First, stacking isospectral subsystems repeats each energy, yet an interface can couple one resonant pair and miss another. Which couplings leave just one eigenvector at each energy, and does fusion require directional amplification within the layers? Second, a return path can traverse all layers while missing the region of strongest amplification in some of them. How do its span and its endpoints determine the splitting and the feedback needed to reach a prescribed complex energy? Third, when the bias and signal act on different links, can the signal miss the very modes that the bias resolves? How does this affect the spectral signal-to-noise ratio (SNR)? In particular, does a gain inferred from separate signal and noise shifts persist when noise acts on a resonance already split by the signal?

We show that a weak return with nonzero loop projection splits one mode per layer traversed. The spatial path determines how strongly they split. In Sec.~\ref{sec:model} we derive a necessary and sufficient condition for fusion across a common simple spectrum in a one-way cascade. We construct interfaces that meet it at all energies and give a separate test for joining already fused cascades. We use alternating HN chains to compare two ways of transferring amplitude between layers at equal coupling norms. Both fuse the whole band, yet their leading splitting coefficients can differ exponentially in chain length. We then fix uniform interlayer hopping and vary the return path. Since only one eigenvector survives per energy at resonance, we detune the layers in Sec.~\ref{sec:openloop} to track mode mixing and intensity redistribution. Restoring resonance in Sec.~\ref{sec:reachability}, we identify which return sites preserve the gain of every layer. We derive the minimum feedback amplitude and its phase for a prescribed complex energy and show when one link retains the exponential gain of a distributed return. Section~\ref{sec:sensing} relates the splitting exponent to the span of the return path and spatial amplification to its geometry. We estimate when neighboring resonances overlap and show why the common susceptibility cancels from the differential spectral SNR for independent static Gaussian fluctuations of equal variance in all matrix entries. For equal positive forward couplings and positive bias, matching both distributed profiles to the terminal modes makes this linearized SNR independent of chain length on simple real branches. Interference can cancel the first-order signal on a nonreal branch. Section~\ref{sec:conclusions} outlines experimental tests of the parity dependence. Appendices~\ref{app:a}--\ref{app:c} give the proofs. The Supplemental Material~\cite{supporting} derives the transfer between detuned layers and examines finite-size collisions and the spectral response to disorder.

\section{Constructing higher-order exceptional deficiency}
\label{sec:model}

\begin{figure*}[t]
\centering
\includegraphics[width=\textwidth]{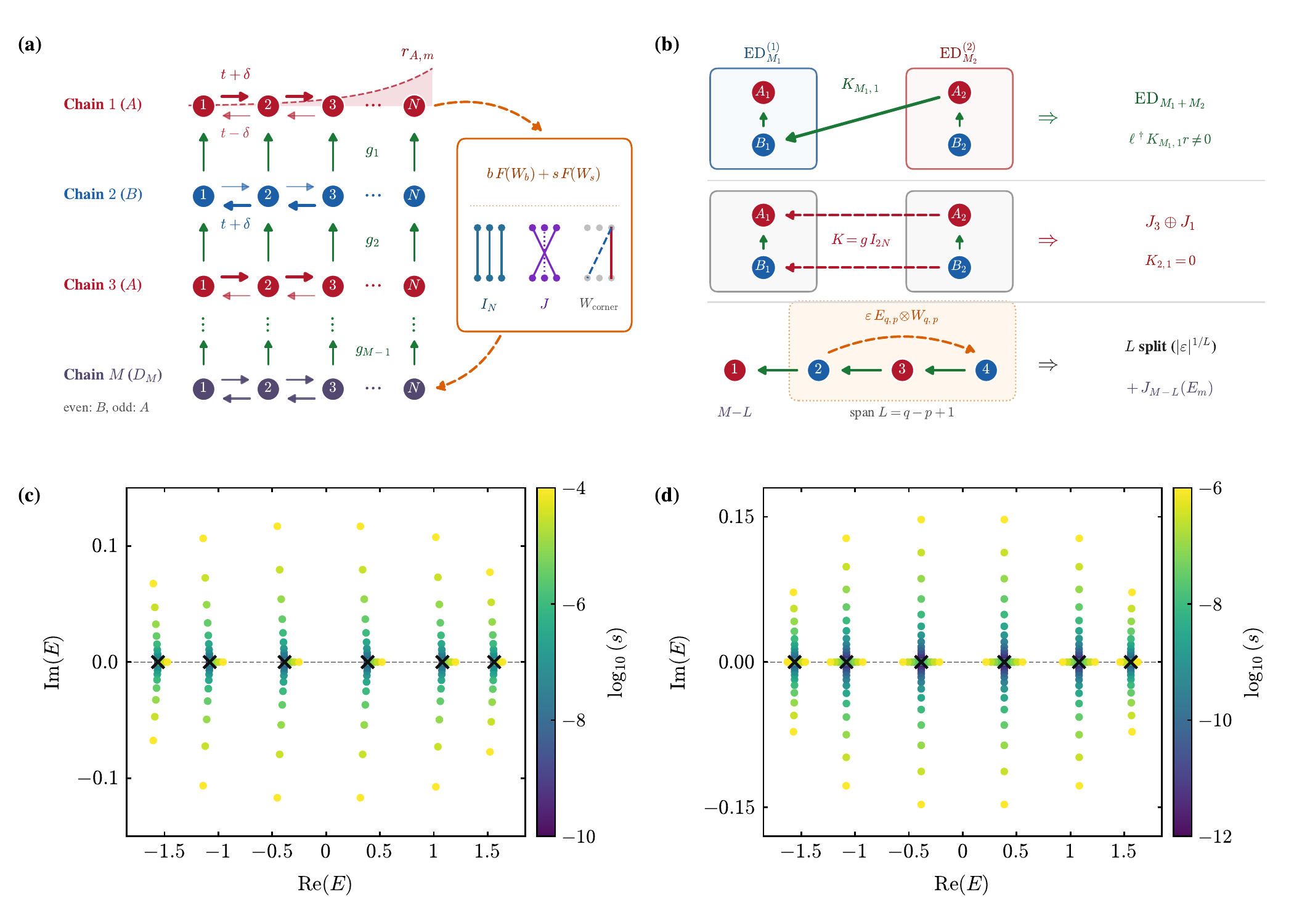}
\caption{Fusion and feedback in an alternating HN cascade. (a) The forward couplings point from chain $p+1$ to $p$. The dashed arrow terminates on the frame of the receiving layer. The return path from chain 1 to chain $M$ can act through $I_N$, inversion $J$, or a single matched link. Site indices on that link run from $N$ to $N$ for even $M$ and from $N$ to 1 for odd $M$. (b) A nonzero terminal projection fuses two cascades. An identity bridge between identical double chains gives $J_3\oplus J_1$. In the two double-chain sketches, subscripts on $A$ and $B$ identify subsystems. The numbered circles in the lower sketch identify layers of a single cascade. The reverse link spans layers 2 through 4. The splitting shown assumes a nonzero loop projection. (c),(d) Complex spectra for $M=3,4$, respectively, with $N=6$, $t=g=1$, $\delta=0.5$, $b=0$, and $W_s=I_N$. Crosses mark unperturbed energies. The adjacent square plots show $E-E_3$ at equal horizontal and vertical scales, with dotted rays at the leading Puiseux angles.}
\label{fig:1}
\end{figure*}

\subsection{A criterion for fusion across the spectrum}
\label{sec:model_ham}
Consider $M\ge2$ finite subsystems, each with $N$ modes and the same $N$ distinct eigenvalues $E_m$, which may be complex. We seek a cascade in which the $M$ copies of each $E_m$ share one eigenvector. We call this full-spectrum fusion of order $M$ ($\mathrm{ED}_M$). Different bare energies remain distinct.

We order amplitudes by layer. Interlayer hopping in $H_M$ runs only from $p+1$ to $p$. To distinguish formation from the response to a return path, let $\mathsf E_{q,p}$ be the layer matrix unit and $F(W)=\mathsf E_{M,1}\otimes W$. A bias $b$ and a signal $s$, both in energy units, act through dimensionless profiles $W_b$ and $W_s$,
\begin{equation}
 H(b,s)=H_M+bF(W_b)+sF(W_s).
 \label{eq:H_total}
\end{equation}

The return adds $bW_b+sW_s$ to block $(M,1)$. We first set $b=s=0$. A quantum realization of one-way transfer also requires reservoirs~\cite{gardiner,carmichael,metelmann}. Let $D_p$ be the Hamiltonian of layer $p$ and $T_p$ an arbitrary $N\times N$ coupling matrix from layer $p+1$ to $p$. In this basis the open cascade has the block form
\begin{equation}
H_M =
\begin{pmatrix}
D_1 & T_1 & 0 & \cdots & 0 \\
0 & D_2 & T_2 & \ddots & \vdots \\
\vdots & \ddots & \ddots & \ddots & 0 \\
0 & \cdots & 0 & D_{M-1} & T_{M-1} \\
0 & \cdots & \cdots & 0 & D_M
\end{pmatrix}.
\label{eq:HM_block}
\end{equation}

Triangularity gives each $E_m$ algebraic multiplicity $M$ for any $T_p$. The simple spectrum allows a common reference matrix $H_0$ and invertible maps $\mathsf S_p$ such that
\begin{equation}
 D_p=\mathsf S_p H_0\mathsf S_p^{-1},
 \label{eq:chain_similarity}
\end{equation}
where one can take $H_0=\mathrm{diag}(E_1,\ldots,E_N)$ and use the eigenvectors of $D_p$ as columns of $\mathsf S_p$. The layers need not share eigenvectors or a spatial symmetry.

Let $r_{D_p,m}$ and $\ell_{D_p,m}^\dagger$ be right and left eigenvectors with $\|r_{D_p,m}\|_2=1$ and $\ell_{D_p,m}^\dagger r_{D_p,n}=\delta_{mn}$. The transfer amplitude between resonant modes is $\chi_{p,m}=\ell_{D_p,m}^\dagger T_p r_{D_{p+1},m}$. With $J_\ell(E)$ a Jordan block of size $\ell$ and $\sim$ denoting similarity, we obtain
\begin{equation}
\begin{gathered}
 H_M\sim\bigoplus_{m=1}^{N}J_M(E_m)\\
 \Longleftrightarrow\quad
 \prod_{p=1}^{M-1}\chi_{p,m}\ne0
 \quad\text{for every }m .
\end{gathered}
\label{eq:fusion_crit}
\end{equation}

To prove both directions, fix $E_m$. Each layer resolvent $(zI_N-D_p)^{-1}$ has a simple pole with residue $r_{D_p,m}\ell_{D_p,m}^\dagger$. Only block $(1,M)$ of $(zI_{MN}-H_M)^{-1}$ samples all $M$ layer resolvents, so only this block can have a pole of order $M$. Multiplying the residues with the intervening $T_p$ gives the coefficient of $(z-E_m)^{-M}$ as $(\prod_p\chi_{p,m})r_{D_1,m}\ell_{D_M,m}^\dagger$ [Appendix~\ref{app:a2}]. In Jordan form a block of size $k$ contributes powers up to $(z-E_m)^{-k}$, so the pole order equals the largest block size. Since the total multiplicity is $M$, a nonzero coefficient forces one block of size $M$ and a vanishing coefficient excludes it. Applying this argument at each energy proves Eq.~\eqref{eq:fusion_crit}.

For two layers, the factor $\chi_{1,m}$ is the resonant matrix element that gives the double pole in the ED Green's function~\cite{lu2026gf}. Equation~\eqref{eq:fusion_crit} tracks this transfer through every interface at once. A single missed resonance breaks the sequence at that energy, even if the interface transmits all other modes.

One explicit construction takes $T_p=g_p\mathsf S_p\mathsf S_{p+1}^{-1}$ with $g_p\ne0$. In the common basis $\mathsf S_p^{-1}T_p\mathsf S_{p+1}=g_p I_N$, so the cascade transfers every mode. The basis changes need not be unitary. The physical links may therefore be dense or require large amplitudes. Even a diagonal interface can be costly, as the HN example below illustrates.

For a prescribed set of allowed links with independently adjustable amplitudes, full fusion is possible exactly when every resonant pair has at least one allowed link with nonzero projection (Appendix~\ref{app:a1}). Even an invertible interface can fail. Between two identical diagonal layers with two distinct energies, a swap of the two modes has zero resonant projections. Conversely, a single link per interface can suffice if neither contact lies at a node of the corresponding receiving left or sending right mode. For instance, an end contact on a uniform reciprocal open chain reaches every mode, but its weakest projection falls as the inverse cube of the chain length (Supplemental Sec.~S1). A small projection preserves the Jordan order while limiting the amplitude transmitted at that resonance.

The criterion assumes a common simple spectrum and one-way transfer between successive layers. Intralayer degeneracies require a subspace analysis. Detuning or a return path can change the multiplicities. The layers themselves may be Hermitian. In that case the directed couplings make the full system non-Hermitian.

\subsection{Analytic realization in Hatano--Nelson chains}
\label{sec:model_ed}
We now ask when the local choice $T_p=g_p I_N$ works in the physical site basis [Fig.~\ref{fig:1}(a)]. Set $g_{\rm tot}=\prod_{p=1}^{M-1}g_p$, with $g_p=g$ for identical forward couplings. In the alternating cascade $D_{2k-1}=H_A$ and $D_{2k}=H_B=H_A^T$. The only nonzero entries of $H_A$ are $(H_A)_{n+1,n}=t+\delta$ and $(H_A)_{n,n+1}=t-\delta$, with $t>|\delta|$. This asymmetry acts as an imaginary vector potential~\cite{hatano1996,hatano97}. The co-directional control $H_M^{\rm same}$ uses only $A$ chains.

Under open boundary conditions (OBC), choose $H_0$ in Eq.~\eqref{eq:chain_similarity} as the reciprocal chain with zero diagonal and hopping $t_{\rm eff}=\sqrt{t^2-\delta^2}$. Set $e^\xi=\sqrt{(t+\delta)/(t-\delta)}$ and $S_{jj}=e^{\xi[j-(N+1)/2]}$. Then $\mathsf S_p=S$ on $A$ and $\mathsf S_p=S^{-1}$ on $B$. Site reversal $J_{ij}=\delta_{i,N+1-j}$ obeys $JSJ=S^{-1}$. For $0<\delta<t$, right eigenstates concentrate near $j=N$ on $A$ and $j=1$ on $B$. We use this convention for directional statements. Changing the sign of $\delta$ exchanges the ends. With these basis choices the construction of Sec.~\ref{sec:model_ham} gives $T_p=g_p S^{\pm2}$, whose operator norm is $|g_p|e^{(N-1)|\xi|}$. The uniform interface used here has norm $|g_p|$ for all $N$.

The standing waves $(\phi_m)_j=\sqrt{2/(N+1)}\sin(jq_m)$ with $q_m=m\pi/(N+1)$ fix the phases and give $E_m=2t_{\rm eff}\cos q_m$. Thus $r_{D_p,m}=\mathsf S_p\phi_m/\|\mathsf S_p\phi_m\|_2$ and $\ell_{D_p,m}^\dagger=\|\mathsf S_p\phi_m\|_2\phi_m^T\mathsf S_p^{-1}$. The single-chain Petermann factor $K_m=\|\ell_{D_p,m}\|_2^2$ measures the nonorthogonality responsible for excess noise in lasers~\cite{petermann2,siegman} and microresonators~\cite{schomerus}. Split branches near an EP have their own, potentially divergent factors~\cite{wiersig2023}.

Here $\chi_{p,m}=g_p c_{p,m}$ with $c_{p,m}=\ell_{D_p,m}^\dagger r_{D_{p+1},m}$. We use $A,B$ in place of $H_A,H_B$ on the modes. Co-directional chains have $c_{p,m}=1$. Alternating interfaces sample $a_m=\ell_{A,m}^\dagger r_{B,m}$ and $b_m=\ell_{B,m}^\dagger r_{A,m}$ in turn, starting with $a_m$. For $X=(N+1)\xi$, Eq.~\eqref{eq:chain_similarity} gives
\begin{equation}
 \sqrt{K_m(N,\xi)}=a_m=b_m=\frac{\sinh X}{X}\,\mathcal F(q_m,\xi),
 \label{eq:Km_exact}
\end{equation}
where $\mathcal F(q,\xi)=\xi\coth\xi/(1+\sinh^2\xi/\sin^2q)$, with the $\xi=0$ limit taken by continuity. Reflection gives $K_m\ge1$ (Appendix~\ref{app:a1}). Thus Eq.~\eqref{eq:fusion_crit} holds for all nonzero $g_p$, finite $M\ge2$, $N\ge1$, and $|\delta|<t$. At $\delta=0$ fusion persists with $K_m=1$ even though skin amplification disappears.

The magnitude of the transfer still matters. A mode that accumulates at one edge can enter the next layer at the start or at the end of its preferred direction of propagation. Connecting mirror sites instead of corresponding sites at every forward interface preserves the operator and Frobenius norms and the Jordan order, but removes the skin enhancement from each forward projection (Appendix~\ref{app:equal_norm}). In the HN examples below we keep the forward interfaces local and use the return to select the path.

The bias fixes the reference spectrum. The signal can probe another part of the same eigenmode even at equal profile norms. With $e_j$ a site basis vector, the profiles can independently select $I_N$, inversion $J$, a local link $e_{j_0}e_{j_0}^T$, or a corner $W_{\rm corner}$. For $M=2$ and $W_b=W_s=I_N$ they tune the same reverse hopping~\cite{li2026_offed}. The simple-spectrum control at $M=1$ uses $g_{\rm tot}=1$ and $F(I_N)=I_N$.

\begin{figure*}[t]
\centering
\includegraphics[width=\textwidth]{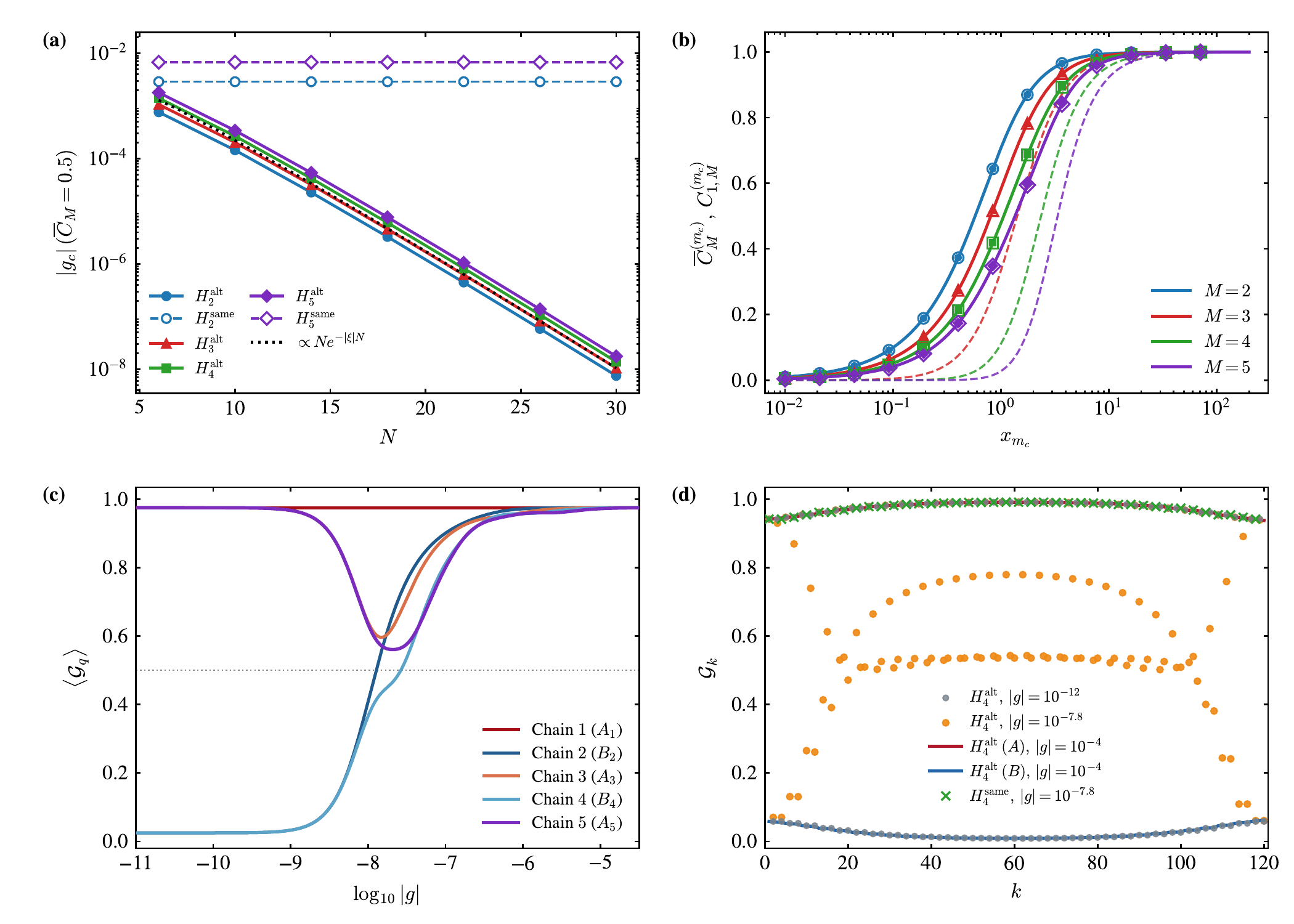}
\caption{Detuned HN cascades at $t=1$, $\delta=0.5$, and $\Delta=0.005$. (a) Full-band threshold $\overline C_M=0.5$. The dotted guide is $a g_{\rm ref}$ at even $N$, with $a$ fixed by the alternating $M=3$, $N=30$ point. (b) Overlaps at $m_c=N/2$ for even $N$. Solid and dashed lines give the resonant predictions for the pair average and end-to-end overlap, respectively. Open and filled symbols show the full-cascade pair averages for $N=16$ and 30. Crosses show end-to-end data for $N=30$, $M>2$. The two measures coincide for $M=2$. (c) Mean centroid by layer of origin for $M=5$, $N=30$. (d) Centroids for the 120 states at $M=4$, $N=30$, ordered by increasing shifted energy. Reflected states are paired by $(q,m)$. For clarity, the co-directional reference shows every third state.}
\label{fig:2}
\end{figure*}

\subsection{Joining fused cascades and probing their order}
\label{sec:bridge}
The simple-layer proof does not apply directly to defective building blocks. Instead, we apply hierarchical EP construction~\cite{zhong2020,wiersig2022_hier} at each energy. Let two fused isospectral cascades have $M_a$ layers with blocks $D_p^{(a)}$ ($a=1,2$). A bridge $K$ from cascade 2 to 1 with $N\times N$ blocks $K_{p,q}$ fuses them at $E_m$ precisely when
\begin{equation}
\ell_{D_{M_1}^{(1)},m}^\dagger K_{M_1,1} r_{D_1^{(2)},m} \neq 0.
\label{eq:bridge_fusion}
\end{equation}

Only the terminal subblock enters because the ordinary left and right modes of the two fused cascades live on their respective terminal layers (Appendix~\ref{app:a1}). An identity bridge $gI_{2N}$ with $g\ne0$ between identical double chains has $K_{2,1}=0$ and gives $J_3\oplus J_1$ at each energy, realizing the tensor-sum structure of Ref.~\cite{composite25} throughout the band. A bridge from subsystem 2 to subsystem 1 ($A_2\to B_1$) with nonzero projections gives $\mathrm{ED}_4$ [Fig.~\ref{fig:1}(b) and Appendix~\ref{app:a1}].

For the cascade in Eq.~\eqref{eq:HM_block}, the perturbed link controls the splitting~\cite{epgraph,graph}. A weak return $\varepsilon$ from layer $p$ to $q$ spans $L=q-p+1$ layers. For nonzero loop projection, $L$ roots split as $|\varepsilon|^{1/L}$ and any remaining roots form one block $J_{M-L}(E_m)$ (Appendix~\ref{app:a2}). For a single return, the full order requires $p=1$, $q=M$ and a nonzero terminal projection. In Fig.~\ref{fig:1}(c,d), positive uniform signals give one real branch at order three and two at order four. The leading angular spacings are $120^\circ$ and $90^\circ$, respectively.

For the alternating HN realization at zero feedback, the sole right eigenvector at $E_m$ is $(r_{A,m},0,\ldots,0)^T$. A generalized eigenvector of rank $p$ reaches layer $p$ because each resonant interface contributes one pole to the propagation back to layer 1 (Appendix~\ref{app:a2}).

\section{Detuned overlaps and spatial profiles}
\label{sec:openloop}

From here on we specialize to the HN chains with $T_p=g_p I_N$. At exact resonance the coalesced eigenvector has support only on the receiving layer. A small detuning between layers resolves the states that approach it, allowing us to follow the redistribution of their intensity in Fig.~\ref{fig:2}.

Let $\psi_{q,m}$ be the Euclidean-normalized right eigenvector of the entire cascade originating in mode $m$ of layer $q$. For two such states define $C_{p,q}^{(m)}=|\langle\psi_{p,m}|\psi_{q,m}\rangle|$.
We average the pair overlap $\overline C_M^{(m)}=2\sum_{p<q}C_{p,q}^{(m)}/[M(M-1)]$ over the band,
\begin{equation}
 \overline C_M=\frac1N\sum_m\overline C_M^{(m)} .
 \label{eq:Cbar_def}
\end{equation}

The end-to-end average $C_{1,M}=N^{-1}\sum_m C_{1,M}^{(m)}$ coincides with $\overline C_M$ for $M=2$, recovering the double-chain measure $C$.

Shifting layer $p$ by $\zeta_p=[p-(M+1)/2]\Delta$ fixes $E_{p,m}=E_m+\zeta_p$ for every $g$ by triangularity. For the parameters in Fig.~\ref{fig:2}, $|g_c|$ marks the crossover $\overline C_M=0.5$. For identical chains gauge cancellation makes $|g_c|$ independent of $N$. In the alternating cascade the central overlap at $m_c=N/2$ (even $N$) sets the scale
\begin{equation}
g_{\rm ref}(N)=\frac{|\Delta|}{\sqrt{K_{m_c}(N)}}\propto |\Delta|N e^{-|\xi|N}.
\label{eq:gc_scaling}
\end{equation}

The large-$N$ scaling follows from Eq.~\eqref{eq:Km_exact} at fixed $\xi\ne0$. The guide in Fig.~\ref{fig:2}(a) follows the full-band crossover over the lengths shown. At $N=30$, alternating the chains lowers $|g_c|$ by about 5.6 decades for both $M=2$ and 5.

For $N\ge2$, let $d_m=\min_{n\ne m}|E_m-E_n|$ be the nearest bare spacing.
For $(M-1)|\Delta|\ll d_{m_c}$ and dominant resonant poles, define $x_{m_c}=|g|\sqrt{K_{m_c}(N)}/|\Delta|$. For a central mode originating on layer $q$ we obtain the relative layer magnitudes
\begin{equation}
 v_p^{(q)}=\frac{x_{m_c}^{q-p}}{(q-p)!},
 \label{eq:layer_amplitudes}
\end{equation}
for $1\le p\le q$, with $v_p^{(q)}=0$ for $p>q$.
Each resonant step from layer $p+1$ to $p$ contributes $|g|\sqrt{K_m}/[(q-p)|\Delta|]$. At fixed $m=m_c$, the two states have the same spatial profile on each shared layer in this approximation. Their overlap is the normalized scalar product of the layer amplitudes (Supplemental Sec.~S1). The resulting layer profiles describe both overlaps in Fig.~\ref{fig:2}(b) to within $0.011$ in absolute value over the range shown. For $M>2$, adjacent layers mix at $x_{m_c}\sim1$, but the end-to-end amplitude starts as $x_{m_c}^{M-1}/(M-1)!$. The ratio $v_1^{(M)}/v_2^{(M)}=x_{m_c}/(M-1)$ reaches unity only at $x_{m_c}=M-1$. Even at near-unit overlap the terminal levels remain separated by $(M-1)|\Delta|$.

Off-resonant transfer can become important near the band edges. The resonant contribution is governed by $x_m=|g|\sqrt{K_m}/|\Delta|$ (Supplemental Sec.~S1). Near a band edge, the gap shrinks as $N^{-2}$ and the resonant standing wave has little weight at the boundary. At $N=30$ the relative overlap $\max_{n\ne m}|\ell_{D_p,n}^{\dagger}r_{D_{p+1},m}|/|c_{p,m}|$ rises from $0.99$ at $m=15$ to $15.5$ at $m=1$. This ratio measures the intermode coupling before the energy denominators enter. For $M=5$ the total detuning $4|\Delta|$ is about $0.11$ of the central gap but $0.75$ of the first edge gap at this length. Equation~\eqref{eq:gc_scaling} thus provides a guide to the full-band crossover in Fig.~\ref{fig:2}(a). At fixed detuning the approach to resonance is nonuniform across the band as $N$ grows.

Where do the states accumulate? To track right-state intensity separately from the left--right product~\cite{hatano98}, we use the same longitudinal coordinate on every layer. For normalized $\psi_k$ and $N\ge2$ its centroid is
\begin{equation}
 \mathcal G(\psi_k)=\frac{1}{N-1}\sum_{p=1}^M\sum_{j=1}^N
 (j-1)|\psi_{k;p,j}|^2 .
 \label{eq:G_unbiased}
\end{equation}

The endpoints are 0 and 1, so $\mathcal G((I_M\otimes J)\psi)=1-\mathcal G(\psi)$. Both extended and bilocalized symmetric states give $1/2$, requiring a density or participation measure to distinguish them.

Figure~\ref{fig:2}(c) shows the mean
$\langle\mathcal G_q\rangle=N^{-1}\sum_m\mathcal G(\psi_{q,m})$
for each layer of origin at $M=5$ and $N=30$.
At weak coupling the averages are near $0.975$ on $A$ and $0.025$ on $B$. As $|g|$ grows, the $B$ averages rise throughout the range shown, though individual modes can reverse. States originating on $A_3$ and $A_5$ first gain weight on intervening left-localized layers. Their means dip to $0.596$ and $0.561$ before $A_1$ dominates. The longer path from $A_5$ delays and deepens the dip, absent at $M=2$. These are stationary profiles at distinct detuned energies.

At $|g|=10^{-7.8}$ alternating chains already redistribute bulk states [Fig.~\ref{fig:2}(d)]. Co-directional chains retain each centroid because all occupied layers share a spatial profile. At $|g|=10^{-4}$ the receiving layer, labeled $(A)$ or $(B)$, controls localization. Exchanging $A$ and $B$ reflects each state, so paired centroids sum to unity [Eq.~\eqref{eq:G_unbiased}].

\section{Target-point reachability and feedback parity}
\label{sec:reachability}

\begin{figure*}[t]
\centering
\includegraphics[width=\textwidth]{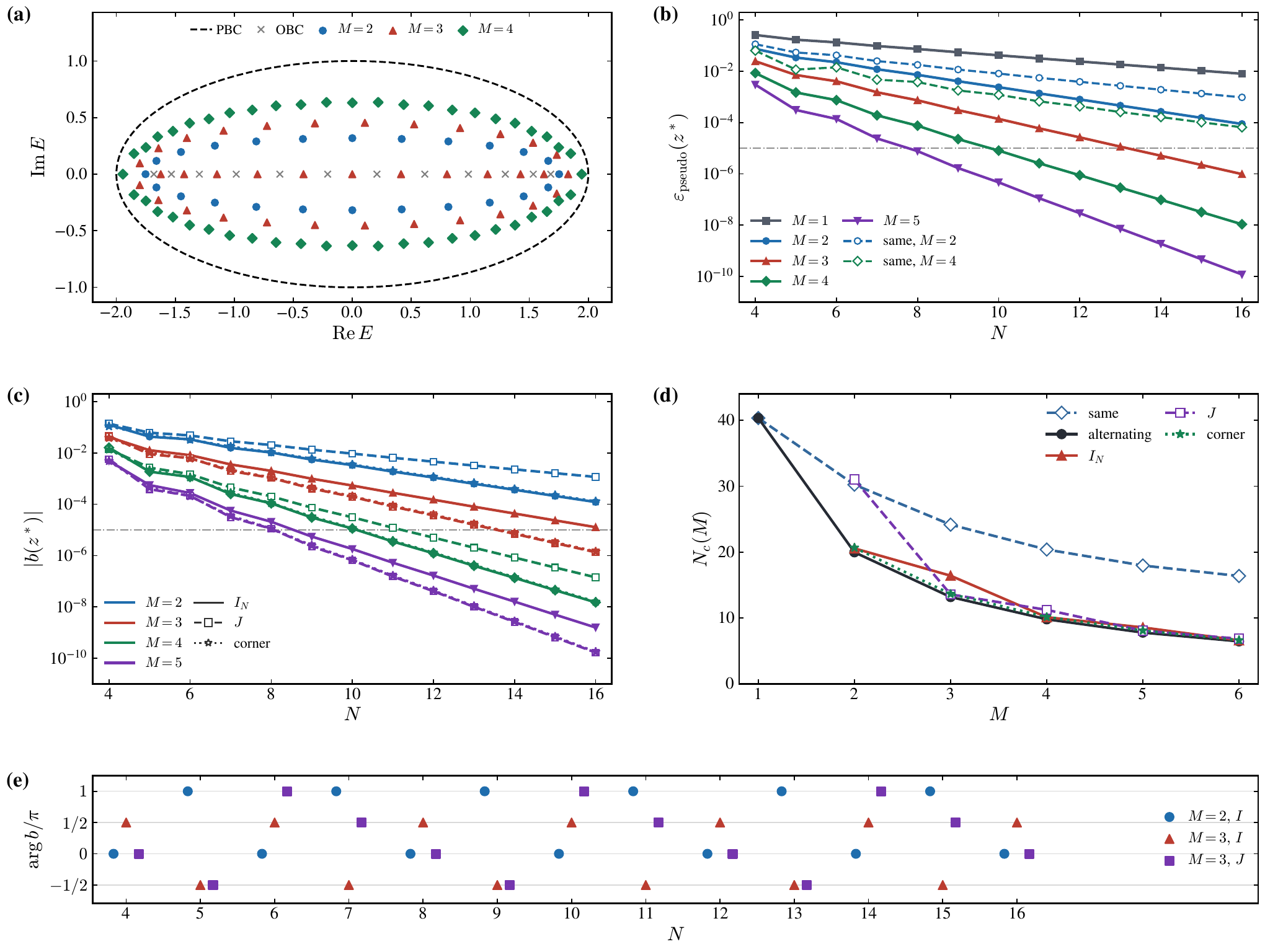}
\caption{Feedback at $t=g=1$, $\delta=0.5$. (a) Spectra at $N=12$, $W=I_N$, $b=10^{-4}$, with single-chain PBC and OBC references. In (b)--(e), $\kappa_*=\xi/2$ ($z^*\simeq0.482i$). (b) Minimum unstructured complex perturbation norm for alternating (solid) and co-directional (dashed) chains. (c) Minimum $|b|$ for a prescribed return profile and freely adjustable complex phase. Colors give $M$ and line styles distinguish identity, inversion, and the matched corner. (d) Crossing lengths at the budget $10^{-5}$ marked in (b,c). $N_c$ denotes the continuous crossing. A physical chain requires an integer number of sites (Supplemental Sec.~S2). Both architecture curves use unstructured perturbations. (e) Feedback phase at the minimum amplitude required to reach $z^*$. Uniform feedback gives a two-site cycle at $M=2,3$, while inversion feedback gives a four-site cycle at $M=3$. Markers are offset horizontally for visibility.}
\label{fig:3}
\end{figure*}
The alternating HN layers have opposite directions of skin accumulation. This spatial structure supplies a feedback selection rule beyond the fusion criterion. We restore resonance and close the cascade with $s=0$ and $W_b=W$. Boundary sensitivity can produce anomalous modes~\cite{lee} and motivates biorthogonal~\cite{kunst}, Green-function~\cite{borgnia} and transfer-matrix~\cite{kunst2} descriptions. In Fig.~\ref{fig:3}(a), raising $M$ from 2 to 4 spreads the spectrum farther into the single-chain periodic-boundary-condition (PBC) ellipse $\mathcal C_{\rm PBC}$, $z=2t\cos k-2i\delta\sin k$ for real $k$. The coupled spectrum can also extend beyond it.

With $g_{\rm tot}>0$ a weak uniform return gives $(E-E_m)^M\simeq b\,g_{\rm tot}K_m^{\lfloor M/2\rfloor}$ (Sec.~\ref{sec:sens_puiseux}). As $b\to0^+$ each level yields two real branches for even $M$ and one for odd $M$. At the plotted bias only the two outer real branches survive at $M=2,4$. At $M=3$ all twelve real branches persist beyond the half-spacing estimate $2.78\times10^{-7}$ because no collision occurs up to $b=10^{-4}$ (Supplemental Sec.~S2).

For real hopping and feedback amplitudes, complex conjugation pairs $E$ with $\overline E$ at every order. Only for even $M$ does uniform feedback change sign with the open cascade under sublattice symmetry~\cite{kawabata}, pairing $E$ with $-E$ [Eq.~\eqref{eq:sublattice_action}].

Weak links~\cite{terminal23} and hybridization~\cite{hybrid22} can induce size-dependent spectral transitions. In Fig.~\ref{fig:3}(b)--(e) we ask how little perturbation places an eigenvalue at a prescribed energy. With uniform damping $-i\Gamma I_{MN}$, stability requires all unshifted $\mathrm{Im}\,E_j<\Gamma$. The first instability can occur anywhere along that boundary~\cite{hinrichsen,byers2}.

Fix $z^*=2it_{\rm eff}\sinh\kappa_*$ with $0<\kappa_*<\xi$ and
$\Gamma=\mathrm{Im}\,z^*$. The star marks the prescribed target. Let $\sigma_{\min}$ denote the smallest singular value. For arbitrary complex perturbations,
the stability radius and the least operator norm needed to place
an eigenvalue at $z^*$ are~\cite{trefethen,trefethen2005}
\begin{align}
 \varepsilon_{\rm stab}(\Gamma)&=\inf_{x\in\mathbb R}
 \sigma_{\min}\bigl((x+i\Gamma)I_{MN}-H_M\bigr),
 \label{eq:stability_radius}\\
 \varepsilon_{\rm pseudo}(z^*)&=\sigma_{\min}(z^*I_{MN}-H_M).
 \label{eq:target_radius}
\end{align}

A rank-one perturbation constructed from the singular vectors attains the pointwise minimum, so $\varepsilon_{\rm stab}\le\varepsilon_{\rm pseudo}$ by taking $x=0$. Restricting the perturbation changes the optimization~\cite{structured}. Here the allowed return is $bF(W)$.

Nonnormal Toeplitz matrices can have large resolvents away from their spectra~\cite{reichel}, an effect enhanced by skin localization~\cite{okuma4}. We resolve the propagation between terminal layers directly.
Write $G_D(z)=(zI_N-D)^{-1}$ for a single-chain resolvent away
from its spectrum. We use $G_A,G_B,G_0$ for $D=H_A,H_B,H_0$,
respectively, $\rho$ for spectral radius, and $\|\cdot\|_2$ for
the Euclidean norm or its induced matrix norm.
Unless marked $\mathrm{same}$, the results below refer to the alternating cascade starting with $A$. Let $G_M(z)=(zI_{MN}-H_M)^{-1}$ and write its $N\times N$ blocks as $G_{p,q}(z)=[G_M(z)]_{p,q}$. For $T_p=g_p I_N$, block inversion gives [Eq.~\eqref{eq:block_resolvent}]
\begin{equation}
 G_{1,M}(z)=g_{\rm tot}G_{D_1}(z)\cdots G_{D_M}(z).
 \label{eq:resolvent}
\end{equation}

For $z^*\notin\{E_m\}$ the target condition from Eq.~\eqref{eq:closed_loop}\nopagebreak[4]
\begin{equation}
 \det[I_N-bG_{1,M}(z^*)W]=0
 \label{eq:target_secular}
\end{equation}
has solutions $b=1/\lambda$ for the nonzero eigenvalues $\lambda$ of $G_{1,M}(z^*)W$. If none exist the target is unreachable. For freely adjustable phase let $b(z^*)$ be a minimum-modulus solution. Several phases may attain this minimum.

For $M=4,N=6$ in Fig.~\ref{fig:3}, the unrestricted minimum at $\mathrm{Re}\,z\simeq\pm0.34$ gives $\varepsilon_{\rm stab}\simeq0.80\varepsilon_{\rm pseudo}$. Along the distinct path $W=I_N$, $b>0$, a root reaches $z^*$ at $b\simeq1.16\times10^{-3}$ when another already has $\mathrm{Im}\,E\simeq0.507>\Gamma\simeq0.482$. Instability therefore precedes target attainment on this path too.

Write $z=2t_{\rm eff}\cosh(\kappa_0+iq)$ with $\kappa_0>0$ off the bare band and let
$\xi_{\rm eff}(z)=\xi-\kappa_0$. Along $\mathrm{Im}\,z=\Gamma$,
$\kappa_0$ is smallest at $z^*$ (Appendix~\ref{app:b1}).
Thus $\xi_{\rm eff}$ is maximal at $q=\pi/2$.
At $t=g=1$, $\delta=0.5$ and $\kappa_*=\xi/2$, the unstructured ratio
$\varepsilon_{\rm stab}(\Gamma)/\varepsilon_{\rm pseudo}(z^*)$
exceeds $0.996$ at $N=10$ for $M=2,3,4$. The finite damping
margin reduces the skin exponent to $\xi-\kappa_*$. The limit here keeps $\Gamma>0$ fixed as $N$ grows. A coupling that tends to zero with size can probe a different crossover, as in the critical NHSE~\cite{yokoSize}.

As in parametric chains with chiral transport~\cite{mcdonald18} or topological amplification~\cite{porras}, directional gain depends on frequency~\cite{wangxue,topoj}. Here its direction reverses between layers.
At fixed $M$, $g_p$, and $z$ with $0<\kappa_0<\xi$, the interior
gauge factors in Eq.~\eqref{eq:resolvent} cancel for
co-directional chains. For alternating chains, they combine
into $S^{\pm2}$ at successive interfaces by
Eq.~\eqref{eq:chain_similarity}. This gives
\begin{align}
 \|G_M^{\rm same}(z)\|_2&\asymp |g_{\rm tot}|N^{M-1}e^{\xi_{\rm eff}(z)N},
 \label{eq:norm_same}\\
 \|G_M^{\rm alt}(z)\|_2&\sim |g_{\rm tot}|C_M e^{M\xi_{\rm eff}(z)N}.
 \label{eq:norm_alt}
\end{align}

Here $\asymp$ denotes a ratio bounded above and below by positive constants independent of $N$, and $\sim$ a ratio tending to one. The prefactor $C_M$ is given in Eq.~\eqref{eq:norm_prefactor}. Since $\varepsilon_{\rm pseudo}(z^*)=1/\|G_M(z^*)\|_2$, the alternating cascade retains all $M$ exponential stages at either parity [Fig.~\ref{fig:3}(b)]. For small budget $\varepsilon_0$ at fixed $M,g_p,z^*$, Eq.~\eqref{eq:norm_alt} gives the continuous crossing length
\begin{equation}
 N_c^{\rm alt}(M;\varepsilon_0)\simeq
 \frac{\ln[1/(|g_{\rm tot}|C_M\varepsilon_0)]}{M\xi_{\rm eff}(z^*)}.
 \label{eq:Nc_alt}
\end{equation}

Integer rounding adds an $O(1)$ uncertainty. Comparisons across orders must retain the $M$ dependence of the prefactor.

To compare spatial gain with point-gap winding, we close each chain periodically at $b=s=0$, with the layer direction still open. The $M\times M$ Bloch matrix $H_M(k)$ retains the forward couplings of Eq.~\eqref{eq:HM_block} and replaces each chain by its dispersion. Write $h_A(k)=2t\cos k-2i\delta\sin k$ and $h_B(k)=h_A(-k)$. For $z$ inside the ellipse, the point-gap winding is the change in the phase of $\det[zI_M-H_M(k)]$ over one traversal of the Brillouin zone, divided by $2\pi$~\cite{okuma2020,zhangwind}. In our cascade, triangularity makes this determinant the product of $\lceil M/2\rceil$ factors $z-h_A(k)$ and $\lfloor M/2\rfloor$ factors $z-h_B(k)$. As $k$ increases from $0$ to $2\pi$, the $A$ and $B$ factors wind clockwise and counterclockwise, respectively. Their windings sum to zero at even $M$ and to $-1$ at odd $M$. Under open boundary conditions a disturbance can propagate from edge to edge, pass to the next layer at the same site and travel back with the preferred direction reversed. Each traversal contributes gain to Eq.~\eqref{eq:norm_alt}. In this triangular cascade the total winding counts the signed contributions of the layers. Opposite signs cancel at even order, although the directed path under open boundaries accumulates gain on every layer.

Feedback connects the right mode on layer 1, localized near $j=N$, to the left mode on layer $M$. The latter is localized near $j=N$ for even $M$ and $j=1$ for odd $M$. Matching these edges by distributed feedback or one corner link preserves all stages. Interchanging $I_N$ and $J$ costs one stage. For $M=2k$, uniform feedback also reduces the secular equation to $k$ phase-rotated double chains (Appendix~\ref{app:b1}). The effective stage count is
\begin{equation}
M_{\mathrm{eff}} =
\left\{
\begin{array}{@{}l@{\;\;}l@{}}
M,   & \text{even } M,\; W\in\{I_N,e_N e_N^T\}, \\
     & \text{odd } M,\; W\in\{J,e_1 e_N^T\}, \\[3pt]
M-1, & \text{odd } M,\; W=I_N, \\
     & \text{even } M,\; W=J.
\end{array}
\right.
\label{eq:Meff_def}
\end{equation}

For $W\in\{I_N,J,W_{\rm corner}\}$, with the corner matched to parity, we derive the minimum feedback amplitude and its large-$N$ scaling from Eq.~\eqref{eq:closed_loop} and the spectral projectors in Appendix~\ref{app:b1},
\begin{gather}
|b(z^*)| = \rho\bigl(G_{1,M}(z^*)W\bigr)^{-1}, \label{eq:b_exact} \\
|g_{\mathrm{tot}}b(z^*)| \asymp N^{M_{\mathrm{eff}}-M} e^{-M_{\mathrm{eff}}\xi_{\mathrm{eff}}(z^*)N}. \label{eq:b_asymp}
\end{gather}

Here $M\ge2$ and the forward couplings are fixed. A vanishing spectral radius makes the target unreachable. All profiles in Eq.~\eqref{eq:Meff_def} satisfy $\|bF(W)\|_2=|b|$. Restricting the perturbation to this channel therefore gives $\varepsilon_{\rm pseudo}^{\rm alt}(z^*)\le |b(z^*)|$ at fixed $M,N$.

Matched profiles couple the edges with an $O(1)$ prefactor. In Fig.~\ref{fig:3}(c), uniform feedback at $M=3,5$ has the exponential rates of $M=2,4$, respectively. The coherent bulk sum contributes a $1/N$ factor that partly offsets the lost stage. Inversion reverses the parity dependence. Supplemental Fig.~S1(a,b) shows the approach to the two broadband limits.

At this target a matched corner requires only $6.3\%$ more amplitude than $N$ matched links asymptotically [Eqs.~\eqref{eq:cost_ratios}--\eqref{eq:cost_relative}]. Finite sizes can reverse this ordering (Supplemental Sec.~S3). In the long-chain limit, varying $0<\Gamma<2\delta$ reverses the operator-norm ordering precisely for $\delta/t>d_c\simeq0.432$ [Eq.~\eqref{eq:cost_criterion}]. In Frobenius norm the broadband cost is $\sqrt N|b|$, compared with $|b|$ for one link.

At the budget in Fig.~\ref{fig:3}(d), raising $M$ from 1 to 6 reduces the length of each alternating chain from 41 to 7 sites under unrestricted perturbations, yet the total $MN$ stays between 40 and 42. Co-directional chains retain one exponential stage and benefit mainly from the $N^{M-1}$ prefactor. At $M=2$ the $1/N$ factor brings mismatched $J$ close to this control. As $1/(M-1)$ approaches $1/M$, prefactors matter. Despite distinct continuous crossings, $I_N$ and $J$ both require nine sites at $M=5$ and seven at $M=6$ (Supplemental Sec.~S2).

For a local return at site $j_0$, $W=e_{j_0}e_{j_0}^T$ gives $|b_{j_0}|=1/|[G_{1,M}(z^*)]_{j_0,j_0}|$ [Eq.~\eqref{eq:target_secular}]. A zero entry precludes reaching the target. For $M=2$ the right endpoint retains both stages, but $[G_{1,2}]_{11}=g_1\sum_j[G_A]_{1j}^2$ stays bounded because the first row decays exponentially [Eq.~\eqref{eq:bare_green}]. For $M=3$ the left endpoint is consistent with two stages at the plotted target, without the coherent $1/N$ prefactor of uniform feedback (Supplemental Sec.~S3).

To realize the threshold in Fig.~\ref{fig:3}(c), feedback must also cancel the propagation phase. By Eq.~\eqref{eq:target_secular}, $b\lambda=1$ for a largest-modulus eigenvalue of $G_{1,M}(z^*)W$, so $\arg b=-\arg\lambda$ modulo $2\pi$.

At $z^*=i\Gamma$ with fixed $0<\kappa_*<\xi$, we derive the following phase law for the profiles in Eq.~\eqref{eq:Meff_def} once the boundary term dominates at large $N$ (Appendix~\ref{app:b1}),
\begin{align}
\arg b(z^*) &\equiv \frac{\pi}{2}\bigl[M_{\mathrm{eff}}N + (M - M_{\mathrm{eff}})\bigr] \nonumber\\
&\quad - \arg g_{\mathrm{tot}} \pmod{2\pi}.
\label{eq:phase_law}
\end{align}

Each added site contributes $-\pi/2$ per effective propagation stage. The required phase therefore advances by $M_{\rm eff}\pi/2$ modulo $2\pi$ [Eq.~\eqref{eq:phase_law}]. A mismatched profile loses one stage [Eq.~\eqref{eq:b_asymp}] and acquires a $\pi/2$ offset from the coherent bulk sum.

For $4\le N\le16$ at $\kappa_*=\xi/2$, Fig.~\ref{fig:3}(e) confirms Eq.~\eqref{eq:phase_law}. Uniform feedback alternates sign on the real axis at $M=2$ and on the imaginary axis at $M=3$, where real couplings cannot attain the minimum. Inversion restores the third stage and a four-site cycle.

At short lengths, two loop eigenvalues related by sublattice conjugation [Eq.~\eqref{eq:conjugation}] can share the largest modulus and select distinct phases. We solve this case exactly for a double chain in Appendix~\ref{app:b1} [Eq.~\eqref{eq:phase_example_roots}].

\section{Spectral response and static noise}
\label{sec:sensing}
The target analysis concerns a fixed complex energy. We now resolve the eigenvalue shifts near each bare level and then compare signal and noise at a specified bias.

\subsection{Splitting and finite-size accuracy}
\label{sec:sens_puiseux}
\begin{figure*}[t]
\centering
\includegraphics[width=\textwidth]{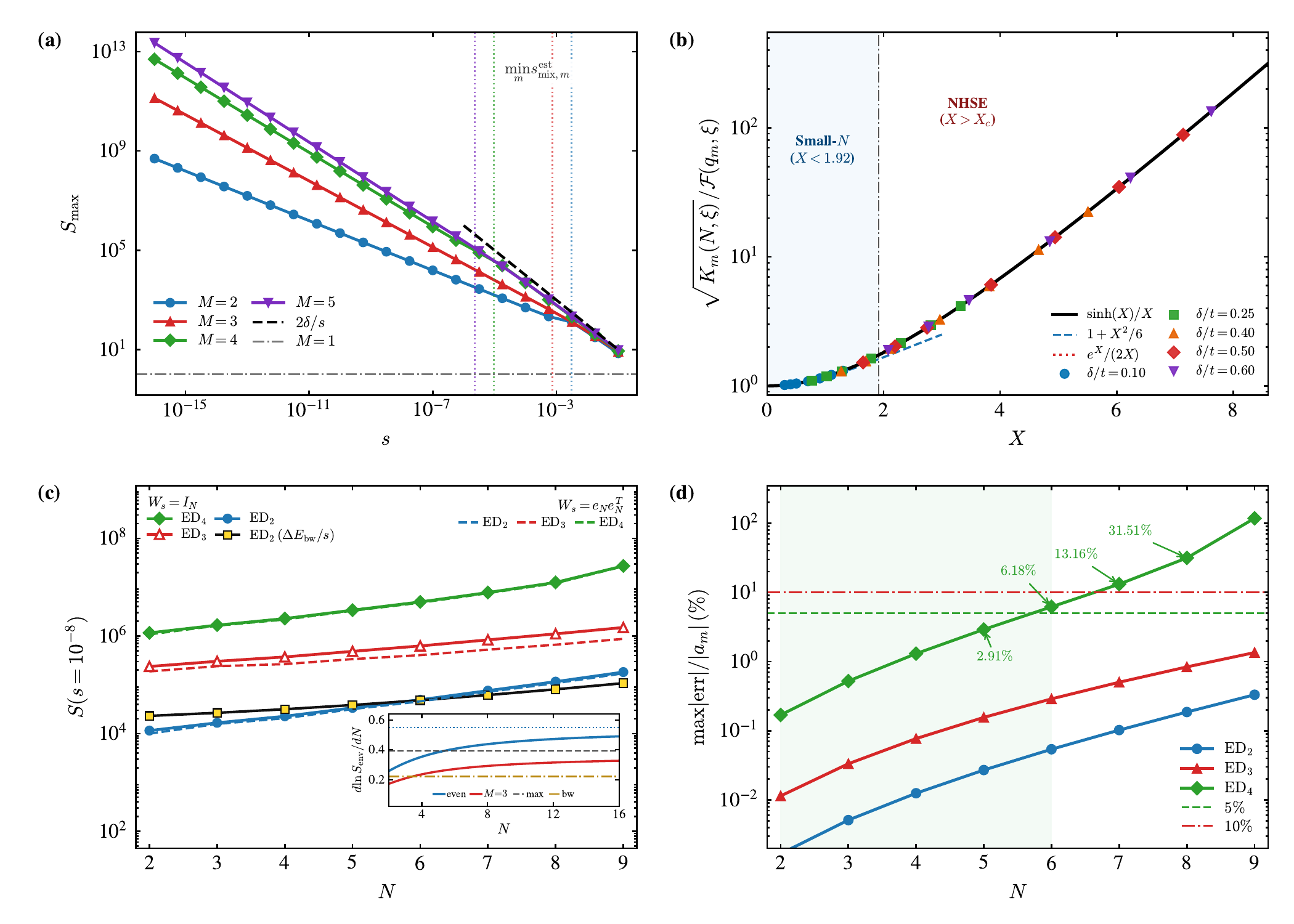}
\caption{Spectral response at $t=g=1$. Panels (a), (c), and (d) use $\delta=0.5$. (a) Maximum nearest-level displacement divided by $s$ at $N=6$, $W_s=I_N$. Dotted lines show the minimum half-spacing estimates ($\eta_{\rm P}=1/2$) from Eq.~\eqref{eq:overlap_ratio}. Downward triangles at the top mark the first positive-signal collisions for $M=2,4$. The dashed line is the single-chain PBC scale $2\delta/s$. The horizontal $M=1$ line is the unit response of a uniform on-site shift. (b) The normalized square root $\sqrt{K_m}/\mathcal F$ for the edge and near-center modes at $N=2,3,4,6,8,10,12$ and the five values of $\delta/t$ in the legend. The two modes coincide for $N=2$. The vertical line marks a smooth crossover. (c) At $s=10^{-8}$, solid and dashed curves show full-spectrum $S_{\max}$ for uniform and right-edge signals. Squares give the order-2 real-bandwidth change divided by $s$. The inset compares the local envelope slopes with the finite-length growth rates of $S_{\max}$ and $\Delta E_{\rm bw}/s$ at $M=2$. (d) Minimax one-to-one matching error in percent for uniform feedback at the same $s$. The shaded range meets the $10\%$ tolerance for all three orders.}
\label{fig:4}
\end{figure*}

A Jordan block sets the generic splitting exponent~\cite{ma}, while the couplings set its coefficient~\cite{wiersig2022,noisegain}. The same product of resonant projections that tests fusion in Eq.~\eqref{eq:fusion_crit} now sets the amplitude reaching the receiving layer. At fixed return, changing the forward interfaces can alter this product while preserving the splitting exponent [Eq.~\eqref{eq:equal_radius}]. In the alternating HN cascade we separate propagation from the return at $E_m$,
\begin{align}
 A_m&=g_{\rm tot}\prod_{p=1}^{M-1}c_{p,m}=g_{\rm tot}K_m^{(M-1)/2},\label{eq:loop_projections}\\
 u_m(W)&=\ell_{D_M,m}^\dagger W r_{D_1,m},\label{eq:return_projection}
\end{align}
where Eq.~\eqref{eq:Km_exact} fixes the forward overlaps. Write $u_s=u_m(W_s)$ and $u_b=u_m(W_b)$. At $b=0$ with fixed $M,N$, $g_p=g\ne0$ and $A_mu_s\ne0$, the Puiseux expansion about an isolated level gives $M$ branches and their response per unit signal (Appendix~\ref{app:c1}),
\begin{gather}
E_{m,k} = E_m + (s A_m u_s)^{1/M} e^{i 2\pi k/M} + O(|s|^{2/M}), \label{eq:puiseux_E} \\
S_m \equiv \frac{|\Delta E_m|}{|s|} \simeq |A_m u_s|^{1/M} |s|^{-(1-1/M)}. \label{eq:puiseux_S}
\end{gather}

Use the principal $M$th root in Eq.~\eqref{eq:puiseux_E}. For a fixed branch $k\in\{0,\ldots,M-1\}$ we write $\Delta E_m=E_{m,k}(s)-E_m$, suppressing $k$ in $S_m$. The branches share the leading radius $r_m^{(s)}=|sA_m u_s|^{1/M}$ but can differ at higher orders. For $s>0$ the local derivative satisfies $d|\Delta E_m|/ds\simeq S_m/M$. The combination of layer parity and signal profile determines whether
$u_s$ in Eq.~\eqref{eq:return_projection} supplies the final
factor $\sqrt{K_m}$. Write $u_I=u_m(I_N)$ and $u_J=u_m(J)$.
Since $J\phi_m=(-1)^{m+1}\phi_m$, the signed projections satisfy
\begin{equation}
\bigl(u_I,(-1)^{m+1}u_J\bigr)=
\begin{cases}
(\sqrt{K_m},1),&M\ \text{even},\\
(1,\sqrt{K_m}),&M\ \text{odd}.
\end{cases}
\label{eq:uI_uJ}
\end{equation}

Matching gives the full $K_m^{1/2}$ gain, while mismatch gives $K_m^{(M-1)/(2M)}$. At fixed $N$ and $g_{\rm tot}>0$, the alternating sign of $u_J$ rotates adjacent Puiseux stars by $\pi/M$ without changing the radius at fixed $|u_J|$. For inversion feedback $W_s=J$ and sufficiently small $s>0$, even-indexed modes have no real split branches at even order. At odd order the real branch shifts below $E_m$ for even $m$ and above it for odd $m$. Uniform feedback has $u_I>0$ for every mode.

At $N=6$, Fig.~\ref{fig:4}(a) plots the maximum response for $s>0$ and $W_s=I_N$,
\begin{equation}
 S_{\max}(s)=\frac{1}{s}\max_j\min_m|E_j(s)-E_m|.
 \label{eq:max_response}
\end{equation}

The logarithmic slopes for $M=2$--5 approach $-(1-1/M)$ over $10^{-16}\le s\le10^{-13}$ [Eq.~\eqref{eq:puiseux_S}]. At uniform $g>0$ the fractional power adds $\log_{10}(g/s)/[M(M+1)]$ decades per order. For $W_s=I_N$ the alternating terminal overlap suppresses the gain at $2\to3$ and $4\to5$ and enhances it at $3\to4$ [Eqs.~\eqref{eq:loop_projections}, \eqref{eq:puiseux_S}, and~\eqref{eq:uI_uJ}].

For $N\ge2$ and $A_mu_s\ne0$, equating $r_m^{(s)}$ to half the nearest gap gives $s_{\rm mix,m}^{\rm est}=(d_m/2)^M/|A_mu_s|$, with $|A_mu_s|=|g_{\rm tot}|K_m^{M_{\rm eff}/2}$ for uniform feedback. This estimate balances small edge gaps against strong interior splitting, but does not locate a collision. At $M=2,4$ the minimum over modes exceeds the first collision signal by factors of $1.66$ and $2.77$, respectively. At $M=4$ the response already exceeds the leading prediction by $22\%$ at $s=3.16\times10^{-6}$, below the collision at $3.45\times10^{-6}$ [Supplemental Fig.~S1(c)]. Appendix~\ref{app:c1} relates these collisions by Eq.~\eqref{eq:even_reduction}, with the onset of degeneracy described in Supplemental Sec.~S3.

For positive uniform signals the $M=2$ spectrum stays real until collision, while each star enters the upper half-plane for $M\ge3$ as $s\to0^+$. The PBC scale $2\delta/s$ exceeds the responses shown at $N=6$ over $10^{-6}\le s\le10^{-1}$ but measures only imaginary excursions. Equation~\eqref{eq:max_response} includes real shifts, which can exceed this scale even at $M=2$. At $M=4$ imaginary interlayer coupling in one effective double chain allows even $|\mathrm{Im}\,E|>2\delta$ [Appendix~\ref{app:c1}, Eq.~\eqref{eq:imag_bound_four}].

We measure length in units of the skin localization length through $X=(N+1)\xi$. Dividing $\sqrt{K_m}$ by $\mathcal F(q_m,\xi)$ collapses all modes, lengths, and asymmetries onto $\sinh X/X$ [Eq.~\eqref{eq:Km_exact} and Fig.~\ref{fig:4}(b)]. The quadratic correction at small $X$ [Eq.~\eqref{eq:weak_gauge}] crosses smoothly to $e^X/(2X)$. The logarithmic slope $X\coth X-1$ reaches unity at $X_c\simeq1.92$.

To connect this spatial amplification with the spectral response in Fig.~\ref{fig:4}(c), we consider a uniform signal $W_s=I_N$ and evaluate the leading Puiseux response at the band center $q=\pi/2$. At fixed $g,s>0$, $M$, and $\xi$, the continuous band-center envelope and its local logarithmic growth rate are
\begin{gather}
S_{\mathrm{center,env}}^{\mathrm P}
=
\left(\frac{g}{s}\right)^{1-1/M}
\left[
\mathcal F(\pi/2,\xi)
\frac{\sinh X}{X}
\right]^{M_{\mathrm{eff}}/M},
\label{eq:env_center}\\
\frac{d\ln S_{\mathrm{center,env}}^{\mathrm P}}{dN}
=
\frac{M_{\mathrm{eff}}}{M}
\frac{X\coth X-1}{N+1}.
\label{eq:env_slope}
\end{gather}

Equation~\eqref{eq:env_center} separates the fractional response in $g/s$ from spatial amplification. The factor multiplying $M_{\rm eff}/M$ in Eq.~\eqref{eq:env_slope} approaches $\xi$ from below. Losing one stage at $M=3$ gives two-thirds of the uniform-signal slope at $M=2$, as observed over $2\le N\le9$ [Fig.~\ref{fig:4}(c) and Supplemental Sec.~S2]. At $M=4$ longer chains already depart from the isolated-cluster prediction.

For $M=2$ we define the real bandwidth as $B(s)=\max_j\mathrm{Re}\,E_j(s)-\min_j\mathrm{Re}\,E_j(s)$. Its change $\Delta E_{\rm bw}=B(s)-(E_1-E_N)$ follows the two spectral edges. At a given $N$, the end-site weight of a band-edge standing wave relative to a near-center one scales as $\sin^2q_1\sim\pi^2/(N+1)^2$. Interior modes can therefore dominate the largest displacement while barely affecting the bandwidth. In Fig.~\ref{fig:4}(c), $S_{\max}$ overtakes $\Delta E_{\rm bw}/s$ at $N=6$. The inset shows how their growth rates differ.

A right-edge signal $e_Ne_N^T$ preserves the uniform signal's exponential rate but reweights the modes [Eq.~\eqref{eq:local_uniform_ratio}]. The exponential rate describes the weak-signal coefficient in an isolated cluster. At fixed $s>0$, the row-sum bound $sS_{\max}\le 2t+\max(g,s)+2t_{\rm eff}$ limits the response.

How far does the leading splitting describe the entire spectrum? Let $P_{m,k}=E_m+(sA_mu_s)^{1/M}e^{2\pi i k/M}$ denote the leading prediction in Eq.~\eqref{eq:puiseux_E}. In Fig.~\ref{fig:4}(d) each predicted branch must correspond to a distinct eigenvalue. For nonzero radii the smallest possible worst relative error over all bijections $\pi$ is
\begin{equation}
\epsilon_{\mathrm{match}}=\min_{\pi}\max_{m,k}
\frac{|E_{\pi(m,k)}-P_{m,k}|}{r_m^{(s)}}.
\label{eq:eps_match}
\end{equation}

For $s=10^{-8}$ and $W_s=I_N$, we find $\epsilon_{\rm match}<1.5\%$ at $M=2,3$ for $2\le N\le9$. At $M=4$ it rises from $6.18\%$ at $N=6$ to $117.9\%$ at $N=9$. Even the best assignment then misses at least one eigenvalue by more than its predicted splitting radius.

The half-spacing estimates give a second test that uses only the bare spectrum and mode projections. For $N\ge2$, $s,g>0$ and nonzero $A_mu_s$ throughout the band, define
\begin{equation}
 \eta_{\mathrm P}(N,M,s)\equiv\max_m\frac{r_m^{(s)}}{d_m}
 =\max_m\left[\frac{s}{2^M s_{\mathrm{mix},m}^{\mathrm{est}}}\right]^{1/M}.
 \label{eq:overlap_ratio}
\end{equation}

Thus $\eta_{\rm P}=1/2$ at $s=\min_m s_{\rm mix,m}^{\rm est}$. We use $\eta_{\rm P}=\eta_0\ll1/2$ to estimate the isolation length, without implying a bound on $\epsilon_{\rm match}$. For nodal signals omit zero projections from both maxima and analyze those clusters separately.

At equal forward coupling norms, the two cascades in Appendix~\ref{app:equal_norm} have identical bare gaps. Equation~\eqref{eq:equal_radius} shows why the larger splitting for local interfaces also brings each cluster closer to its neighbors on the scale of those gaps. The radii alone cannot predict a collision because the branches need not point toward one another.

For matched broadband signals $|u_s|=\sqrt{K_m}$ and $M_{\rm eff}=M$. Maximizing the ratio in the large-$N$ continuum gives $\sin q_*=\sinh\xi$ for $0<\delta\le t/\sqrt{2}$ and the band center for larger $\delta$ (Appendix~\ref{app:c1}). In the former regime we obtain
\begin{align}
\eta_{\mathrm{P}}(N,M,s) &\simeq g^{1-1/M} s^{1/M}\,\frac{t}{8\pi\delta^2}\, e^{(N+1)\xi}, \label{eq:etaP_cf} \\
N_{\mathrm{P}}(M,s,\eta_0) &\simeq \frac{1}{M\xi}\ln\!\left(\frac{g}{s}\right) \nonumber\\
&\quad + \frac{1}{\xi}\ln\!\left(\frac{8\pi\delta^2\,\eta_0}{t\,g}\right) - 1. \label{eq:NP_cf}
\end{align}

For $M=4$ in Fig.~\ref{fig:4}(d), Eq.~\eqref{eq:NP_cf} gives $N_{\rm P}\simeq5.28,6.54$ at $5\%,10\%$, close to the matching-error cutoffs of five and six sites. The two criteria differ. At $N=6$ we find $\eta_{\rm P}=8.99\%$ and $\epsilon_{\rm match}=6.18\%$, while at $N=8$ the matching error is larger.

For both broadband profiles the leading length is $N_{\rm P}\sim\ln(g/s)/(M_{\rm eff}\xi)$ as $s/g\to0$ at fixed order [Eq.~\eqref{eq:NP_general}]. Reaching a prescribed target under a fixed budget instead depends on $\xi-\kappa_*$ [Eq.~\eqref{eq:Nc_alt}]. At fixed $N$, increasing the splitting relative to the gaps can bring neighboring clusters into contact at a weaker signal. A different comparison holds at fixed $MN$. Increasing $M$ then shortens each chain, widens the bare gaps near the center and reduces the spatial gain. For the uniform return at $t=g=1$ and $\delta=0.5$, the first collision occurs earlier at $M=4$ than at $M=2$ for $N=6$. The ordering reverses at a fixed total of 24 sites (Supplemental Sec.~S3).

\begin{figure*}[t]
\centering
\includegraphics[width=\textwidth]{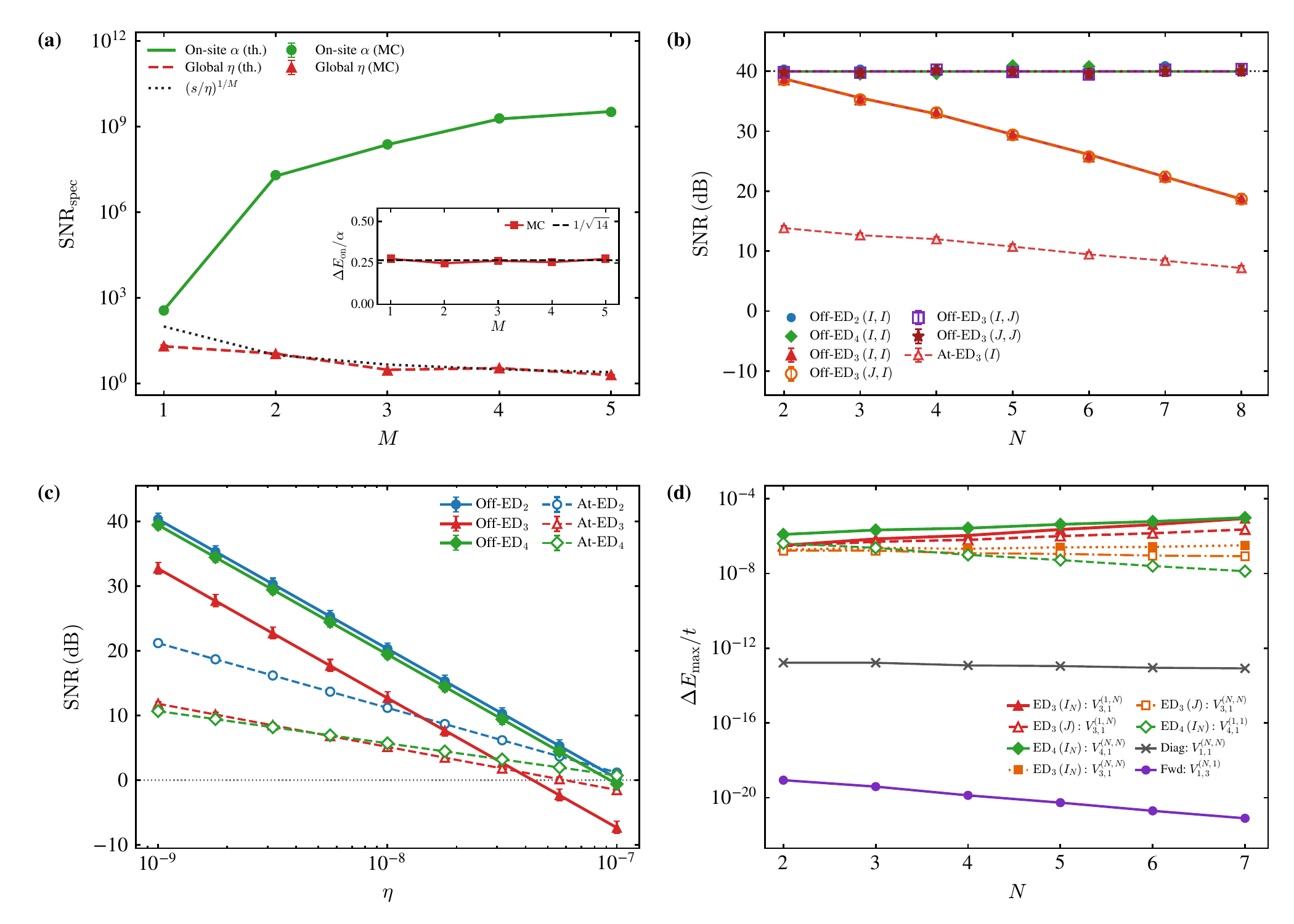}
\caption{Static spectral response at $t=g=1$ and $\delta=0.5$. In (a)--(c), signal and noise shifts are measured separately relative to $H_b$. Error bars indicate pointwise $95\%$ confidence intervals.
(a) Zero-bias spectral SNR under layer-identical on-site disorder and dense Gaussian noise for $N=6$, $m=3$, $s=10^{-8}$, $W_s=I_N$, and $\alpha=\eta=10^{-10}$. The dotted line shows the scaling guide $(s/\eta)^{1/M}$. The inset compares the normalized on-site noise floor with $1/\sqrt{14}$.
(b) Spectral SNR for different bias and signal profiles $(W_b,W_s)$ at $s=10^{-10}$ and $\eta=10^{-12}$. For $b=10^{-8}$, lines and markers denote linearized responses and finite-signal ratios, respectively. Open triangles show the uniform signal at $b=0$. The gray dotted line marks the $40$-dB linearized single-branch ceiling.
(c) Cluster-averaged spectral SNR for $N=4$, $m=2$, $s=10^{-7}$, and $W_b=W_s=I_N$. Solid and dashed curves correspond to $b=10^{-5}$ and $b=0$, respectively.
(d) Largest distance $\Delta E_{\max}/t$ from a reference level to its nearest perturbed level for single-entry perturbations at $b/t=10^{-9}$ and $\eta/t=10^{-12}$. Parentheses indicate $W_b$. The diagonal and forward controls use $M=3$ and $W_b=I_N$.}
\label{fig:5}
\end{figure*}

\subsection{Bias and signal geometry under static noise}
\label{sec:snr_gateways}

We apply signal and noise separately to $H_b=H_M+bF(W_b)$~\cite{li2026_offed}. Each realization contains one static perturbation. For a specified level or cluster we measure
\begin{equation}
\mathrm{SNR}_{\mathrm{spec}} \equiv \frac{\bigl|\Delta E\bigl(H_b+s\,F(W_s);\,H_b\bigr)\bigr|}{\sqrt{\mathbb{E}\bigl[\bigl|\Delta E(H_b+V;\,H_b)\bigr|^2\bigr]}}, \label{eq:snr_ratio}
\end{equation}
where $|\Delta E_{\rm sig}|$ denotes the numerator. Figure~\ref{fig:5} shows this ratio directly in (a) and as $20\log_{10}\mathrm{SNR}_{\rm spec}$ in dB in (b,c). For a single level, $|\Delta E|$ is the distance to the nearest perturbed eigenvalue. For a cluster it is the mean of these distances over the reference roots, including multiplicities. Several roots can have the same nearest neighbor (Supplemental Sec.~S2). We distinguish static shifts from dynamical effects of parametric fluctuations~\cite{mortensen,effnh}, laser linewidth~\cite{wangPet} and nonlinear EP dynamics~\cite{epnoise2}. A spectral SNR alone cannot establish an advantage in a driven measurement~\cite{lau2018,zhang2019_qnoise,epnoise}.

For the noise-only spectrum at $b=s=0$, the key distinction is whether the perturbation closes the cascade. In Fig.~\ref{fig:5}(a), shared on-site disorder $V_{\rm on}=I_M\otimes\mathrm{diag}(\nu_1,\ldots,\nu_N)$ with independent $\nu_j$ uniform on $[-\alpha,\alpha]$ shifts all layers together. For nonzero levels, Eq.~\eqref{eq:onsite_rms} gives $\Delta E_{\rm on}=\alpha/\sqrt{2(N+1)}$ to first order, giving $\Delta E_{\rm on}/\alpha=1/\sqrt{14}$ in the inset. The odd-$N$ zero mode gives $\alpha\sqrt{2/[3(N+1)]}$. Thus $\mathrm{SNR}_{\rm at}^{\rm on}\simeq|\Delta E_{\rm sig}|/\Delta E_{\rm on}$ tracks the splitting. Its increase with order depends on parity. For $W_s=I_N$ at fixed $N,m$, $g,s>0$ and even $M$, the leading radius increases from $M$ to $M+1$ precisely when $g/s>K_m^{M/2}$ [Eqs.~\eqref{eq:puiseux_E} and~\eqref{eq:uI_uJ}].

Independent on-site disorder across layers preserves triangularity and the single-level RMS but detunes the loop. For an isolated cluster with $A_mu_s\ne0$, a simultaneous signal retains fractional splitting when $\Delta E_{\rm on}\ll r_m^{(s)}$. For typical gaps $\Delta E_{\rm on}\gg r_m^{(s)}$, the shift relative to the clean radius scales as $(r_m^{(s)}/\Delta E_{\rm on})^{M-1}$, except near accidental degeneracies [Eq.~\eqref{eq:independent_sec} and Supplemental Table~S2].

Dense noise $\Omega=\eta\Lambda$ with independent standard real Gaussian entries in the site basis closes random loops. Only $\Lambda_{M,1}$ couples to the order-$M$ resolvent pole. With $Z\sim\mathcal N(0,1)$ the projection is
\begin{equation}
 \ell_{D_M,m}^{\dagger}\Lambda_{M,1}r_{D_1,m}=\sigma Z,
 \label{eq:noise_scales}
\end{equation}
with $\sigma=\|\ell_{D_M,m}\|_2\|r_{D_1,m}\|_2=\sqrt{K_m}$. For $u_s\ne0$, we use the projected signal strength $x=|s u_s|/(\eta\sigma)$, distinct from $x_{m_c}$, and the Gaussian moment $c_M=(\mathbb E|Z|^{2/M})^{1/2}$.
For $b=0$, $A_mu_s\ne0$ and an isolated cluster, the same $M$th root acts on signal and noise. For weak perturbations this gives
\begin{equation}
\mathrm{SNR}_{\rm at}^{\rm glob}(M)\simeq x^{1/M}/c_M.
\label{eq:snr_at_b}
\end{equation}

The moment $c_M$ and the parity dependence of $x$ explain the deviations from the guide in Fig.~\ref{fig:5}(a), including the rise at $M=4$ when terminal alignment returns. The formula tends to unity at fixed $x$ as $M$ grows, although isolation can fail at fixed amplitudes. At $\alpha=\eta$, the mean squared Frobenius norm is $(MN)^2\eta^2$ for dense noise and $MN\alpha^2/3$ for shared disorder, a ratio of $3MN$.

The double-chain crossover~\cite{li2026_offed} can be tested even when the bias and signal act on different links. A weak bias with $u_b\ne0$ resolves the cluster into simple branches [Fig.~\ref{fig:5}(b)]. Take $b\to0$ at fixed $M,N$, nonzero forward couplings and fixed profiles with $u_bu_s\ne0$. For $|A_mbu_b|^{1/M}\ll d_m/2$ and $|su_s|,\eta\sigma=o(|bu_b|)$, the common leading response factor cancels (Appendix~\ref{app:c2}),
\begin{equation}
\mathrm{SNR}_{\rm off}(M)\simeq\frac{|s|}{\eta}\frac{|u_s|}{\sigma}=x.
\label{eq:snr_off_a}
\end{equation}

At finite bias we use the full left and right eigenvectors $L,R$ of a simple eigenvalue. Their common denominator $L^\dagger R$ in first-order perturbation theory~\cite{greenbaum} cancels as well. For dense noise, Cauchy--Schwarz bounds the full linearized SNR and the modal projection,
\begin{gather}
\mathrm{SNR}_{\mathrm{off}}^{\mathrm{full}} = \frac{|s|}{\eta}\,\frac{|L^\dagger F(W_s) R|}{\|L\|_2\|R\|_2} \le \frac{|s|}{\eta}\,\|W_s\|_2, \label{eq:cs_bound_a} \\
|u_s| = \bigl|\ell_{D_M,m}^\dagger W_s r_{D_1,m}\bigr| \le \|W_s\|_2\,\sigma. \label{eq:cs_bound_b}
\end{gather}

A simple level of a single Hermitian chain with an identity signal attains $|s|/\eta$ under the same noise. For a Hermitian baseline with $M\ge2$ and the one-way signal $F(I_N)$, a normalized simple eigenstate $\psi$ has $|\psi_M^\dagger\psi_1|\le(\|\psi_M\|_2^2+\|\psi_1\|_2^2)/2\le1/2$ in layer blocks. Its linearized SNR is at most $|s|/(2\eta)$.

The signal $W_\star$ ($I_N$ at even $M$, $J$ at odd $M$) aligns the terminal modes and saturates Eq.~\eqref{eq:cs_bound_b}. At odd order a uniform signal loses a factor $K_m^{-1/2}$ in modal SNR even though its splitting grows as $K_m^{(M-1)/(2M)}$. Figure~\ref{fig:5}(b) follows the real branch at $m_c=\lfloor(N+1)/2\rfloor$ (the larger real root for even $M$). At $M=3$ the uniform signal incurs the mismatch penalty for either bias, while inversion of the signal nearly restores $40$~dB. At $N=8$ the two biases place the reference resonances on opposite sides of $E_4$. The difference between the finite-signal SNRs for a uniform signal is statistically unresolved (Supplemental Sec.~S3).

At finite bias only $L_M$ and $R_1$ contribute to the numerator of Eq.~\eqref{eq:cs_bound_a}. For $g_p=g>0$, $b>0$ and $W_b\in\{I_N,J\}$, a matched signal on a simple real branch attains the fraction $\|L_M\|_2\|R_1\|_2/(\|L\|_2\|R\|_2)$ of the ceiling. Matching both profiles makes this fraction independent of $N$ and it approaches unity as $b/g\to0$ [Eq.~\eqref{eq:finite_matched}]. On simple nonreal branches spatial interference can cancel the response [Eq.~\eqref{eq:complex_matched}]. More generally, bias can restore a slope at a bare node or cancel it for $u_s\ne0$ (Supplemental Sec.~S3). Near nodes or overlapping clusters, Eq.~\eqref{eq:cs_bound_a} still holds for a simple root. The bound applies to the linearized ensemble response. Individual finite-signal estimates can lie above it.

Why does the bias gain reverse in Fig.~\ref{fig:5}(c)? Comparing Eqs.~\eqref{eq:snr_at_b} and~\eqref{eq:snr_off_a} for separate shifts gives
\begin{equation}
 \frac{\mathrm{SNR}_{\rm off}(M)}{\mathrm{SNR}_{\rm at}^{\rm glob}(M)}
 \simeq c_M x^{1-1/M}.
 \label{eq:snr_off_b}
\end{equation}

For $M>1$ the modal gain becomes a loss as $x$ falls below $x_c=c_M^{-M/(M-1)}$. This weak-bias estimate assumes an isolated cluster. Unequal branch responses at finite bias can shift the crossing in Fig.~\ref{fig:5}(c), and finite sampling limits its precision. At fixed signal the leading slopes at zero and weak bias are $-20/M$ and $-20$~dB per decade of $\eta$. The gain at $\eta=10^{-9}$ rises from $19.1$ to $28.7$~dB between orders two and four. At $\eta=10^{-7}$ all three orders lose, most strongly at $M=3$ owing to mismatch (Supplemental Fig.~S1(d) and Table~S1). The cluster average precedes the RMS, so the single-branch bound need not apply.

When signal and noise coexist at $b=0$, we measure $\delta E_{\rm sim}$ from the exact signal-split root of $H(0,s)$. In an isolated cluster take $s\to0$ at fixed size, nonzero forward couplings, fixed $A_mu_s\ne0$ and $\eta\sigma=o(|su_s|)$. Nearest-root assignment then agrees locally with branch continuation. Write $\omega_{m,k}^{(0)}=(sA_mu_s)^{1/M}e^{2\pi ik/M}$ with the principal root as in Eq.~\eqref{eq:puiseux_E}. Linearization about the split root gives (Appendix~\ref{app:c2})
\begin{gather}
 \delta E_{\rm sim}
 \simeq \omega_{m,k}^{(0)}\frac{\eta\sigma Z}{M s u_s},
 \label{eq:sim_noise_b}\\[3pt]
 \frac{|s\partial_s E|}{\mathrm{RMS}(\delta E_{\rm sim})}
 \simeq x .
 \label{eq:sim_noise_c}
\end{gather}

Here $|s\partial_sE|\simeq r_m^{(s)}/M$ while the noise RMS is $r_m^{(s)}/(Mx)$ to leading order. The local differential SNR recovers Eq.~\eqref{eq:snr_off_a} and obeys Eq.~\eqref{eq:cs_bound_a}. Using the total displacement gives $r_m^{(s)}/\mathrm{RMS}(\delta E_{\rm sim})\simeq Mx$. The factor $M$ reflects the root slope and implies no corresponding precision gain (Supplemental Table~S2). This expansion requires $x\gg1$ and cannot explain the separate-shift crossover near unity. At finite signal use Eq.~\eqref{eq:cs_bound_a} on the selected simple branch of $H(0,s)$.

The cancellation in the dense-noise SNR leaves open how bias affects a specific parasitic link. In Fig.~\ref{fig:5}(d) we add $V_{p,q}^{(i,j)}=\eta(\mathsf E_{p,q}\otimes e_i e_j^T)$ from $(q,j)$ to $(p,i)$. We plot $\Delta E_{\max}/t$, the largest distance from a reference eigenvalue to its nearest perturbed neighbor in units of the mean intrachain hopping. For $M=3$, $W_b=I_N$, the diagonal $V_{1,1}^{(N,N)}$ gives an $O(\eta)$ shift. The return $V_{3,1}^{(1,N)}$ closes a path through all three layers, whereas the forward link $V_{1,3}^{(N,1)}$ follows the existing direction of transfer. The return produces shifts about $12.6$ to $16.0$ orders of magnitude larger than the forward link over $2\le N\le7$.

Equation~\eqref{eq:single_shift} describes the contribution of an individual return link to one mode. For an isolated cluster with nonzero projections we take the weak-bias limit at fixed $M,N$, with the projected perturbation small compared with the projected bias. We then compare the leading coefficients as $N$ varies. The mode that controls the maximum in Fig.~\ref{fig:5}(d) can change with length. For uniform bias this gives right- and left-end responses scaling as $e^{\xi N}$ and $e^{-\xi N}$ at $M=4$, up to algebraic factors. At $M=3$ the cross-boundary coefficient grows as $e^{5\xi N/3}$. Switching to inversion bias increases the splitting radius by $K_m^{1/6}$ and multiplies both $V_{3,1}^{(1,N)}$ and $V_{3,1}^{(N,N)}$ responses by $K_m^{-1/3}$ [Eq.~\eqref{eq:bias_factor}], restoring the cross-boundary rate $e^{\xi N}$. At fixed nonzero bias, continued growth can destroy cluster isolation. Bias can thus suppress specific channels even when it cancels from the leading dense-noise SNR.

Figure~\ref{fig:5}(a)--(c) fixes the noise per entry and uses unit-operator-norm signal profiles. At fixed $MN$, increasing the order shortens each chain. To compare signals at equal Frobenius cost, take $W_s=W_\star/\sqrt N$ or $W_{\rm corner}$. The former divides the signal among $N$ links, which are nonlocal for inversion. The latter concentrates it on one link. Hold the bias profile, mode, $s$ and noise per entry fixed within each comparison.

The fraction of the right-mode intensity at the favored end of layer 1 is $w_{m,N}=|(S\phi_m)_N|^2/\|S\phi_m\|_2^2$. Reflection gives the same fraction for the normalized terminal left mode at its favored end. The corner therefore samples a fraction $w_{m,N}$ of the unscaled matched projection. In the weak-bias linear regime of Eq.~\eqref{eq:snr_off_a} the leading corner-to-broadband SNR ratio is $\sqrt N w_{m,N}$. At $N=4$, $t=1$, $\delta=0.5$, this gives $0.909$ and $1.657$ for $m=1,2$, respectively. For separate shifts at zero bias, Eq.~\eqref{eq:snr_at_b} gives $(\sqrt N w_{m,N})^{1/M}$ instead. Both limits favor the corner for $w_{m,N}>N^{-1/2}$. At general finite bias the comparison requires the full eigenvectors in Eq.~\eqref{eq:cs_bound_a}.

These comparisons concern static spectra. In a driven sensor, the input field determines which modes are excited~\cite{mcdonald2020,driven}, while the output port determines their contributions to the measured field~\cite{topsens,gardinerCollett}. The noise floor depends on the added noise and the measurement bandwidth~\cite{caves,clerk}. A precision comparison also requires a common observation time and resource budget~\cite{giovannetti,degen}. A bound based on state distinguishability requires the signal dependence of the measured state~\cite{braunstein}.

\section{Conclusions and Discussion}
\label{sec:conclusions}

A cascade can make many modes coalesce and yet transfer little amplitude between them. We have shown how to construct exceptional deficiency of any finite order in a one-way cascade of layers with a common simple spectrum. The repeated eigenvalues follow from triangularity. Their eigenvectors coalesce throughout the spectrum precisely when every interface transfers each resonant mode to its counterpart. A single link at each interface can suffice, whereas an invertible coupling can miss a resonance. For two already fused cascades the corresponding test involves only the bridge between their terminal modes. Degeneracies within a layer and feedback that changes the spectrum fall outside the simple-layer proof.

With a nonzero loop projection, the number of modes split by a weak return equals the number of layers it spans. Any modes left at the original energy form a single Jordan block. In alternating HN chains, fusion persists even when the skin effect vanishes. With nonzero asymmetry, replacing corresponding-site forward links by mirror links preserves the order and both coupling norms, yet can suppress the splitting exponentially relative to the local cascade. For local forward hopping the preferred direction reverses from layer to layer, so the ends that the return must connect depend on parity. Matching corresponding sites at even order or mirror sites at odd order retains every stage. A mismatched distributed return loses one stage and changes the phase. A single link joining the favored boundaries retains the full exponential rate and, at sufficiently strong nonreciprocity, can require less amplitude than distributed feedback for selected targets in long chains.

We have shown that increasing the cascade order provides a way to redistribute spatial amplification among multiple layers. Under unrestricted perturbations, an alternating cascade can reach a prescribed complex energy with shorter individual chains while keeping the total number of sites nearly unchanged. This reduction in longitudinal size comes with competing spectral constraints. At fixed chain length, stronger splitting can bring neighboring resonances into contact at weaker perturbations. At fixed total system size, however, shortening each chain also modifies the bare level spacings and boundary localization, which can reverse the ordering of the first spectral collisions. Moreover, reaching a prescribed energy does not guarantee dynamical stability, since other modes may become unstable first.

The influence of disorder depends on how it couples to the resonant modes. In HN cascades without feedback, a common on-site potential shifts the corresponding levels of all layers together, whereas independent disorder detunes the layers and weakens resonant transfer. Independent static Gaussian fluctuations of equal variance in all matrix elements can activate the same amplified return paths as the signal. We have shown that the resulting common susceptibility cancels from the leading differential spectral SNR, although the spatial arrangement of the bias can still suppress individual parasitic channels. For equal positive forward couplings, positive bias, and matched distributed bias and signal profiles, the linearized spectral SNR is independent of chain length on simple real branches. On nonreal branches, spatial interference can cancel the first-order response and leave a leading quadratic spectral shift.

The effect of bias further depends on the relative strengths of the signal and noise. When their spectral shifts are evaluated separately, a weak bias can improve the spectral SNR at low noise, but this advantage can reverse as the noise strength increases. This crossover originates from the different scaling of spectral displacements near and away from eigenstate coalescence. When weak noise acts on an already split resonance, the differential response is instead governed by the local spectral slope. Consequently, enhanced spectral splitting alone does not imply a corresponding improvement in sensing precision.

Active mechanical lattices have already demonstrated the dynamics of coupled chains near ED~\cite{li2026_ed}. Active electrical circuits provide access to local impedance measurements and directional coupling~\cite{helbig,liuCircuit}, while time-multiplexed optical lattices allow independent control of asymmetric hopping and boundary feedback~\cite{partoFiber}. These platforms could be used to test the predicted parity dependence by cascading isospectral chains with alternating hopping asymmetry and varying the spatial arrangement of the return links. Scanning the feedback amplitude and phase across the accessible spectral branches would allow the minimum feedback strength required to reach a prescribed complex energy to be determined. A single return link connecting the favored boundaries can retain the exponential amplification of matched distributed feedback while substantially reducing the number of physical connections.

\section*{Conflict of interest}
This work is supported by the National Natural Science Foundation of China (Grant No.~11975175). 

The authors have no conflicts to disclose.

\section*{Data availability}
There are no publicly available research data or software supporting this manuscript. Requests for further information or data should be sent to the authors.

\appendix
\section{Fusion, mode overlaps, and internal feedback}
\label{app:a}

\subsection{Full-band fusion and the Petermann factor}
\label{app:a1}
With $\hat c$ the column of site annihilation operators in layer order, the quadratic Hamiltonian is $\hat c^\dagger H(b,s)\hat c$. Its return term is $\sum_{i,j}[b(W_b)_{ij}+s(W_s)_{ij}]\hat c_{M,i}^\dagger\hat c_{1,j}$.

The pole argument in Sec.~\ref{sec:model_ham} has a direct eigenvector interpretation. At $b=s=0$ write $x=(x_1,\ldots,x_M)^T$ in layer blocks at energy $E_m$. The last row gives $x_M=\beta_M r_{D_M,m}$. If $x_{p+1}=\beta_{p+1}r_{D_{p+1},m}$, row $p$ reads $(E_m I_N-D_p)x_p=T_px_{p+1}$. Its solvability condition is $\chi_{p,m}\beta_{p+1}=0$. Nonzero projections force $x_{p+1}=0$ and $x_p=\beta_p r_{D_p,m}$ successively down to $p=1$. Only the first layer supports the right eigenvector. Applying the same argument to the adjoint places the left eigenvector on layer $M$.

Conversely, let $p$ be the smallest interface index with $\chi_{p,m}=0$. Choose $x_{p+1}=r_{D_{p+1},m}$ and set all later components to zero. Row $p$ is solvable because its source is orthogonal to the left null vector. Each solution $x_j$ for $j=p,\ldots,2$ is free up to addition of a multiple of $r_{D_j,m}$. Since $\chi_{j-1,m}\ne0$, this freedom enforces solvability of row $j-1$. The resulting eigenvector has a nonzero component on layer $p+1$ and is independent of the one on layer 1. A missed projection therefore precludes full fusion at that energy even if off-resonant modes transfer amplitude.

For each interface let $\mathcal T_p$ be a complex linear space of allowed matrices, for example those supported on prescribed links. If $T_p\mapsto\chi_{p,m}$ vanishes identically on $\mathcal T_p$ for any $m$, that interface cannot fuse every level. Otherwise the product over $m$ is a nonzero polynomial in the independent coupling amplitudes, since each linear factor is nonzero as a polynomial. It is therefore nonzero for some common choice of amplitudes. For independently adjustable links, testing each matrix unit in the allowed support suffices. For linearly tied controls, one must test the projections on the actual joint control space, where a sum of link contributions can vanish identically. This existence argument gives no lower bound on transfer strength and does not cover arbitrary nonlinear constraints on the links.

For two fused cascades with one Jordan block each at $E_m$, let $R^{(2)}$ and $L^{(1)}$ be the ordinary right and left modes at $E_m$ of the sending and receiving cascades. A second eigenvector $(y,R^{(2)})^T$ exists precisely when $(H_{M_1}-E_m I)y=-K R^{(2)}$ is solvable, i.e., $L^{(1)\dagger}K R^{(2)}=0$. Otherwise the combined block is $J_{M_1+M_2}(E_m)$.

The two modes have support only on layers 1 and $M_1$, respectively, giving Eq.~\eqref{eq:bridge_fusion}. Equivalently, the highest nonzero nilpotent power on each generalized eigenspace is proportional to the outer product of its ordinary modes~\cite{wiersig2022_hier}. For identical double chains a common Jordan transformation preserves the bridge $gI_{2N}$, giving the nilpotent part
\begin{equation}
 B=I_2\otimes J_2(0)+gJ_2(0)\otimes I_2.
\label{eq:nilpotent_bridge}
\end{equation}

Equation~\eqref{eq:nilpotent_bridge} gives $B^2=2gJ_2(0)\otimes J_2(0)\ne0$ for $g\ne0$ and $B^3=0$, fixing the partition at $3+1$~\cite{composite25}. A terminal bridge satisfying Eq.~\eqref{eq:bridge_fusion} gives a single block of size four.

For $x_j=j-(N+1)/2$, reflection preserves $\phi_{m,j}^2$ and reverses $x_j$. Thus $\|S^{-1}\phi_m\|_2=\|S\phi_m\|_2$ and $\|S\phi_m\|_2^2=\sum_j\phi_{m,j}^2\cosh(2\xi x_j)\ge1$. Substitution into the dual-mode formulas of Sec.~\ref{sec:model_ed} gives
\begin{align}
\sqrt{K_m(N,\xi)} &= a_m = b_m = \|S\phi_m\|_2\|S^{-1}\phi_m\|_2 = \|S\phi_m\|_2^2 \nonumber\\
&= \frac{2}{N+1} e^{-(N+1)\xi} \sum_{j=1}^{N} e^{2\xi j} \sin^2(j q_m).
\label{eq:overlap_sum}
\end{align}

Writing $\sin^2(jq_m)=[1-\mathrm{Re}(e^{2ijq_m})]/2$ and using $e^{2i(N+1)q_m}=1$ reduces the sum to geometric series, giving Eq.~\eqref{eq:Km_exact} including its continuous limit at $\xi=0$.

\subsection{Internal reverse feedback}
\label{app:a2}
Write $zI_{MN}-H_M=\mathcal D(z)-U$, where
$\mathcal D(z)=\mathrm{diag}(zI_N-D_1,\ldots,zI_N-D_M)$
and $U$ contains the upper block superdiagonal of $H_M$.
Since $[\mathcal D(z)^{-1}U]^M=0$, the Neumann series
for $G_M(z)$ contains $M$ terms, from power $0$ through
$M-1$. The response at an EP depends on the excitation and readout channels~\cite{jordan}. For instance, spontaneous emission samples a local Green function~\cite{pick}. For the cascade the block Green function generalizes the double-chain result~\cite{lu2026gf} to
\begin{equation}
\bigl[G_M(z)\bigr]_{p,q}=G_{D_p}(z)\prod_{l=p}^{q-1}\bigl[T_lG_{D_{l+1}}(z)\bigr]
\label{eq:block_resolvent}
\end{equation}
for $p\le q$, ordered from left to right by increasing $l$. The empty product is $I_N$, and blocks with $p>q$ vanish. Only the path from $M$ to 1 samples the simple pole at $E_m$ in every layer. For $T_l=g_l I_N$ the scalar prefactor is $\prod_{l=p}^{q-1}g_l$, recovering Eq.~\eqref{eq:resolvent} for $p=1,q=M$.

At a fused level $E_m$ add $V=\varepsilon(\mathsf E_{q,p}\otimes W_{q,p})$ spanning $L=q-p+1$ layers ($1\le p\le q\le M$). Write $\Lambda_{p,q}^{(m)}=\prod_{l=p}^{q-1}\chi_{l,m}$ and $w_{q,p}^{(m)}=\ell_{D_q,m}^\dagger W_{q,p}r_{D_p,m}$, with nonzero product. At fixed $N$ and $\omega=z-E_m\to0$, inserting the simple-pole residues $r_{D_l,m}\ell_{D_l,m}^\dagger$ into Eq.~\eqref{eq:block_resolvent} gives
\begin{equation}
\bigl[G_M(E_m+\omega)\bigr]_{p,q} = \frac{\Lambda_{p,q}^{(m)}}{\omega^L}\, r_{D_p,m}\ell_{D_q,m}^\dagger + O(\omega^{-(L-1)}).
\label{eq:pole_block}
\end{equation}

For a generalized eigenvector at $E_m$ whose last nonzero layer is $q$, triangularity puts that component in the generalized eigenspace of $D_q$, hence along $r_{D_q,m}$. The $(1,q)$ pole in Eq.~\eqref{eq:pole_block} then has a nonzero leading coefficient at order $q$ under Eq.~\eqref{eq:fusion_crit}. Earlier components give only lower orders. The vector therefore has rank $q$.
Grouping layers before, within and after the loop preserves block triangularity. For the middle group, the return changes its characteristic determinant by the factor $\det[I_N-\varepsilon [G_M(z)]_{p,q}W_{q,p}]$ away from the bare spectrum. Dividing the middle group characteristic polynomial by $\prod_{n\ne m}(z-E_n)^L$ gives the local expansion $\omega^L-\varepsilon\Lambda_{p,q}^{(m)}w_{q,p}^{(m)}+O(\varepsilon\omega)+O(\varepsilon^2)$. The linear term follows from the trace of the leading pole coefficient times $W_{q,p}$, and all higher coefficients are regular because the denominator is nonzero at $E_m$. Thus a sufficiently small nonzero $\varepsilon$ moves $L$ roots by $|\omega|\simeq|\varepsilon\Lambda_{p,q}^{(m)}w_{q,p}^{(m)}|^{1/L}$. The other $M-L$ remain at $E_m$. A nonzero minor of size $MN-1$ at zero perturbation persists by continuity, so nullity is at most one. If $L<M$ the pinned roots therefore form a single $J_{M-L}(E_m)$.

For a parasitic reverse link of amplitude $\varepsilon_{\rm back}$
spanning two layers, the isolated-loop estimate above with $q=p+1$
gives the scale comparison
\begin{equation}
 \bigl|\varepsilon_{\rm back}\Lambda_{p,p+1}^{(m)}
 w_{p+1,p}^{(m)}\bigr|^{1/2}\ll r_m^{(s)}.
 \label{eq:reverse_condition}
\end{equation}

This compares separate displacements when the leading pole dominates. The comparison is mode dependent. A reverse link that is weak for one resonance can have a larger projection on a neighboring mode. For a signal intended to split the whole band, the condition must therefore be checked at each bare energy. Near a projection zero, lower poles can matter even for a nonzero projection. The combined response then depends on interference between paths in the full secular equation.

\subsection{Forward connections at equal coupling norms}
\label{app:equal_norm}
Keep the alternating HN layers, $M\ge2$, $N$, and all $g_p\ne0$ fixed. Compare $T_p^{(X)}=g_pX$ at every forward interface for $X=I_N$ and $X=J$. The superscript labels the forward connections only. The return $sW_s$ is identical in the two physical lattices and $b=0$. Both choices have $N$ links per interface. Since $X^\dagger X=I_N$, every singular value of $T_p^{(X)}$ is $|g_p|$. Thus each interface has operator norm $|g_p|$ and Frobenius norm $\sqrt N|g_p|$. The mirror connections can still require longer physical links.

Let $\epsilon_m=(-1)^{m+1}$. At adjacent layers $J\mathsf S_{p+1}=\mathsf S_p J$ and $J\phi_m=\epsilon_m\phi_m$. Since $J$ preserves the norm, $Jr_{D_{p+1},m}=\epsilon_m r_{D_p,m}$. Contracting with the receiving left mode gives $\chi_{p,m}^{(J)}=g_p\epsilon_m$. For corresponding sites, Eq.~\eqref{eq:Km_exact} gives $\chi_{p,m}^{(I)}=g_p\sqrt{K_m}$. Both are nonzero, so Eq.~\eqref{eq:fusion_crit} yields the same Jordan structure. Their products are
\begin{equation}
 A_m^{(X)}=\prod_{p=1}^{M-1}\chi_{p,m}^{(X)}
 =g_{\rm tot}
 \begin{cases}
 K_m^{(M-1)/2}, & X=I_N,\\
 \epsilon_m^{M-1}, & X=J.
 \end{cases}
 \label{eq:equal_transfer}
\end{equation}

The terminal modes depend only on $D_1$ and $D_M$, so $u_s$ in Eq.~\eqref{eq:return_projection} is common to both paths. Take $u_s\ne0$ and let $s\to0$ at fixed size, with the cluster at $E_m$ isolated. Setting $p=1$, $q=M$ in Appendix~\ref{app:a2} gives the local secular equation for $\omega=E-E_m$,
\begin{equation}
 \omega^M=s A_m^{(X)}u_s+O(s\omega)+O(s^2).
 \label{eq:equal_secular}
\end{equation}

Rescaling $\omega$ by $|s|^{1/M}$ makes the error terms subleading. All $M$ roots have leading radius $r_m^{(X)}=|sA_m^{(X)}u_s|^{1/M}$, although their angles can depend on the sign of the product. Dividing the radii cancels both the terminal projection and the forward hopping strengths,
\begin{equation}
 \frac{r_m^{(I)}}{r_m^{(J)}}=K_m^{(M-1)/(2M)}.
 \label{eq:equal_radius}
\end{equation}

For $\xi=0$ the radii coincide. For fixed $\xi>0$ and $q_m$ bounded away from the band edges, Eq.~\eqref{eq:Km_exact} makes the ratio grow as $[e^{(N+1)\xi}/(N+1)]^{(M-1)/M}$ up to bounded factors at fixed $M$. This scaling compares weak-signal coefficients. At fixed nonzero $s$ the clusters can overlap as $N$ grows.

A change of site labels clarifies how this comparison relates to Fig.~\ref{fig:3}(b). Reflecting every even layer maps all $D_p$ to $H_A$ and all mirror interfaces to $g_p I_N$. In these coordinates the return becomes $J^{M-1}W_s$. The mirror cascade is therefore equivalent to the co-directional control with this transformed return. In the original coordinates, a local interface injects the accumulated amplitude at the entrance to the next amplifying path. A mirror interface places it at the far end of that path.

\section{Feedback reduction and parity selection}
\label{app:b}

\subsection{Spectral projections and feedback phase}
\label{app:b1}

Let $a_p^{\rm lay}$ be the $p$th standard basis vector of
$\mathbb{C}^M$. Write $H_M(b)=H_M+b(a_M^{\rm lay}\otimes W)
[(a_1^{\rm lay})^T\otimes I_N]$. For $z\notin\{E_m\}$, factoring out
$z I_{MN}-H_M$ and applying the Weinstein--Aronszajn identity
$\det(I_{MN}-XY)=\det(I_N-YX)$ gives
\begin{equation}
\begin{aligned}
&\det\bigl(z I_{MN}-H_M(b)\bigr)\\
&\quad =\bigl[\det(z I_N-H_0)\bigr]^M\\
&\qquad \times\det\bigl(I_N-b\,G_{1,M}(z)W\bigr).
\end{aligned}
\label{eq:closed_loop}
\end{equation}

The product extends polynomially through each bare level, even when the feedback determinant has a pole. Away from these levels its zeros give Eqs.~\eqref{eq:target_secular} and~\eqref{eq:b_exact}.

For HN chains with $T_p=g_p I_N$, inserting $G_A=S G_0 S^{-1}$ and $G_B=S^{-1}G_0 S$ into Eq.~\eqref{eq:block_resolvent}, interior gauge factors cancel in $H_M^{\mathrm{same}}$, while $H_M^{\mathrm{alt}}$ yields the reflection-path expansion
\begin{equation}
\begin{aligned}
\bigl[G_{1,M}^{\mathrm{alt}}(z)\bigr]_{j_0,j_M} &= g_{\mathrm{tot}} \sum_{j_1,\dots,j_{M-1}=1}^{N} \left(\prod_{p=1}^{M} [G_0(z)]_{j_{p-1},j_p}\right) \\
&\quad \times \exp\!\left[\xi\sum_{p=1}^{M}(-1)^{p-1}(j_{p-1}-j_p)\right],
\end{aligned}
\label{eq:reflection_paths}
\end{equation}
where the reciprocal kernel follows from tridiagonal inversion~\cite{usmani2}. Related end-to-end and multiband Green functions are discussed in Refs.~\cite{xue2,langen}. For $z=2t_{\mathrm{eff}}\cosh\zeta$ ($\zeta=\kappa_0+iq$, $\kappa_0>0$),
\begin{equation}
\begin{aligned}
\bigl[G_0(z)\bigr]_{i,j} &= \frac{\sinh(\zeta i_<)\sinh[\zeta(N+1-i_>)]}{t_{\mathrm{eff}}\sinh\zeta\sinh[\zeta(N+1)]} \\
&= O(e^{-\kappa_0|i-j|}),
\end{aligned}
\label{eq:bare_green}
\end{equation}
with $i_<=\min(i,j)$ and $i_>=\max(i,j)$.

For $0<\kappa_0<\xi$, $JH_AJ=H_B$ gives $G_B=JG_AJ$. The complex-symmetric operator $\mathcal X=G_AJ=\mathcal X^T$ yields the finite-$N$ identity
\begin{equation}
\frac{G_{1,M}^{\mathrm{alt}}(z)}{g_{\mathrm{tot}}} = {\mathcal X}(z)^M J^{M\bmod 2}.
\label{eq:reflection_power}
\end{equation}

Thus matched broadband feedback yields $g_{\rm tot}\mathcal X^M$ and mismatch leaves a final factor $J$.

From Eq.~\eqref{eq:bare_green}, $G_A(z)=\alpha_N(z) u v^T + R_A(z)$ and hence
\begin{equation}
{\mathcal X}(z) = \alpha_N(z)\, u u^T + R_A(z) J,
\label{eq:boundary_rank_one}
\end{equation}
where $v=Ju$ and
\begin{align}
\alpha_N(z)&\equiv\frac{e^{\xi(N+1)}}{t_{\mathrm{eff}}\sinh\zeta\sinh[\zeta(N+1)]}
\nonumber\\
&\sim\frac{2\,e^{(\xi-\zeta)(N+1)}}{t_{\mathrm{eff}}\sinh\zeta},
\label{eq:alpha_N}\\
u_j &\equiv \sinh[\zeta(N+1-j)]\,e^{-\xi(N+1-j)}. \label{eq:boundary_vector}
\end{align}

Equation~\eqref{eq:bare_green} gives $[R_A]_{ij}=0$ for $i\ge j$ and $|[R_A]_{ij}|\le C e^{-a(j-i)}$ for $i<j$, where $a=\xi-\kappa_0>0$. Row and column sums are uniformly bounded, hence $\|R_AJ\|_2=O(1)$.

Set $r_0=e^{-2\xi}$ and $S_N=u^Tu$. The transpose here is essential. With $0<\kappa_0<\xi$, summing the three geometric series in $\sinh^2(j\zeta)$ gives
\begin{equation}
\lim_{N\to\infty}S_N=
\frac{r_0(1+r_0)\sinh^2\zeta}
{(1-r_0)(1-r_0e^{2\zeta})(1-r_0e^{-2\zeta})}.
\label{eq:transpose_limit}
\end{equation}

The limit is nonzero (negative at $q=\pi/2$). Hence $P_0=uu^T/S_N$ is uniformly bounded for large $N$ and $\mathcal X/(\alpha_NS_N)=P_0+O(e^{-aN})$. On $|w-1|=1/2$ the bounded resolvent of $P_0$ permits a Neumann expansion. Contour integration yields a rank-one projection $P=P_0+O(e^{-aN})$ and $\lambda=\alpha_NS_N[1+O(e^{-aN})]$. For $Q=I_N-P$, $QP_0=O(e^{-aN})$ implies $Q{\mathcal X}Q=O(1)$. At fixed $M$,
\begin{equation}
{\mathcal X}^M=\lambda^M P+(Q{\mathcal X}Q)^M.
\label{eq:spectral_power}
\end{equation}

Let $S_\infty=\lim S_N$, $U_\infty=\lim\|u\|_2^2$, and $\mathcal L=2e^a|S_\infty|/(t_{\rm eff}|\sinh\zeta|)$. The norm prefactor is
\begin{equation}
 C_M=\mathcal L^M\frac{U_\infty}{|S_\infty|}.
 \label{eq:norm_prefactor}
\end{equation}

Both sums converge since $a>0$. We have $|\lambda|e^{-aN}\to\mathcal L$ and $\|P\|_2\to U_\infty/|S_\infty|$. The longest block thus has norm asymptotic to $|g_{\rm tot}|C_M e^{MaN}$. All shorter blocks together contribute at most $O(e^{(M-1)aN})$ at fixed $M,g_p$, proving Eq.~\eqref{eq:norm_alt}. For the co-directional scaling in Eq.~\eqref{eq:norm_same}, the corresponding block is proportional to $G_A^M=(-1)^{M-1}\partial_z^{M-1}G_A/(M-1)!$. Differentiating the exponential in $\alpha_N$ produces $N^{M-1}$, with nonzero leading coefficient since $\partial_z\zeta\ne0$. Derivatives of the localized vectors are bounded, as are those of the remainder by analyticity in a fixed neighborhood within $0<\kappa_0<\xi$.

The matched broadband loop has dominant eigenvalue $g_{\rm tot}\lambda^M$. The matched corner samples $g_{\rm tot}[{\mathcal X}^M]_{NN}$, whose leading value is $g_{\rm tot}\alpha_N^M S_N^{M-1}u_N^2$ with relative error $O(e^{-aN})$. Here $u_N=e^{-\xi}\sinh\zeta\ne0$.

For a mismatched broadband loop, put $\tau=\mathrm{Tr}(PJ)$. The product-to-sum identity gives
\begin{equation}
 \alpha_N v^Tu=
 \frac{N\coth[(N+1)\zeta]}{2t_{\rm eff}\sinh\zeta}+O(1).
\label{eq:boundary_overlap}
\end{equation}

Since $P-P_0$ has rank at most two, the trace error is bounded by $2\|P-P_0\|_2$. Hence $\tau=(v^Tu/S_N)[1+O(1/N)]$ and $|\tau|=\Theta(Ne^{-aN})$.

To control the small trace, set $T=PJ/\tau$, $\mu=\lambda^M\tau$ and $R=(Q\mathcal X Q)^MJ$. Then $\mathcal X^MJ=\mu T+R$ with $T^2=T$. The resolvent of $\mu T$ is $(I-T)/w+T/(w-\mu)$. Outside disks about 0 and $\mu$ of radius $d=3(1+\|T\|_2)(1+\|R\|_2)$, a Neumann series excludes eigenvalues of $\mu T+\theta R$ for $0\le\theta\le1$. Since $\|T\|_2=O(e^{aN}/N)$ and $\|R\|_2=O(1)$, the ratio $d/|\mu|=O(N^{-2}e^{-(M-2)aN})$ vanishes for fixed $M\ge2$. Continuity preserves exactly one eigenvalue in the separated disk about $\mu$. Restoring $g_{\rm tot}$ gives
\begin{equation}
 g_{\rm tot}(\alpha_NS_N)^{M-1}
 (\alpha_N v^Tu)[1+O(N^{-1})],
\label{eq:mismatch_eig}
\end{equation}
which proves Eq.~\eqref{eq:b_asymp} also for the mismatched case. More explicitly, for $\rho_W=\rho(G_{1,M}W)/|g_{\rm tot}|$ the broadband limits are
\begin{align}
 e^{-MaN}\rho_{\rm matched}&\longrightarrow\mathcal L^M,\label{eq:radius_matched}\\
 \frac{e^{-(M-1)aN}}{N}\rho_{\rm mismatched}&\longrightarrow\frac{\mathcal L^{M-1}}{2t_{\rm eff}|\sinh\zeta|}.\label{eq:radius_limits}
\end{align}

These limits give the horizontal lines in Supplemental Fig.~S1(a,b).

On $\mathrm{Im}\,z=\Gamma$ we have $\sinh\kappa_0=\sinh\kappa_*/\sin q$ for $0<q<\pi$. Thus $\xi-\kappa_0$ is maximal at $q=\pi/2$, although finite-size prefactors can shift the minimum in Eq.~\eqref{eq:stability_radius}.

Let $\Sigma=\mathrm{diag}((-1)^j)_{j=1}^N$.
At $z^*=i\Gamma$, the real matrix $H_A$ satisfies
$\Sigma H_A\Sigma=-H_A$, so
$\overline{G_A}=-\Sigma G_A\Sigma$ and
$\Sigma J\Sigma=(-1)^{N+1}J$. Thus ${\mathcal X}=G_AJ$ obeys
$\overline {\mathcal X}=(-1)^N\Sigma {\mathcal X}\Sigma$. By Eq.~\eqref{eq:reflection_power},
the normalized broadband loop
$Y=G_{1,M}^{\rm alt}(z^*)W/g_{\rm tot}={\mathcal X}^M J^h$
satisfies
\begin{equation}
  \overline Y=(-1)^{MN+h(N+1)}\Sigma Y\Sigma,
\label{eq:conjugation}
\end{equation}
where $h=0$ for matched and $h=1$ for mismatched broadband feedback. With $\chi=(-1)^{MN+h(N+1)}$, the partner of an eigenpair $(\nu,y)$ is $(\chi\overline\nu,\Sigma\overline y)$. A unique dominant eigenvalue must therefore be real for $\chi=1$ or imaginary for $\chi=-1$. The same constraint holds for $[\mathcal X^M]_{NN}$ with $h=0$. For large $N$ at $q=\pi/2$, the leading terms $\alpha_NS_N$ and $\alpha_Nu_N^2$ have phase $-N\pi/2$, while $\alpha_N v^Tu$ has phase $-\pi/2$. These fix the sign on the selected axis. Taking the reciprocal and restoring $g_{\rm tot}$ proves Eq.~\eqref{eq:phase_law}.

At $M=N=2$, $W=I_2$, $t=g=1$ and $\delta=1/2$, Eq.~\eqref{eq:closed_loop} makes $b$ an eigenvalue of $(i\Gamma I_2-H_B)(i\Gamma I_2-H_A)$. Its half-trace is $5/4-\Gamma^2$ and its determinant is $(\Gamma^2+3/4)^2$, giving
\begin{equation}
 b_\pm=5/4-\Gamma^2\pm\sqrt{1-4\Gamma^2}.
 \label{eq:phase_example_roots}
\end{equation}

The two positive solutions merge at $\Gamma=1/2$ and then form an equal-modulus conjugate pair. At $\Gamma=3/4$ they are $11/16\pm i\sqrt5/2$, with phases $\pm58.4^\circ$ instead of the large-$N$ extrapolation of zero. Thus $0<\Gamma<2\delta$ alone does not guarantee phase locking. Figure~\ref{fig:3}(e) uses $\Gamma\simeq0.482$, below this crossover.

Finally, for $b\ne0$, $z\notin\{E_m\}$ and even $M=2k$ with uniform $W=I_N$, defining $T(z)\equiv G_0(z)S^{-2}G_0(z)S^2$ with eigenvalues $\{\mu_\nu(z)\}_{\nu=1}^N$, the similarity $G_{1,2k}^{\mathrm{alt}}(z)=g_{\mathrm{tot}} S[T(z)]^k S^{-1}$ reduces the secular condition from Eq.~\eqref{eq:closed_loop} at any finite $N$ to
\begin{equation}
\begin{aligned}
&\prod_{\nu=1}^{N}\!\bigl(1 - b\,g_{\mathrm{tot}}\,\mu_\nu(z)^k\bigr) = 0 \\
&\ \Longleftrightarrow\ \exists\,\nu,q:\ \mu_\nu(z) = (b\,g_{\rm tot})^{-1/k} e^{2\pi i q/k},
\end{aligned}
\label{eq:even_reduction}
\end{equation}
where $1\le\nu\le N$ and $0\le q<k$ are integers. The corresponding product of $k$ double-chain characteristic polynomials extends to all $z$ by polynomial identity.

The diagonal sublattice operator $\Pi_{\rm sub}$ with entries $(-1)^{p+j}$ at site $j$ of layer $p$ reverses every intrachain and forward hopping, giving $\Pi_{\rm sub}H_M\Pi_{\rm sub}^{-1}=-H_M$ and
\begin{equation}
 \Pi_{\rm sub}F(I_N)\Pi_{\rm sub}^{-1}=(-1)^{M-1}F(I_N).
 \label{eq:sublattice_action}
\end{equation}

Hence only even $M$ preserves the $E\mapsto-E$ symmetry under uniform feedback.

\subsection{Same-site signal projection}
\label{app:b2}

For $0<\delta<t$ and $W_s=e_{j_0}e_{j_0}^T$, equal gauge norms cancel in Eq.~\eqref{eq:return_projection}. The factor multiplying $\phi_{m,j_0}^2$ is $S_{j_0,j_0}^2=e^{(2j_0-N-1)\xi}$ for even $M$ and unity for odd $M$. At fixed $N$ define $\mathcal P_m(W)=\lim_{s\to0^+}s^{1-1/M}S_m(W)=|A_mu_m(W)|^{1/M}$ from Eq.~\eqref{eq:puiseux_S}. For $\sin(j_0q_m)\ne0$,
\begin{equation}
\left[\frac{\mathcal P_m(e_{j_0}e_{j_0}^T)}{\mathcal P_m(I_N)}\right]^M
=\phi_{m,j_0}^2
\begin{cases}
 e^{(2j_0-N-1)\xi}/\sqrt{K_m},&M\ \text{even},\\
 1,&M\ \text{odd}.
\end{cases}
\label{eq:local_uniform_ratio}
\end{equation}

Nodes suppress the leading term, as at the center of an odd chain for even $m$. At even order the ratio contains $e^{-2\xi(N-j_0)/M}$ and equals $w_{m,N}^{1/M}\le1$ at $j_0=N$ (Sec.~\ref{sec:sensing}). Standing-wave weights can make it nonmonotonic. At fixed order, nonzero forward couplings and fixed distance from the right edge, the nonnodal coefficient grows as $e^{\xi N}$ for even $M$ and $e^{(1-1/M)\xi N}$ for odd $M$, up to algebraic factors.
\subsection{Feedback costs at a prescribed energy}
\label{app:cost}
Take $z^*=i\Gamma$ with $0<\kappa_*<\xi$ and keep $M\ge2$ and all nonzero $g_p$ fixed. Let $b_{\rm mat}$ and $b_{\rm cor}$ be minimum-modulus complex amplitudes for the matched broadband and matched corner profiles of Eq.~\eqref{eq:Meff_def}. Write $\varepsilon_*=\varepsilon_{\rm pseudo}^{\rm alt}(z^*)$ and $a=\xi-\kappa_*$. We first compare operator norms.

For a rank-one return $W=e_i e_N^T$, the only possible nonzero eigenvalue of the loop is $e_N^T G_{1,M}e_i$. Choosing $i=N$ for even $M$ and $i=1$ for odd $M$ cancels the final reflection in Eq.~\eqref{eq:reflection_power}. With $\lambda$ and $P$ as in Eq.~\eqref{eq:spectral_power}, this gives
\begin{equation}
 e_N^T G_{1,M}e_i=g_{\rm tot}\bigl[\lambda^M P_{NN}+O(1)\bigr],
 \label{eq:cost_projection}
\end{equation}
where $P_{NN}=u_N^2/S_N+O(e^{-aN})$ involves a transpose before taking moduli. The matched broadband eigenvalue is $g_{\rm tot}\lambda^M$. Dividing both loop radii and the full resolvent norm by $|g_{\rm tot}|\mathcal L^Me^{MaN}$ gives the respective limits $|u_N|^2/|S_\infty|$, 1 and $U_\infty/|S_\infty|$ for corner, broadband and unrestricted perturbations [Eq.~\eqref{eq:norm_prefactor}]. Taking inverse ratios yields
\begin{align}
 \frac{|b_{\rm mat}|}{\varepsilon_*}&\to\frac{U_\infty}{|S_\infty|},\label{eq:cost_ratios}\\
 \frac{|b_{\rm cor}|}{\varepsilon_*}&\to\frac{U_\infty}{|u_N|^2},\label{eq:cost_corner}\\
 \frac{|b_{\rm cor}|}{|b_{\rm mat}|}&\to\frac{|S_\infty|}{|u_N|^2}.\label{eq:cost_relative}
\end{align}

Restricting the admissible perturbations gives $\varepsilon_*\le\min(|b_{\rm mat}|,|b_{\rm cor}|)$ at every $N$, assigning infinite cost to an unreachable target. This bound leaves the two structured costs unordered. Its limiting form also follows from $U_\infty\ge\max(|S_\infty|,|u_N|^2)$.

At $\zeta=\kappa_*+i\pi/2$ put $r_0=e^{-2\xi}$ and $r_\pm=r_0e^{\pm2\kappa_*}$. Since $|\sinh(j\zeta)|^2=[\cosh(2j\kappa_*)-(-1)^j]/2$, summing the geometric series gives $4U_\infty=r_+/(1-r_+)+r_-/(1-r_-)+2r_0/(1+r_0)$. Substitution of Eq.~\eqref{eq:transpose_limit} and $|u_N|^2=r_0\cosh^2\kappa_*$ into Eq.~\eqref{eq:cost_relative} gives
\begin{equation}
 \lim_{N\to\infty}\frac{|b_{\rm cor}|}{|b_{\rm mat}|}
 =\frac{1+r_0}{(1-r_0)[1+2r_0\cosh(2\kappa_*)+r_0^2]} .
 \label{eq:cost_target}
\end{equation}

Call this limit $R_\infty$. Using $r_0=(t-\delta)/(t+\delta)$ and $\Gamma=2t_{\rm eff}\sinh\kappa_*$ gives $(1+r_0)/(1-r_0)=t/\delta$ and $(1+r_0)^2+4r_0\sinh^2\kappa_*=(4t^2+\Gamma^2)/(t+\delta)^2$. Hence
\begin{equation}
R_\infty=\frac{t(t+\delta)^2}{\delta(4t^2+\Gamma^2)}.
 \label{eq:cost_physical}
\end{equation}

Indeed $R_\infty-1=[t(t-\delta)^2-\delta\Gamma^2]/[\delta(4t^2+\Gamma^2)]$ decreases strictly for $\Gamma>0$ and vanishes at $\Gamma_c=(t-\delta)\sqrt{t/\delta}$. The crossing lies in $0<\Gamma<2\delta$ precisely when $\Gamma_c<2\delta$, or, with $d=\delta/t$,
\begin{equation}
 (1-d)^2<4d^3
 \iff d>d_c,\quad
 d_c\simeq0.4320408 .
 \label{eq:cost_criterion}
\end{equation}

Since $4d^3-(1-d)^2$ rises from $-1$ to $4$ with derivative $12d^2+2(1-d)>0$, its zero $d_c$ is unique. For $d\le d_c$ broadband feedback costs less throughout the open interval. For $d>d_c$ the corner costs less precisely above $\Gamma_c$. At $d=1/2$, $\Gamma_c/t=1/\sqrt2$ and $\kappa_*/\xi\simeq0.724$.

At the target of Fig.~\ref{fig:3}(c) the ordering reverses three times over $N=4,\ldots,8$ for $M=3$ (Supplemental Sec.~S3). Even a corner favored asymptotically can fail at finite size. For $N=2$, $M=3$, $t=g=1$ and $\delta=1/2$, cubing $\mathcal X=G_A(i\Gamma)J$ gives $(\mathcal X^3)_{22}=(28\Gamma^2-27)/[8(\Gamma^2+3/4)^3]$. At $\Gamma=\sqrt{27/28}$ the corner loop has zero spectral radius while $\mathcal X^3$ is invertible and Eq.~\eqref{eq:cost_physical} gives $R_\infty=126/139<1$.

The limit in Eq.~\eqref{eq:cost_target} is taken at fixed target and need not be uniform as $\kappa_*\to\xi$. In Frobenius norm the broadband perturbation costs $\sqrt N\,|b_{\rm mat}|$ and a corner costs $|b_{\rm cor}|$. All these comparisons allow the feedback phase to vary. Finding the first instability along a real feedback path requires a separate search.
\section{Weak signals and static perturbations}
\label{app:c}

\subsection{Puiseux expansion and finite-size estimates}
\label{app:c1}

Fix $N$ and write $z=E_m+\omega$. Divide the characteristic polynomial of $H_M+sF(W_s)$ by the constant $\prod_{n\ne m}(E_m-E_n)^M$ and call the result $p_m(\omega,s)$. At $s=0$ its leading term is $\omega^M$. From Eq.~\eqref{eq:closed_loop}, its derivative with respect to $s$ at zero is $-p_m(\omega,0)\mathrm{Tr}[G_{1,M}(z)W_s]$ for $\omega\ne0$. Equation~\eqref{eq:pole_block} gives the finite limit $-A_mu_s$ of this derivative as $\omega\to0$. Polynomial analyticity then yields
\begin{equation}
\begin{aligned}
 p_m(\omega,s)={}&\omega^M-sA_mu_s+O(\omega^{M+1})\\
 &+O(s\omega)+O(s^2).
\end{aligned}
\label{eq:local_polynomial}
\end{equation}

With $s=\epsilon^M$ and $\omega=\epsilon y$, division by $\epsilon^M$ gives $y^M-A_mu_s+O(\epsilon)=0$ for bounded $y$. When $A_mu_s\ne0$, each limiting root is simple. The implicit function theorem gives an $O(\epsilon)$ correction to $y$, proving Eqs.~\eqref{eq:puiseux_E} and~\eqref{eq:puiseux_S}. The identical argument on layers $p,\ldots,q$ replaces $M$ by $L$ and $A_mu_s$ by $\Lambda_{p,q}^{(m)}w_{q,p}^{(m)}$.

Put $A=H_A$ and
\begin{equation}
 P(z,r)=\det[(zI_N-A)^T(zI_N-A)-r I_N].
\label{eq:collision_poly}
\end{equation}

With uniform feedback and $g=1$, elimination gives $P(z,s)$ at order two and $P(z,\sqrt s)P(z,-\sqrt s)$ at order four [Eq.~\eqref{eq:even_reduction}]. The transpose leaves $z$ unconjugated. The positive factor inherits the first double-chain collision at $s=[s_{{\rm col},2}^{(+)}]^2$. For Fig.~\ref{fig:4}(a), the full discriminant excludes earlier collisions within the negative factor or between factors (Supplemental Sec.~S3), so $s_{{\rm col},4}^{(+)}=[s_{{\rm col},2}^{(+)}]^2$ for these parameters.

At fixed $N$, equalizing the hoppings around the loop by layer rescaling gives eigenvalue moduli of order $(s g_{\rm tot})^{1/M}$ for large positive loop product. To bound imaginary parts at $M=4$, fix $\gamma=(s g_{\rm tot})^{1/4}>0$. Rescale the two double-chain sectors to equal interlayer hoppings $\gamma$ and $i\gamma$, respectively. With $A_{\rm im}=(A-A^\dagger)/(2i)$ the positive sector has Hermitian imaginary part $\sigma_z\otimes A_{\rm im}$, where $\sigma_z$ acts on the layers. Its norm $2\delta\cos[\pi/(N+1)]<2\delta$ for $\delta>0$ also bounds $|\mathrm{Im}\,E|$ for $M=2$ and $sg_1>0$. The negative sector adds $\gamma\sigma_x\otimes I_N$. The two Pauli terms anticommute, so squaring gives a bound including boundary states,
\begin{equation}
 \max_j\mathrm{Im}\,E_j\le
 \sqrt{4\delta^2\cos^2[\pi/(N+1)]+\gamma^2}.
\label{eq:imag_bound_four}
\end{equation}

At $M=4$, $t=g=1$, $\delta=0.5$ and $s=0.1$, the maximum imaginary part increases from $0.8853$ at $N=6$ to $1.1320$ at $N=120$, exceeding $2\delta$. Supplemental Sec.~S3 discusses the approach to the bulk limit.

For the bulk set $H_A(\beta)=(t-\delta)\beta+(t+\delta)\beta^{-1}$ and $H_B(\beta)=H_A(\beta^{-1})$. The equation $[z-H_A(\beta)][z-H_B(\beta)]=\pm\gamma^2$ has two reciprocal root pairs. At fixed nonzero coupling, equality of the middle moduli~\cite{yokomizo2019,yanggbz} forces both to unity. In the negative sector at $z=i\sqrt{4\delta^2+\gamma^2}$, $y=\beta+\beta^{-1}$ obeys $y(t_{\rm eff}^2y-2tz)=0$. Hence $\beta=\pm i$ lie between the other two roots in modulus, attaining the limiting bound. Taking $N\to\infty$ first differs from taking $s\to0$ at fixed $N$.

For $X=(N+1)\xi\ll1$, expanding the centered sum in Eq.~\eqref{eq:overlap_sum} eliminates odd powers and gives
\begin{equation}
 K_m(\xi)=1+4\sigma_{x,m}^2\xi^2+O(N^4\xi^4),
 \label{eq:weak_gauge}
\end{equation}
where $\sigma_{x,m}^2=[(N+1)^2+2]/12-1/(2\sin^2 q_m)$. At the band center $\mathcal F(\pi/2,\xi)$ is independent of $N$. Thus $\partial_N\ln(\sinh X/X)=\xi(\coth X-1/X)$ directly gives Eq.~\eqref{eq:env_slope}.

The largest ratio of splitting radius to level spacing need not occur at the band center. To see which modes control Eq.~\eqref{eq:overlap_ratio}, consider matched broadband feedback at fixed $\xi>0$ and set $h=\pi/(N+1)$. Reflection reduces the problem to $h\le q_m\le\pi/2$. For $m\ge2$ a nearest neighbor lies towards the band edge, giving the exact gap $d_m=4t_{\rm eff}\sin(h/2)\sin(q_m-h/2)$. At $m=1$ the only neighbor is $m=2$, so $d_1=4t_{\rm eff}\sin(h/2)\sin(3h/2)$. Thus the former expression is a lower bound throughout this half of the band.

Since $\sin(q_m-h/2)\ge\sin(q_m/2)\ge\tfrac12\sin q_m$, the gap is bounded below by a positive constant times $h\sin q_m$. Equation~\eqref{eq:Km_exact} bounds $e^{-X}\sqrt{K_m}$ above by a constant times $h\sin^2 q_m$. Both constants are independent of $N$ and $m$ at fixed $t,\delta$. Hence $e^{-X}\sqrt{K_m}/d_m=O(\sin q_m)$ uniformly near either band edge. The boundary weight vanishes faster than the spacing, so modes approaching an edge cannot set the leading maximum.

Away from both edges the spacing $d_m\sim 2t_{\rm eff}h\sin q_m$ holds uniformly as $N\to\infty$. The allowed wave numbers become dense there. For $X=(N+1)\xi\gg1$, the matched projection $|u_s|=\sqrt{K_m}$ therefore leads to the continuum maximum of
$\sqrt{K_m}/d_m\sim [\coth\xi/(4\pi t_{\rm eff})]\,e^X\sin q_m/(\sin^2q_m+\sinh^2\xi)$.
With $y=\sin q_m$, the derivative of the factor
$y/(y^2+\sinh^2\xi)$ has the sign of $\sinh^2\xi-y^2$.
On $0<y\le1$ this gives
\begin{equation}
 \sin q_*=
 \begin{cases}
 \sinh\xi=\delta/t_{\mathrm{eff}}, & 0<\delta\le t/\sqrt{2},\\
 1, & t/\sqrt{2}<\delta<t.
 \end{cases}
 \label{eq:bottleneck}
\end{equation}

For $0<\delta\le t/\sqrt2$, the maximum is
$(2\sinh\xi)^{-1}$. Substituting $\cosh\xi=t/t_{\rm eff}$
and $\sinh\xi=\delta/t_{\rm eff}$ reduces the prefactor to
$t/(8\pi\delta^2)$. Setting $\eta_{\rm P}(N,M,s)=\eta_0$
then gives Eqs.~\eqref{eq:etaP_cf} and~\eqref{eq:NP_cf}.

For $W_s\in\{I_N,J\}$, $s,g>0$ and $M\ge2$, Eqs.~\eqref{eq:loop_projections}, \eqref{eq:puiseux_E} and~\eqref{eq:uI_uJ} give
\begin{equation}
r_m^{(s)}
=
g\left(\frac{s}{g}\right)^{1/M}
K_m^{M_{\rm eff}/(2M)}.
\label{eq:radius_general}
\end{equation}

At fixed $\xi>0$, a mode at or nearest the band center provides a lower bound on $\eta_{\rm P}$ with exponential rate $(M_{\rm eff}/M)\xi$. For all modes, $\sqrt{K_m}\le e^{(N-1)\xi}$ and $d_m^{-1}=O(N^2)$. Consequently, maximizing the radius-to-spacing ratio over the band changes its exponential dependence by at most algebraic factors. Substituting Eq.~\eqref{eq:radius_general} into Eq.~\eqref{eq:overlap_ratio} yields
\begin{equation}
\begin{aligned}
\ln\eta_{\rm P}
&=
\frac{1}{M}\ln\!\left(\frac{s}{g}\right)
+\frac{M_{\rm eff}}{M}\xi N\\
&\quad+O(\ln N).
\end{aligned}
\label{eq:etaP_general}
\end{equation}

For a fixed positive tolerance $\eta_0\ll1/2$, setting $\eta_{\rm P}=\eta_0$ in Eq.~\eqref{eq:etaP_general} gives the leading isolation length in the weak-signal limit,
\begin{equation}
N_{\rm P}
=
\frac{\ln(g/s)}{M_{\rm eff}\xi}
+O\!\left(\ln\ln(g/s)\right).
\label{eq:NP_general}
\end{equation}

Here $s/g\to0$ at fixed $M,\xi>0,t,g,\eta_0$. The prefactors and gaps affect logarithmic corrections, and integer rounding changes the first crossing by $O(1)$.

\subsection{Noise normalization and channel shifts}
\label{app:c2}

Disorder can be studied through extreme Green-function entries~\cite{xue3}. For a specified level, shared on-site disorder (Sec.~\ref{sec:snr_gateways}) gives $\delta E=\sum_j\phi_{m,j}^2\nu_j$ to first order because the two site gauges cancel. With $\mathrm{Var}(\nu_j)=\alpha^2/3$ we obtain
\begin{equation}
\Delta E_{\mathrm{on}} = \alpha\sqrt{\frac{1}{3}\sum_{j=1}^{N}\phi_{m,j}^4},
\label{eq:onsite_rms}
\end{equation}
independent of $M$ and $\delta$ to first order. The sum of $\sin^4(jq_m)$ is $3(N+1)/8$ away from zero energy and $(N+1)/2$ at the odd-$N$ zero mode. For the noise-only problem at $b=s=0$, the common diagonal potential commutes with every layer gauge. Each disordered block is therefore similar to the same reciprocal chain. Block triangularity makes the spectrum of $H_M+V_{\rm on}$ independent of $M$ apart from multiplicities, to all orders in the shared potential. Higher orders can restore a dependence on $\delta$ through $t_{\rm eff}$. A return link breaks the triangular structure and removes this argument for order independence.

For independent disorder in each layer, let $V_{\rm ind}=\bigoplus_{p=1}^M V_p$, where $V_p=\mathrm{diag}(\nu_{p,1},\ldots,\nu_{p,N})$ and the $\nu_{p,j}$ are independent and uniform on $[-\alpha,\alpha]$. Write $D'_p=\mathsf S_p(H_0+V_p)\mathsf S_p^{-1}$. The level continued from $E_m$ has exact shift $\delta E_{p,m}\equiv E_m(D'_p)-E_m$. Its expansion $\delta E_{p,m}=\sum_j\phi_{m,j}^2\nu_{p,j}+O(\alpha^2)$ gives the first-order RMS $\Delta E_{\rm on}$.
At fixed size and $\alpha\ll d_m$, the reciprocal eigenvectors
change by $O(\alpha/d_m)$. Retaining the shifted poles and
the clean residues in Eqs.~\eqref{eq:block_resolvent}
and~\eqref{eq:closed_loop} gives the leading local equation
for a simultaneous signal $sF(W_s)$,
\begin{equation}
 \prod_{p=1}^{M}(\omega-\delta E_{p,m}) = s A_m u_s,
\label{eq:independent_sec}
\end{equation}
for $|\omega|,|\delta E_{p,m}|\ll d_m$ and $A_mu_s\ne0$. Within this approximation a common shift translates the star rigidly. For $\delta_p=\delta E_{p,m}$ and $\max_p|\delta_p|\ll r_m^{(s)}$ the first-order translation is $M^{-1}\sum_p\delta_p$. The full problem also perturbs the residues.

For a distinct level $\delta_p$ put $\omega=\delta_p+h$.
The local equation gives $h\prod_{q\ne p}(\delta_p-\delta_q+h)=sA_mu_s$.
Its linear estimate $h_p=sA_mu_s/\prod_{q\ne p}(\delta_p-\delta_q)$
is self-consistent for fixed $M$ when
$|h_p|\ll\min_{q\ne p}|\delta_p-\delta_q|$.
For typical gaps of order $\Delta E_{\rm on}\gg r_m^{(s)}$ this
gives $|h_p|/r_m^{(s)}$ of order
$(r_m^{(s)}/\Delta E_{\rm on})^{M-1}$.
Near a collision, coupling between the nearly degenerate roots can change
a real pair into a complex-conjugate pair.

For general matrix noise, let $p_m^{(\Lambda)}(\omega,\eta)$
denote the normalized polynomial of Appendix~\ref{app:c1}
with $sF(W_s)$ replaced by $\eta\Lambda$. For sufficiently small $\omega\ne0$ its first variation is
\begin{equation}
\partial_\eta p_m^{(\Lambda)}(\omega,0)
=-p_m^{(\Lambda)}(\omega,0)\,\mathrm{Tr}[G_M(E_m+\omega)\Lambda].
\label{eq:noise_variation}
\end{equation}

By Eq.~\eqref{eq:pole_block}, only the $(1,M)$ resolvent block has a pole of order $M$. The limit of the right-hand side is $-A_m\ell_{D_M,m}^\dagger\Lambda_{M,1}r_{D_1,m}$. At fixed size, a perturbation of norm $\eta\|\Lambda\|$ sufficiently small displaces the local roots by at most $C(\eta\|\Lambda\|)^{1/M}$, as follows by excluding points with $\eta\|\Lambda\|\|G_M(z)\|<1$. This bound gives an integrable majorant for the rescaled second moment within the local regime. Outside it the Gaussian tail and the linear norm bound on eigenvalues give a vanishing contribution. Thus the leading RMS follows from the projected Gaussian variable.

For real Gaussian entries, Eq.~\eqref{eq:noise_scales} gives $\sigma=\sqrt{K_m}$ at either parity. At $b=0$ the magnitude $(|A_m|\eta\sigma|Z|)^{1/M}$ has RMS $c_M(|A_m|\eta\sigma)^{1/M}$, with $c_M=[2^{1/M}\Gamma(1/M+1/2)/\sqrt{\pi}]^{1/2}$. This yields Eq.~\eqref{eq:snr_at_b}. The fractional moment depends on the distribution, whereas for independent centered entries the linearized second moment requires only the variances.

At $b=0$ with signal and noise together, the leading local equation is
\begin{equation}
\omega^M=A_m(su_s+\eta\sigma Z).
\label{eq:sim_sec}
\end{equation}

The linearization must be taken about the actual signal-split root. To see why the leading equation suffices, put $s=\epsilon^M$ on a fixed ray, $\omega=\epsilon y$, and $B=\eta\Lambda/s$. Divide the normalized polynomial by $s$. At fixed size it is analytic in $(\epsilon,y,B)$ near each limiting simple root, with leading part $y^M-A_m(u_s+\ell_{D_M,m}^\dagger B_{M,1}r_{D_1,m})$. The implicit function theorem gives a branch $y_k(\epsilon,B)$. Subtracting $y_k(\epsilon,0)$ cancels the deterministic corrections. The remainder after the leading noise term in this difference is $O(|\epsilon|\|B\|+\|B\|^2)$. Thus the leading derivative follows by linearizing Eq.~\eqref{eq:sim_sec} at the leading displacement $\omega_{m,k}^{(0)}$ from Eq.~\eqref{eq:puiseux_E},
\begin{equation}
M\bigl(\omega_{m,k}^{(0)}\bigr)^{M-1}
\delta E_{\mathrm{sim}}\simeq A_m\eta\sigma Z.
\label{eq:sim_linear}
\end{equation}

Substituting $\bigl(\omega_{m,k}^{(0)}\bigr)^M=sA_m u_s$
into Eq.~\eqref{eq:sim_linear} yields Eq.~\eqref{eq:sim_noise_b}.
For $A_mu_s\ne0$ and $\eta\sigma=o(|su_s|)$ the expansion is uniform on $\|B\|\le c$ for small fixed $c$. On the complement the local bound $O((|s|+\eta\|\Lambda\|)^{1/M})$, divided by $|s|^{1/M}\eta/|s|$, has a vanishing tail second moment by Gaussian decay as $|s|/\eta\to\infty$. Outside the cluster regime the global norm bound used above applies. With $\mathbb E|Z|^2=1$ and $|\omega_{m,k}^{(0)}|=r_m^{(s)}$ we obtain
\begin{equation}
\mathrm{RMS}(\delta E_{\mathrm{sim}})
\simeq \frac{r_m^{(s)}}{Mx}.
\label{eq:sim_rms}
\end{equation}

Since $s\partial_s\omega_{m,k}^{(0)}=\omega_{m,k}^{(0)}/M$, the local ratio in Eq.~\eqref{eq:sim_noise_c} is phase independent. Using $r_m^{(s)}$ in the numerator gives $Mx$ to leading order.

In the weak-bias limit of Eq.~\eqref{eq:snr_off_a}, let $\omega_{m,k}^{(b)}$ be the root of $(\omega_{m,k}^{(b)})^M=A_m b u_b$ corresponding to branch $k$. For the simple eigenvalue $E_{m,k}(b,s)$ of $H_b+sF(W_s)$ define $S_{\mathrm{off}}(b;M,N)=\bigl|\left.\partial_s E_{m,k}(b,s)\right|_{s=0}\bigr|$, with $m,k$ implicit. Linearizing the modal equation $(\omega_{m,k}^{(b)}+\delta E)^M=A_m(b u_b+s u_s+\eta\sigma Z)$ gives
\begin{align}
 S_{\rm off}(b;M,N)&\simeq\frac{|A_m|^{1/M}}{M}\frac{|u_s|}{|b u_b|^{1-1/M}},\label{eq:independent_bias}\\
 \Delta E_{\rm noise,rms}^{\rm off}&\simeq\frac{|A_m|^{1/M}}{M}\frac{\eta\sigma}{|b u_b|^{1-1/M}}.\label{eq:bias_rms}
\end{align}

Taking the ratio of the signal shift $|s|S_{\rm off}$ to the noise RMS cancels the leading bias dependence and yields Eq.~\eqref{eq:snr_off_a}. Comparing with the zero-bias RMS gives Eq.~\eqref{eq:snr_off_b}. In the modal limit a single odd-order cross-edge signal $e_1e_N^T$ retains the fraction $|(S\phi_m)_N|^2/\|S\phi_m\|_2^2$ of the projected optimum.

At finite bias, especially near a node, the full first variation of a simple root is $L^\dagger\Omega R/(L^\dagger R)$ for noise and $sL^\dagger F(W_s)R/(L^\dagger R)$ for the signal. Independence and unit entry variance give $\mathbb E|L^\dagger\Lambda R|^2=\|L\|_2^2\|R\|_2^2$, yielding Eq.~\eqref{eq:cs_bound_a}. Appendix~\ref{app:matched} evaluates this ratio for matched broadband signals on simple real and nonreal branches.

For the single return in Fig.~\ref{fig:5}(d), take
$V_{M,1}^{(i,j)}=\eta(\mathsf{E}_{M,1}\otimes e_i e_j^T)$
with nonzero modal projection. Replacing $\eta\sigma$
in Eq.~\eqref{eq:bias_rms} by
$\eta|(\ell_{D_M,m}^\dagger)_i(r_{D_1,m})_j|$
gives the leading mode-resolved shift
\begin{equation}
\begin{aligned}
|\delta E_m^{(i,j)}| &\simeq \frac{1}{M}|A_m|^{1/M}|b|^{-(1-1/M)}|u_b|^{-(1-1/M)} \\
&\quad \times \eta\,\bigl|(\ell_{D_M,m}^\dagger)_i(r_{D_1,m})_j\bigr|.
\end{aligned}
\label{eq:single_shift}
\end{equation}

For $W_b\in\{I_N,J\}$, the common factor is
\begin{equation}
 |u_b|^{-(1-1/M)}=
 \begin{cases}
 K_m^{-(M-1)/(2M)}, & \text{matched},\\
 1, & \text{mismatched}.
 \end{cases}
\label{eq:bias_factor}
\end{equation}

Here matched means $I_N$ for even $M$ and $J$ for odd $M$. In particular, even $M$ with $J$ has unit factor. For $M=3$ and $N=7$, the predicted center-mode ratio
of the shift under $W_b=I_N$ to that under $W_b=J$ is
$K_4(7)^{1/3}=3.863$, close to the corresponding
full-spectrum ratio of $3.871$ for $V_{3,1}^{(1,N)}$. If a modal matrix element vanishes, Eq.~\eqref{eq:single_shift} only identifies a missing leading contribution. For a simple biased root the exact derivative in a direction $V$ is $L^\dagger VR/(L^\dagger R)$.
\subsection{Exact linearized SNR at finite bias}
\label{app:matched}
Take $M\ge2$, $D_1=H_A$, $g_p=g>0$ and fixed $b>0$ in the alternating cascade. We linearize the signal and dense noise $\Omega=\eta\Lambda$ at a simple root of $H_b$, keeping the bias exact. Set $W_s=W_\star$ ($I_N$ at even order, $J$ at odd order) and initially allow $W_b\in\{I_N,J\}$.

Let $\mathcal R=J_{\rm lay}\otimes W_\star$ with $J_{\rm lay}$ the layer reversal. This reverses forward hopping and exchanges chain orientations via layer reversal at even $M$ or site reversal at odd $M$. Since $W_\star W_bW_\star=W_b^T$, the orthogonal involution satisfies
\begin{equation}
\mathcal R H_b\mathcal R=H_b^T.
 \label{eq:real_reversal}
\end{equation}

For a real simple eigenvalue choose a real right eigenvector $R$. Here $H_b R=E R$ and $H_b^\dagger L=\overline E L$. Take $L=\mathcal R R$, whence $L_M=W_\star R_1$ and $\|L\|_2=\|R\|_2$. Substituting into Eq.~\eqref{eq:cs_bound_a} gives
\begin{equation}
 \frac{\mathrm{SNR}_{\rm off}^{\rm full}}{|s|/\eta}
 =\frac{|R_1^T W_\star^T W_\star R_1|}{\|R\|_2^2}
 =\frac{\|R_1\|_2^2}{\|R\|_2^2}.
 \label{eq:real_weight}
\end{equation}

The matched signal attains the terminal-weight bound even for a mismatched broadband bias. For a complex root one takes $L=\mathcal R\overline R$ and the numerator becomes $|R_1^T R_1|$, which can be smaller than $\|R_1\|_2^2$.

Now impose $W_b=W_\star$. Define the orthogonal involution $U=\operatorname{diag}(I_N,J,I_N,J,\ldots)$, truncated at layer $M$. Each forward block becomes $gJ$, and the return block becomes $bJ$ for either parity. The diagonal blocks become $H_A$. With $C=g\sum_{p=1}^{M-1}\mathsf E_{p,p+1}+b\mathsf E_{M,1}$, we obtain
\begin{equation}
 UH_bU=I_M\otimes H_A+C\otimes J.
 \label{eq:cyclic_reflection}
\end{equation}

For $Ch=\lambda h$ one has $gh_{p+1}=\lambda h_p$ for $1\le p<M$ and $bh_1=\lambda h_M$. The $M$ distinct roots of $\lambda^M=bg^{M-1}$ give a complete layer basis. Diagonalizing $C$ therefore yields the similarity
\begin{equation}
 H_b\sim\bigoplus_{\lambda^M=bg^{M-1}}(H_A+\lambda J).
 \label{eq:sector_sum}
\end{equation}

A real eigenvalue in a nonreal sector would also occur in the conjugate sector, contradicting simplicity. Thus the simple real eigenvalue belongs to a unique sector with real $\lambda$. Let $v$ be the corresponding eigenvector of $H_A+\lambda J$. Setting $h_1=1$ gives $UR=h\otimes v$. Since each layer transformation preserves its norm,
\begin{equation}
 \frac{\|R_p\|_2^2}{\|R_1\|_2^2}
 =|\lambda/g|^{2(p-1)}
 =(b/g)^{2(p-1)/M}.
 \label{eq:layer_ratio}
\end{equation}

Summing these weights in Eq.~\eqref{eq:real_weight} gives
\begin{equation}
 \mathrm{SNR}_{\rm off}^{\rm full}
 =\frac{|s|}{\eta}
 \left[\sum_{j=0}^{M-1}(b/g)^{2j/M}\right]^{-1}.
 \label{eq:finite_matched}
\end{equation}

The spatial mode cancels, so the fraction is independent of $N$ on simple real branches. It equals $g/(g+b)$ at $M=2$, $1/M$ at $b=g$, and tends to one as $b/g\to0$ after linearization at fixed order. This excludes the defective point, finite steps and cluster averages.

For a simple complex root with $W_b=W_s=W_\star$, $UR=h\otimes v$ still gives Eq.~\eqref{eq:layer_ratio}. With $L=\mathcal R\overline R$ and $R_1=v$ the signal contraction is $v^T v$, whereas the noise normalization uses $v^\dagger v$. Therefore
\begin{equation}
 \frac{\mathrm{SNR}_{\rm off}^{\rm full}}{|s|/\eta}
 =\frac{|v^T v|}{v^\dagger v}
 \left[\sum_{j=0}^{M-1}(b/g)^{2j/M}\right]^{-1}.
 \label{eq:complex_matched}
\end{equation}

At $M=N=4$, $t=g=1$, $\delta=0.5$, $b=10^{-7}$, the conjugate pair near $E_2$ has spatial factor $0.998614$ and normalized SNR $0.998298$. Supplemental Table~S2 uses this matrix at zero bias and $s=10^{-7}$, but averages finite cluster displacements.

Equality in $|v^Tv|\le\sum_j|v_j|^2$ requires a common phase for all nonzero $v_j^2$, so $v$ can be made real. For nonreal $E$, taking imaginary parts gives $(\mathrm{Im}\,\lambda)Jv=(\mathrm{Im}\,E)v$. Thus $Jv=\pm v$, making $v$ an eigenvector of $H_A$. For $N\ge2$ and $0<\delta<t$ this contradicts $|v_N/v_1|=e^{(N-1)\xi}>1$.

The lower bound of zero is attainable. Take $M=N=2$, $t=g=b=1$, $\delta=1/2$, and $W_b=W_s=I_2$. The two sectors have $\lambda=\pm1$. For $\lambda=-1$,
\begin{equation}
H_A-J=\begin{pmatrix}0&-1/2\\1/2&0\end{pmatrix}.
 \label{eq:null_sector}
\end{equation}

The eigenvector $v=(1,-i)^T$ belongs to $E_+(0)=i/2$. This sector has eigenvalues $\pm i/2$ and the other has $\pm\sqrt{15}/2$. All four roots are simple. With $h=(1,-1)^T$ we have $R=(v^T,-v^T J)^T$ and $L=\mathcal R\overline R$. Consequently $L^\dagger R=-2v^TJv=4i$ whereas $L^\dagger F(I_2)R=v^Tv=0$. The signal derivative vanishes with a finite eigenvector denominator. The coefficient of the noise amplitude has nonzero RMS since $\|L\|_2\|R\|_2=4$. The spatial factor in Eq.~\eqref{eq:complex_matched} therefore differs from the full eigenvector phase rigidity $|L^\dagger R|/(\|L\|_2\|R\|_2)$~\cite{wiersig2023}, which equals unity here.

For a real signal increment $s$ the return amplitude becomes $1+s$, so the sector continuing from $\lambda=-1$ has $\lambda(s)=-\sqrt{1+s}$. Its off-diagonal entries are $1/2-\sqrt{1+s}$ and $3/2-\sqrt{1+s}$. Their product gives $E_+(s)^2=(1-\sqrt{1+s})^2-1/4$. Continuing the positive imaginary root yields
\begin{equation}
\begin{aligned}
 E_+(s)&=i\sqrt{1/4-(1-\sqrt{1+s})^2}\\
       &=i/2-is^2/4+O(s^3).
\end{aligned}
\label{eq:null_response}
\end{equation}

Thus the linearized SNR is zero although the finite signal produces a quadratic spectral displacement.
\bibliography{references}

@article{wiersig2014,
  author  = {Wiersig, Jan},
  title   = {Enhancing the Sensitivity of Frequency and Energy Splitting Detection by Using Exceptional Points: Application to Microcavity Sensors for Single-Particle Detection},
  journal = {Phys. Rev. Lett.},
  volume  = {112},
  pages   = {203901},
  year    = {2014},
  doi     = {10.1103/physrevlett.112.203901}
}

@article{hodaei2017,
  author  = {Hodaei, Hossein and Hassan, Absar U. and Wittek, Steffen and Garcia-Gracia, Hipolito and El-Ganainy, Ramy and Christodoulides, Demetrios N. and Khajavikhan, Mercedeh},
  title   = {Enhanced sensitivity at higher-order exceptional points},
  journal = {Nature (London)},
  volume  = {548},
  pages   = {187--191},
  year    = {2017},
  doi     = {10.1038/nature23280}
}

@article{chen2017,
  author  = {Chen, Weijian and Kaya {\"{O}}zdemir, {\c{S}}ahin and Zhao, Guangming and Wiersig, Jan and Yang, Lan},
  title   = {Exceptional points enhance sensing in an optical microcavity},
  journal = {Nature (London)},
  volume  = {548},
  pages   = {192--196},
  year    = {2017},
  doi     = {10.1038/nature23281}
}

@article{wiersig2020_pr,
  author  = {Wiersig, Jan},
  title   = {Review of exceptional point-based sensors},
  journal = {Photonics Res.},
  volume  = {8},
  pages   = {1457},
  year    = {2020},
  doi     = {10.1364/prj.396115}
}

@article{zhong2020,
  author  = {Zhong, Q. and Kou, J. and {\"{O}}zdemir, {\c{S}}. K. and El-Ganainy, R.},
  title   = {Hierarchical Construction of Higher-Order Exceptional Points},
  journal = {Phys. Rev. Lett.},
  volume  = {125},
  pages   = {203602},
  year    = {2020},
  doi     = {10.1103/physrevlett.125.203602}
}

@article{wiersig2022_hier,
  author  = {Wiersig, Jan},
  title   = {Revisiting the hierarchical construction of higher-order exceptional points},
  journal = {Phys. Rev. A},
  volume  = {106},
  pages   = {063526},
  year    = {2022},
  doi     = {10.1103/physreva.106.063526}
}

@article{hatano1996,
  author  = {Hatano, Naomichi and Nelson, David R.},
  title   = {Localization Transitions in Non-{Hermitian} Quantum Mechanics},
  journal = {Phys. Rev. Lett.},
  volume  = {77},
  pages   = {570--573},
  year    = {1996},
  doi     = {10.1103/physrevlett.77.570}
}

@article{yao2018,
  author  = {Yao, Shunyu and Wang, Zhong},
  title   = {Edge States and Topological Invariants of Non-{Hermitian} Systems},
  journal = {Phys. Rev. Lett.},
  volume  = {121},
  pages   = {086803},
  year    = {2018},
  doi     = {10.1103/physrevlett.121.086803}
}

@article{yokomizo2019,
  author  = {Yokomizo, Kazuki and Murakami, Shuichi},
  title   = {Non-{Bloch} Band Theory of Non-{Hermitian} Systems},
  journal = {Phys. Rev. Lett.},
  volume  = {123},
  pages   = {066404},
  year    = {2019},
  doi     = {10.1103/physrevlett.123.066404}
}

@article{okuma2020,
  author  = {Okuma, Nobuyuki and Kawabata, Kohei and Shiozaki, Ken and Sato, Masatoshi},
  title   = {Topological Origin of Non-{Hermitian} Skin Effects},
  journal = {Phys. Rev. Lett.},
  volume  = {124},
  pages   = {086801},
  year    = {2020},
  doi     = {10.1103/physrevlett.124.086801}
}

@article{budich2020,
  author  = {Budich, Jan Carl and Bergholtz, Emil J.},
  title   = {Non-{Hermitian} Topological Sensors},
  journal = {Phys. Rev. Lett.},
  volume  = {125},
  pages   = {180403},
  year    = {2020},
  doi     = {10.1103/physrevlett.125.180403}
}

@article{li2020_cnhse,
  author  = {Li, Linhu and Lee, Ching Hua and Mu, Sen and Gong, Jiangbin},
  title   = {Critical non-{Hermitian} skin effect},
  journal = {Nat. Commun.},
  volume  = {11},
  pages   = {5491},
  year    = {2020},
  doi     = {10.1038/s41467-020-18917-4}
}

@article{li2026_ed,
  author  = {Li, Zhen and Cai, Rundong and Wang, Xulong and Shimomura, Kenji and Lu, Congwei and Yang, Zhesen and Sato, Masatoshi and Ma, Guancong},
  title   = {Exceptional deficiency of non-{Hermitian} systems},
  journal = {Nat. Phys.},
  volume  = {22},
  pages   = {962--970},
  year    = {2026},
  doi     = {10.1038/s41567-026-03259-7}
}

@article{langbein2018,
  author  = {Langbein, W.},
  title   = {No exceptional precision of exceptional-point sensors},
  journal = {Phys. Rev. A},
  volume  = {98},
  pages   = {023805},
  year    = {2018},
  doi     = {10.1103/physreva.98.023805}
}

@article{lau2018,
  author  = {Lau, Hoi-Kwan and Clerk, Aashish A.},
  title   = {Fundamental limits and non-reciprocal approaches in non-{Hermitian} quantum sensing},
  journal = {Nat. Commun.},
  volume  = {9},
  pages   = {4320},
  year    = {2018},
  doi     = {10.1038/s41467-018-06477-7}
}

@article{zhang2019_qnoise,
  author  = {Zhang, Mengzhen and Sweeney, William and Hsu, Chia Wei and Yang, Lan and Stone, A. D. and Jiang, Liang},
  title   = {Quantum Noise Theory of Exceptional Point Amplifying Sensors},
  journal = {Phys. Rev. Lett.},
  volume  = {123},
  pages   = {180501},
  year    = {2019},
  doi     = {10.1103/physrevlett.123.180501}
}

@article{chen2019_qfi,
  author  = {Chen, Chong and Jin, Liang and Liu, Ren-Bao},
  title   = {Sensitivity of parameter estimation near the exceptional point of a non-{Hermitian} system},
  journal = {New J. Phys.},
  volume  = {21},
  pages   = {083002},
  year    = {2019},
  doi     = {10.1088/1367-2630/ab32ab}
}

@article{mcdonald2020,
  author  = {McDonald, Alexander and Clerk, Aashish A.},
  title   = {Exponentially-enhanced quantum sensing with non-{Hermitian} lattice dynamics},
  journal = {Nat. Commun.},
  volume  = {11},
  pages   = {5382},
  year    = {2020},
  doi     = {10.1038/s41467-020-19090-4}
}

@article{li2026_offed,
  author  = {Li, Shangxuan and Guo, Bin},
  title   = {Optimizing the sensitivity-noise trade-off in non-{Hermitian} sensing via off-exceptional-deficiency operation},
  journal = {Phys. Rev. B},
  volume  = {114},
  pages   = {115126},
  year    = {2026},
  doi     = {10.1103/w3ph-rl5m}
}

@book{trefethen2005,
  author    = {Trefethen, L. N. and Embree, M.},
  title     = {Spectra and Pseudospectra: The Behavior of Nonnormal Matrices and Operators},
  publisher = {Princeton University Press},
  address   = {Princeton, NJ},
  year      = {2005},
  doi       = {10.1515/9780691213101}
}

@article{lu2026gf,
  author  = {Lu, Congwei and Ma, Guancong},
  title   = {{Green}'s Functions of Non-{Hermitian} Systems at Exceptional Deficiency},
  journal = {Adv. Sci.},
  volume  = {13},
  pages   = {e77721},
  year    = {2026},
  doi     = {10.1002/advs.77721}
}

@article{bid2026,
  author  = {Bid, Subhajyoti and Schomerus, Henning},
  title   = {Exceptionally deficient topological square-root insulators},
  journal = {Phys. Rev. Research},
  volume  = {8},
  pages   = {L012031},
  year    = {2026},
  doi     = {10.1103/svp4-ksxf}
}

@article{ashida,
  author  = {Ashida, Yuto and Gong, Zongping and Ueda, Masahito},
  title   = {Non-{Hermitian} physics},
  journal = {Adv. Phys.},
  volume  = {69},
  pages   = {249--435},
  year    = {2020},
  doi     = {10.1080/00018732.2021.1876991}
}

@article{bergholtz,
  author  = {Bergholtz, Emil J. and Budich, Jan Carl and Kunst, Flore K.},
  title   = {Exceptional topology of non-{Hermitian} systems},
  journal = {Rev. Mod. Phys.},
  volume  = {93},
  pages   = {015005},
  year    = {2021},
  doi     = {10.1103/revmodphys.93.015005}
}

@article{heiss,
  author  = {Heiss, W D},
  title   = {The physics of exceptional points},
  journal = {J. Phys. A: Math. Theor.},
  volume  = {45},
  pages   = {444016},
  year    = {2012},
  doi     = {10.1088/1751-8113/45/44/444016}
}

@article{dembowski,
  author  = {Dembowski, C. and Gr{\"{a}}f, H.-D. and Harney, H. L. and Heine, A. and Heiss, W. D. and Rehfeld, H. and Richter, A.},
  title   = {Experimental Observation of the Topological Structure of Exceptional Points},
  journal = {Phys. Rev. Lett.},
  volume  = {86},
  pages   = {787--790},
  year    = {2001},
  doi     = {10.1103/physrevlett.86.787}
}

@article{dembowski2,
  author  = {Dembowski, C. and Dietz, B. and Gr{\"{a}}f, H.-D. and Harney, H. L. and Heine, A. and Heiss, W. D. and Richter, A.},
  title   = {Observation of a Chiral State in a Microwave Cavity},
  journal = {Phys. Rev. Lett.},
  volume  = {90},
  pages   = {034101},
  year    = {2003},
  doi     = {10.1103/physrevlett.90.034101}
}

@article{elganainy,
  author  = {El-Ganainy, Ramy and Makris, Konstantinos G. and Khajavikhan, Mercedeh and Musslimani, Ziad H. and Rotter, Stefan and Christodoulides, Demetrios N.},
  title   = {Non-{Hermitian} physics and {PT} symmetry},
  journal = {Nat. Phys.},
  volume  = {14},
  pages   = {11--19},
  year    = {2018},
  doi     = {10.1038/nphys4323}
}

@article{ozdemir,
  author  = {{\"{O}}zdemir, {\c{S}}. K. and Rotter, S. and Nori, F. and Yang, L.},
  title   = {Parity--time symmetry and exceptional points in photonics},
  journal = {Nat. Mater.},
  volume  = {18},
  pages   = {783--798},
  year    = {2019},
  doi     = {10.1038/s41563-019-0304-9}
}

@article{epgraph,
  author  = {Xiao, Yi-Xin and Hu, Jing and Zhang, Zhao-Qing and Chan, C. T.},
  title   = {Experimental demonstration of splitting rules for exceptional points and their topological characterization},
  journal = {Phys. Rev. B},
  volume  = {108},
  pages   = {115427},
  year    = {2023},
  doi     = {10.1103/physrevb.108.115427}
}

@article{noisegain,
  author  = {Sahoo, Ambaresh and Sarma, Amarendra K.},
  title   = {Two-way enhancement of sensitivity by tailoring higher-order exceptional points},
  journal = {Phys. Rev. A},
  volume  = {106},
  pages   = {023508},
  year    = {2022},
  doi     = {10.1103/physreva.106.023508}
}

@article{graph,
  author  = {Grom, Daniel and Kullig, Julius and R{\"{o}}ntgen, Malte and Wiersig, Jan},
  title   = {Graph-theoretical approach to the eigenvalue spectrum of perturbed higher-order exceptional points},
  journal = {Phys. Rev. Research},
  volume  = {7},
  pages   = {023132},
  year    = {2025},
  doi     = {10.1103/physrevresearch.7.023132}
}

@article{ma,
  author  = {Moro, Julio and Burke, James V. and Overton, Michael L.},
  title   = {On the {Lidskii--Vishik--Lyusternik} Perturbation Theory for Eigenvalues of Matrices with Arbitrary {Jordan} Structure},
  journal = {SIAM J. Matrix Anal. Appl.},
  volume  = {18},
  pages   = {793--817},
  year    = {1997},
  doi     = {10.1137/s0895479895294666}
}

@article{full,
  author  = {Erdo{\u{g}}an, Yusuf H. and Haque, Masudul},
  title   = {Supercharging exceptional points: Full-spectrum pairwise coalescence in non-{Hermitian} systems},
  journal = {Phys. Rev. A},
  volume  = {113},
  pages   = {012222},
  year    = {2026},
  doi     = {10.1103/7k75-b88l}
}

@article{gong,
  author  = {Gong, Zongping and Ashida, Yuto and Kawabata, Kohei and Takasan, Kazuaki and Higashikawa, Sho and Ueda, Masahito},
  title   = {Topological Phases of Non-{Hermitian} Systems},
  journal = {Phys. Rev. X},
  volume  = {8},
  pages   = {031079},
  year    = {2018},
  doi     = {10.1103/physrevx.8.031079}
}

@article{kawabata,
  author  = {Kawabata, Kohei and Shiozaki, Ken and Ueda, Masahito and Sato, Masatoshi},
  title   = {Symmetry and Topology in Non-{Hermitian} Physics},
  journal = {Phys. Rev. X},
  volume  = {9},
  pages   = {041015},
  year    = {2019},
  doi     = {10.1103/physrevx.9.041015}
}

@article{shen,
  author  = {Shen, Huitao and Zhen, Bo and Fu, Liang},
  title   = {Topological Band Theory for Non-{Hermitian} {Hamiltonians}},
  journal = {Phys. Rev. Lett.},
  volume  = {120},
  pages   = {146402},
  year    = {2018},
  doi     = {10.1103/physrevlett.120.146402}
}

@article{lee,
  author  = {Lee, Tony E.},
  title   = {Anomalous Edge State in a Non-{Hermitian} Lattice},
  journal = {Phys. Rev. Lett.},
  volume  = {116},
  pages   = {133903},
  year    = {2016},
  doi     = {10.1103/physrevlett.116.133903}
}

@article{kunst,
  author  = {Kunst, Flore K. and Edvardsson, Elisabet and Budich, Jan Carl and Bergholtz, Emil J.},
  title   = {Biorthogonal Bulk-Boundary Correspondence in Non-{Hermitian} Systems},
  journal = {Phys. Rev. Lett.},
  volume  = {121},
  pages   = {026808},
  year    = {2018},
  doi     = {10.1103/physrevlett.121.026808}
}

@article{borgnia,
  author  = {Borgnia, Dan S. and Kruchkov, Alex Jura and Slager, Robert-Jan},
  title   = {Non-{Hermitian} Boundary Modes and Topology},
  journal = {Phys. Rev. Lett.},
  volume  = {124},
  pages   = {056802},
  year    = {2020},
  doi     = {10.1103/physrevlett.124.056802}
}

@article{zhangwind,
  author  = {Zhang, Kai and Yang, Zhesen and Fang, Chen},
  title   = {Correspondence between Winding Numbers and Skin Modes in Non-{Hermitian} Systems},
  journal = {Phys. Rev. Lett.},
  volume  = {125},
  pages   = {126402},
  year    = {2020},
  doi     = {10.1103/physrevlett.125.126402}
}

@article{leeThomale,
  author  = {Lee, Ching Hua and Thomale, Ronny},
  title   = {Anatomy of skin modes and topology in non-{Hermitian} systems},
  journal = {Phys. Rev. B},
  volume  = {99},
  pages   = {201103},
  year    = {2019},
  doi     = {10.1103/physrevb.99.201103}
}

@article{guo,
  author  = {Guo, Cui-Xian and Liu, Chun-Hui and Zhao, Xiao-Ming and Liu, Yanxia and Chen, Shu},
  title   = {Exact Solution of Non-{Hermitian} Systems with Generalized Boundary Conditions: Size-Dependent Boundary Effect and Fragility of the Skin Effect},
  journal = {Phys. Rev. Lett.},
  volume  = {127},
  pages   = {116801},
  year    = {2021},
  doi     = {10.1103/physrevlett.127.116801}
}

@article{okumaReview,
  author  = {Okuma, Nobuyuki and Sato, Masatoshi},
  title   = {Non-{Hermitian} Topological Phenomena: A Review},
  journal = {Annu. Rev. Condens. Matter Phys.},
  volume  = {14},
  pages   = {83--107},
  year    = {2023},
  doi     = {10.1146/annurev-conmatphys-040521-033133}
}

@article{yokoSize,
  author  = {Yokomizo, Kazuki and Murakami, Shuichi},
  title   = {Scaling rule for the critical non-{Hermitian} skin effect},
  journal = {Phys. Rev. B},
  volume  = {104},
  pages   = {165117},
  year    = {2021},
  doi     = {10.1103/physrevb.104.165117}
}

@article{helbig,
  author  = {Helbig, T. and Hofmann, T. and Imhof, S. and Abdelghany, M. and Kiessling, T. and Molenkamp, L. W. and Lee, C. H. and Szameit, A. and Greiter, M. and Thomale, R.},
  title   = {Generalized bulk--boundary correspondence in non-{Hermitian} topolectrical circuits},
  journal = {Nat. Phys.},
  volume  = {16},
  pages   = {747--750},
  year    = {2020},
  doi     = {10.1038/s41567-020-0922-9}
}

@article{hofmann,
  author  = {Hofmann, Tobias and Helbig, Tobias and Schindler, Frank and Salgo, Nora and Brzezi{\'{n}}ska, Marta and Greiter, Martin and Kiessling, Tobias and Wolf, David and Vollhardt, Achim and Kaba{\v{s}}i, Anton and Lee, Ching Hua and Bilu{\v{s}}i{\'{c}}, Ante and Thomale, Ronny and Neupert, Titus},
  title   = {Reciprocal skin effect and its realization in a topolectrical circuit},
  journal = {Phys. Rev. Research},
  volume  = {2},
  pages   = {023265},
  year    = {2020},
  doi     = {10.1103/physrevresearch.2.023265}
}

@article{zhangac,
  author  = {Zhang, Li and Yang, Yihao and Ge, Yong and Guan, Yi-Jun and Chen, Qiaolu and Yan, Qinghui and Chen, Fujia and Xi, Rui and Li, Yuanzhen and Jia, Ding and Yuan, Shou-Qi and Sun, Hong-Xiang and Chen, Hongsheng and Zhang, Baile},
  title   = {Acoustic non-{Hermitian} skin effect from twisted winding topology},
  journal = {Nat. Commun.},
  volume  = {12},
  pages   = {6297},
  year    = {2021},
  doi     = {10.1038/s41467-021-26619-8}
}

@article{weidemann,
  author  = {Weidemann, Sebastian and Kremer, Mark and Helbig, Tobias and Hofmann, Tobias and Stegmaier, Alexander and Greiter, Martin and Thomale, Ronny and Szameit, Alexander},
  title   = {Topological funneling of light},
  journal = {Science},
  volume  = {368},
  pages   = {311--314},
  year    = {2020},
  doi     = {10.1126/science.aaz8727}
}

@article{hatano97,
  author  = {Hatano, Naomichi and Nelson, David R.},
  title   = {Vortex pinning and non-{Hermitian} quantum mechanics},
  journal = {Phys. Rev. B},
  volume  = {56},
  pages   = {8651--8673},
  year    = {1997},
  doi     = {10.1103/physrevb.56.8651}
}

@article{hatano98,
  author  = {Hatano, Naomichi and Nelson, David R.},
  title   = {Non-{Hermitian} delocalization and eigenfunctions},
  journal = {Phys. Rev. B},
  volume  = {58},
  pages   = {8384--8390},
  year    = {1998},
  doi     = {10.1103/physrevb.58.8384}
}

@article{okuma4,
  author  = {Nakai, Yusuke O. and Okuma, Nobuyuki and Nakamura, Daichi and Shimomura, Kenji and Sato, Masatoshi},
  title   = {Topological enhancement of nonnormality in non-{Hermitian} skin effects},
  journal = {Phys. Rev. B},
  volume  = {109},
  pages   = {144203},
  year    = {2024},
  doi     = {10.1103/physrevb.109.144203}
}

@article{petermann2,
  author  = {Petermann, K.},
  title   = {Calculated spontaneous emission factor for double-heterostructure injection lasers with gain-induced waveguiding},
  journal = {IEEE J. Quantum Electron.},
  volume  = {15},
  pages   = {566--570},
  year    = {1979},
  doi     = {10.1109/jqe.1979.1070064}
}

@article{siegman,
  author  = {Siegman, A. E.},
  title   = {Excess spontaneous emission in non-{Hermitian} optical systems. I. Laser amplifiers},
  journal = {Phys. Rev. A},
  volume  = {39},
  pages   = {1253--1263},
  year    = {1989},
  doi     = {10.1103/physreva.39.1253}
}

@article{schomerus,
  author  = {Schomerus, Henning},
  title   = {Excess quantum noise due to mode nonorthogonality in dielectric microresonators},
  journal = {Phys. Rev. A},
  volume  = {79},
  pages   = {061801},
  year    = {2009},
  doi     = {10.1103/physreva.79.061801}
}

@article{wiersig2023,
  author  = {Wiersig, Jan},
  title   = {{Petermann} factors and phase rigidities near exceptional points},
  journal = {Phys. Rev. Research},
  volume  = {5},
  pages   = {033042},
  year    = {2023},
  doi     = {10.1103/physrevresearch.5.033042}
}

@article{wiersig2022,
  author  = {Wiersig, Jan},
  title   = {Response strengths of open systems at exceptional points},
  journal = {Phys. Rev. Research},
  volume  = {4},
  pages   = {023121},
  year    = {2022},
  doi     = {10.1103/physrevresearch.4.023121}
}

@article{kunst2,
  author  = {Kunst, Flore K. and Dwivedi, Vatsal},
  title   = {Non-{Hermitian} systems and topology: A transfer-matrix perspective},
  journal = {Phys. Rev. B},
  volume  = {99},
  pages   = {245116},
  year    = {2019},
  doi     = {10.1103/physrevb.99.245116}
}

@article{yanggbz,
  author  = {Yang, Zhesen and Zhang, Kai and Fang, Chen and Hu, Jiangping},
  title   = {Non-{Hermitian} Bulk-Boundary Correspondence and Auxiliary Generalized {Brillouin} Zone Theory},
  journal = {Phys. Rev. Lett.},
  volume  = {125},
  pages   = {226402},
  year    = {2020},
  doi     = {10.1103/physrevlett.125.226402}
}

@article{trefethen,
  author  = {Trefethen, Lloyd N.},
  title   = {Pseudospectra of Linear Operators},
  journal = {SIAM Rev.},
  volume  = {39},
  pages   = {383--406},
  year    = {1997},
  doi     = {10.1137/s0036144595295284}
}

@article{hinrichsen,
  author  = {Hinrichsen, D. and Pritchard, A.J.},
  title   = {Stability radii of linear systems},
  journal = {Syst. Control Lett.},
  volume  = {7},
  pages   = {1--10},
  year    = {1986},
  doi     = {10.1016/0167-6911(86)90094-0}
}

@article{byers2,
  author  = {Byers, Ralph},
  title   = {A Bisection Method for Measuring the Distance of a Stable Matrix to the Unstable Matrices},
  journal = {SIAM J. Sci. Stat. Comput.},
  volume  = {9},
  pages   = {875--881},
  year    = {1988},
  doi     = {10.1137/0909059}
}

@article{reichel,
  author  = {Reichel, Lothar and Trefethen, Lloyd N.},
  title   = {Eigenvalues and pseudo-eigenvalues of {Toeplitz} matrices},
  journal = {Linear Algebra Appl.},
  volume  = {162--164},
  pages   = {153--185},
  year    = {1992},
  doi     = {10.1016/0024-3795(92)90374-j}
}

@article{structured,
  author  = {Tisseur, Fran{\c{c}}oise and Higham, Nicholas J.},
  title   = {Structured Pseudospectra for Polynomial Eigenvalue Problems, with Applications},
  journal = {SIAM J. Matrix Anal. Appl.},
  volume  = {23},
  pages   = {187--208},
  year    = {2001},
  doi     = {10.1137/s0895479800371451}
}

@article{jordan,
  author  = {Hashemi, A. and Busch, K. and Christodoulides, D. N. and Ozdemir, S. K. and El-Ganainy, R.},
  title   = {Linear response theory of open systems with exceptional points},
  journal = {Nat. Commun.},
  volume  = {13},
  pages   = {3281},
  year    = {2022},
  doi     = {10.1038/s41467-022-30715-8}
}

@article{pick,
  author  = {Pick, Adi and Zhen, Bo and Miller, Owen D. and Hsu, Chia W. and Hernandez, Felipe and Rodriguez, Alejandro W. and Solja{\v{c}}i{\'{c}}, Marin and Johnson, Steven G.},
  title   = {General theory of spontaneous emission near exceptional points},
  journal = {Opt. Express},
  volume  = {25},
  pages   = {12325},
  year    = {2017},
  doi     = {10.1364/oe.25.012325}
}

@article{zirn,
  author  = {Zirnstein, Heinrich-Gregor and Refael, Gil and Rosenow, Bernd},
  title   = {Bulk-Boundary Correspondence for Non-{Hermitian} {Hamiltonians} via {Green} Functions},
  journal = {Phys. Rev. Lett.},
  volume  = {126},
  pages   = {216407},
  year    = {2021},
  doi     = {10.1103/physrevlett.126.216407}
}

@article{xue1,
  author  = {Zirnstein, Heinrich-Gregor and Rosenow, Bernd},
  title   = {Exponentially growing bulk {Green} functions as signature of nontrivial non-{Hermitian} winding number in one dimension},
  journal = {Phys. Rev. B},
  volume  = {103},
  pages   = {195157},
  year    = {2021},
  doi     = {10.1103/physrevb.103.195157}
}

@article{xue2,
  author  = {Li, Haoshu and Wan, Shaolong},
  title   = {Exact formulas of the end-to-end {Green}'s functions in non-{Hermitian} systems},
  journal = {Phys. Rev. B},
  volume  = {105},
  pages   = {045122},
  year    = {2022},
  doi     = {10.1103/physrevb.105.045122}
}

@article{langen,
  author  = {Hu, Yu-Min and Wang, Zhong},
  title   = {{Green}'s functions of multiband non-{Hermitian} systems},
  journal = {Phys. Rev. Research},
  volume  = {5},
  pages   = {043073},
  year    = {2023},
  doi     = {10.1103/physrevresearch.5.043073}
}

@article{wangxue,
  author  = {Xue, Wen-Tan and Li, Ming-Rui and Hu, Yu-Min and Song, Fei and Wang, Zhong},
  title   = {Simple formulas of directional amplification from non-{Bloch} band theory},
  journal = {Phys. Rev. B},
  volume  = {103},
  pages   = {L241408},
  year    = {2021},
  doi     = {10.1103/physrevb.103.l241408}
}

@article{usmani2,
  author  = {Usmani, Riaz A.},
  title   = {Inversion of a tridiagonal {Jacobi} matrix},
  journal = {Linear Algebra Appl.},
  volume  = {212--213},
  pages   = {413--414},
  year    = {1994},
  doi     = {10.1016/0024-3795(94)90414-6}
}

@article{mcdonald18,
  author  = {McDonald, A. and Pereg-Barnea, T. and Clerk, A. A.},
  title   = {Phase-Dependent Chiral Transport and Effective Non-{Hermitian} Dynamics in a Bosonic {Kitaev-Majorana} Chain},
  journal = {Phys. Rev. X},
  volume  = {8},
  pages   = {041031},
  year    = {2018},
  doi     = {10.1103/physrevx.8.041031}
}

@article{porras,
  author  = {Porras, Diego and Fern{\'{a}}ndez-Lorenzo, Samuel},
  title   = {Topological Amplification in Photonic Lattices},
  journal = {Phys. Rev. Lett.},
  volume  = {122},
  pages   = {143901},
  year    = {2019},
  doi     = {10.1103/physrevlett.122.143901}
}

@article{topoj,
  author  = {Liu, P. and Zhang, X. Y. and Hao, X. Z. and Zhou, Y. H. and Hou, S. C. and Yi, X. X.},
  title   = {Stable directional amplification in one-dimensional non-{Hermitian} single-band systems},
  journal = {Phys. Rev. A},
  volume  = {107},
  pages   = {053515},
  year    = {2023},
  doi     = {10.1103/physreva.107.053515}
}

@article{metelmann,
  author  = {Metelmann, A. and Clerk, A. A.},
  title   = {Nonreciprocal Photon Transmission and Amplification via Reservoir Engineering},
  journal = {Phys. Rev. X},
  volume  = {5},
  pages   = {021025},
  year    = {2015},
  doi     = {10.1103/physrevx.5.021025}
}

@article{mortensen,
  author  = {Mortensen, N. Asger and Gon{\c{c}}alves, P. A. D. and Khajavikhan, Mercedeh and Christodoulides, Demetrios N. and Tserkezis, Christos and Wolff, Christian},
  title   = {Fluctuations and noise-limited sensing near the exceptional point of parity-time-symmetric resonator systems},
  journal = {Optica},
  volume  = {5},
  pages   = {1342},
  year    = {2018},
  doi     = {10.1364/optica.5.001342}
}

@article{effnh,
  author  = {Wiersig, Jan},
  title   = {Robustness of exceptional-point-based sensors against parametric noise: The role of {Hamiltonian} and {Liouvillian} degeneracies},
  journal = {Phys. Rev. A},
  volume  = {101},
  pages   = {053846},
  year    = {2020},
  doi     = {10.1103/physreva.101.053846}
}

@article{wangPet,
  author  = {Wang, Heming and Lai, Yu-Hung and Yuan, Zhiquan and Suh, Myoung-Gyun and Vahala, Kerry},
  title   = {{Petermann}-factor sensitivity limit near an exceptional point in a {Brillouin} ring laser gyroscope},
  journal = {Nat. Commun.},
  volume  = {11},
  pages   = {1610},
  year    = {2020},
  doi     = {10.1038/s41467-020-15341-6}
}

@article{wiersig2020,
  author  = {Wiersig, Jan},
  title   = {Prospects and fundamental limits in exceptional point-based sensing},
  journal = {Nat. Commun.},
  volume  = {11},
  pages   = {2454},
  year    = {2020},
  doi     = {10.1038/s41467-020-16373-8}
}

@article{epnoise,
  author  = {Loughlin, Hudson and Sudhir, Vivishek},
  title   = {Exceptional-Point Sensors Offer No Fundamental Signal-to-Noise Ratio Enhancement},
  journal = {Phys. Rev. Lett.},
  volume  = {132},
  pages   = {243601},
  year    = {2024},
  doi     = {10.1103/physrevlett.132.243601}
}

@article{epnoise2,
  author  = {Zheng, Xu and Chong, Y. D.},
  title   = {Noise Constraints for Nonlinear Exceptional Point Sensing},
  journal = {Phys. Rev. Lett.},
  volume  = {134},
  pages   = {133801},
  year    = {2025},
  doi     = {10.1103/physrevlett.134.133801}
}

@article{driven,
  author  = {Bao, Liying and Qi, Bo and Dong, Daoyi},
  title   = {Exponentially Enhanced Quantum Non-{Hermitian} Sensing via Optimized Coherent Drive},
  journal = {Phys. Rev. Applied},
  volume  = {17},
  pages   = {014034},
  year    = {2022},
  doi     = {10.1103/physrevapplied.17.014034}
}

@article{topsens,
  author  = {Koch, Florian and Budich, Jan Carl},
  title   = {Quantum non-{Hermitian} topological sensors},
  journal = {Phys. Rev. Research},
  volume  = {4},
  pages   = {013113},
  year    = {2022},
  doi     = {10.1103/physrevresearch.4.013113}
}

@article{nhen,
  author  = {Zhang, Tian and He, Guang-Chen and Chen, Zhao-Xian and Zhang, Xiujuan and Lu, Ming-Hui and Chen, Yan-Feng},
  title   = {Noise-robust and highly sensitive sensing empowered by non-{Hermitian} amplification},
  journal = {Phys. Rev. B},
  volume  = {113},
  pages   = {104307},
  year    = {2026},
  doi     = {10.1103/gr8d-b74y}
}

@article{greenbaum,
  author  = {Greenbaum, Anne and Li, Ren-Cang and Overton, Michael L.},
  title   = {First-Order Perturbation Theory for Eigenvalues and Eigenvectors},
  journal = {SIAM Rev.},
  volume  = {62},
  pages   = {463--482},
  year    = {2020},
  doi     = {10.1137/19m124784x}
}

@article{xue3,
  author  = {Huang, Yin-Quan and Hu, Yu-Min and Xue, Wen-Tan and Wang, Zhong},
  title   = {Universal scaling of {Green}'s functions in disordered non-{Hermitian} systems},
  journal = {Phys. Rev. B},
  volume  = {111},
  pages   = {L060203},
  year    = {2025},
  doi     = {10.1103/physrevb.111.l060203}
}

@article{gardiner,
  author  = {Gardiner, C. W.},
  title   = {Driving a quantum system with the output field from another driven quantum system},
  journal = {Phys. Rev. Lett.},
  volume  = {70},
  pages   = {2269--2272},
  year    = {1993},
  doi     = {10.1103/physrevlett.70.2269}
}

@article{carmichael,
  author  = {Carmichael, H. J.},
  title   = {Quantum trajectory theory for cascaded open systems},
  journal = {Phys. Rev. Lett.},
  volume  = {70},
  pages   = {2273--2276},
  year    = {1993},
  doi     = {10.1103/physrevlett.70.2273}
}

@article{gardinerCollett,
  author  = {Gardiner, C. W. and Collett, M. J.},
  title   = {Input and output in damped quantum systems: Quantum stochastic differential equations and the master equation},
  journal = {Phys. Rev. A},
  volume  = {31},
  pages   = {3761--3774},
  year    = {1985},
  doi     = {10.1103/physreva.31.3761}
}

@article{caves,
  author  = {Caves, Carlton M.},
  title   = {Quantum limits on noise in linear amplifiers},
  journal = {Phys. Rev. D},
  volume  = {26},
  pages   = {1817--1839},
  year    = {1982},
  doi     = {10.1103/physrevd.26.1817}
}

@article{clerk,
  author  = {Clerk, A. A. and Devoret, M. H. and Girvin, S. M. and Marquardt, Florian and Schoelkopf, R. J.},
  title   = {Introduction to quantum noise, measurement, and amplification},
  journal = {Rev. Mod. Phys.},
  volume  = {82},
  pages   = {1155--1208},
  year    = {2010},
  doi     = {10.1103/revmodphys.82.1155}
}

@article{braunstein,
  author  = {Braunstein, Samuel L. and Caves, Carlton M.},
  title   = {Statistical distance and the geometry of quantum states},
  journal = {Phys. Rev. Lett.},
  volume  = {72},
  pages   = {3439--3443},
  year    = {1994},
  doi     = {10.1103/physrevlett.72.3439}
}

@article{giovannetti,
  author  = {Giovannetti, Vittorio and Lloyd, Seth and Maccone, Lorenzo},
  title   = {Advances in quantum metrology},
  journal = {Nat. Photonics},
  volume  = {5},
  pages   = {222--229},
  year    = {2011},
  doi     = {10.1038/nphoton.2011.35}
}

@article{degen,
  author  = {Degen, C. L. and Reinhard, F. and Cappellaro, P.},
  title   = {Quantum sensing},
  journal = {Rev. Mod. Phys.},
  volume  = {89},
  pages   = {035002},
  year    = {2017},
  doi     = {10.1103/revmodphys.89.035002}
}

@misc{supporting,
  note = {See Supplemental Material at [URL will be inserted by publisher] for resonant transfer in detuned chains, finite-size collisions, and spectral response to disorder and feedback}
}

@article{composite25,
  author  = {Wiersig, Jan and Chen, Weijian},
  title   = {Higher-order exceptional points in composite non-{Hermitian} systems},
  journal = {Phys. Rev. Research},
  volume  = {7},
  pages   = {033034},
  year    = {2025},
  doi     = {10.1103/tmw5-fcph}
}

@article{terminal23,
  author  = {Siu, Zhuo Bin and Rafi-Ul-Islam, S. M. and Jalil, Mansoor B. A.},
  title   = {Terminal-coupling induced critical eigenspectrum transition in closed non-{Hermitian} loops},
  journal = {Sci. Rep.},
  volume  = {13},
  pages   = {22770},
  year    = {2023},
  doi     = {10.1038/s41598-023-49625-w}
}

@article{hybrid22,
  author  = {Rafi-Ul-Islam, S. M. and Siu, Zhuo Bin and Sahin, Haydar and Lee, Ching Hua and Jalil, Mansoor B. A.},
  title   = {Critical hybridization of skin modes in coupled non-{Hermitian} chains},
  journal = {Phys. Rev. Research},
  volume  = {4},
  pages   = {013243},
  year    = {2022},
  doi     = {10.1103/PhysRevResearch.4.013243}
}

@article{liuCircuit,
  author  = {Liu, Shuo and Shao, Ruiwen and Ma, Shaojie and Zhang, Lei and You, Oubo and Wu, Haotian and Xiang, Yuan Jiang and Cui, Tie Jun and Zhang, Shuang},
  title   = {Non-{Hermitian} Skin Effect in a Non-{Hermitian} Electrical Circuit},
  journal = {Research},
  volume  = {2021},
  pages   = {5608038},
  year    = {2021},
  doi     = {10.34133/2021/5608038}
}

@article{partoFiber,
  author  = {Parto, Midya and Leefmans, Christian and Williams, James and Gray, Robert M. and Marandi, Alireza},
  title   = {Enhanced sensitivity via non-{Hermitian} topology},
  journal = {Light Sci. Appl.},
  volume  = {14},
  pages   = {6},
  year    = {2025},
  doi     = {10.1038/s41377-024-01667-z}
}

\end{document}


\title{Supplemental Material for ``Higher-order exceptional deficiency in isospectral cascades: General construction and feedback geometry''}

\author{Shangxuan Li}
\affiliation{Department of Physics, Wuhan University of Technology, Wuhan 430070, China}
\author{Xudong Zhang}
\affiliation{Department of Physics, Wuhan University of Technology, Wuhan 430070, China}
\author{Ya Wen}
\affiliation{Department of Physics, Wuhan University of Technology, Wuhan 430070, China}
\author{Bin Guo}
\email[Contact author: ]{binguo@whut.edu.cn}
\affiliation{Department of Physics, Wuhan University of Technology, Wuhan 430070, China}

\date{\today}

\maketitle
\raggedbottom
\setlength{\intextsep}{10pt plus 2pt minus 2pt}
\setlength{\floatsep}{10pt plus 2pt minus 2pt}
\setlength{\abovedisplayskip}{6pt plus 2pt minus 2pt}
\setlength{\belowdisplayskip}{6pt plus 2pt minus 2pt}
\setlength{\abovedisplayshortskip}{0pt plus 2pt}
\setlength{\belowdisplayshortskip}{5pt plus 2pt minus 2pt}

\section{Resonant transfer and the role of contact sites}
For identical Hermitian layers with a simple spectrum and normalized modes $\phi_m$, a link $T_p=g_p e_i e_j^\dagger$ gives $\chi_{p,m}=g_p(\phi_m)_i^*(\phi_m)_j$ [main-text Eq.~\MainEq{fusion_crit}]. In a uniform reciprocal open chain, $(\phi_m)_1\propto\sin[m\pi/(N+1)]\ne0$. End contacts $i=j=1$ with $g_p\ne0$ thus fuse all levels without skin localization. Yet the weakest transfer, at $m=1,N$, is $\min_m|\chi_{p,m}|=2|g_p|\sin^2[\pi/(N+1)]/(N+1)\sim 2\pi^2|g_p|/(N+1)^3$. For odd $N\ge3$, moving either contact to the center introduces $\sin(m\pi/2)$ and blocks even modes.

For example, at $N=3$ let $T_p=a e_1e_1^\dagger+c e_2e_2^\dagger$. The middle mode $(1,0,-1)^T/\sqrt{2}$ gives $\chi_{p,2}=a/2$, while $\chi_{p,1}=\chi_{p,3}=a/4+c/2$. Full fusion requires $a\ne0$ to reach the middle mode and $a+2c\ne0$ to avoid destructive interference at the other two energies (Appendix~A.1).

For Fig.~2(b) we return to coupled HN chains~\cite{li2026_ed} with $T_p=gI_N$ and $b=s=0$. A detuning $\zeta_p=[p-(M+1)/2]\Delta$ gives
\begin{equation}
 H_M(\Delta)=H_M+\mathrm{diag}(\zeta_1 I_N,\ldots,\zeta_M I_N).
 \label{eq:detuned_hamiltonian}
\end{equation}

Triangularity fixes $E_{q,m}=E_m+\zeta_q$ for all $g$ despite intensity transfer. Distinct energies identify the layer of origin $q$. For $\Delta=0$ and $g\ne0$, all $M$ states at each $E_m$ coalesce.

Let $\Phi$ collect the reciprocal standing waves and $\mathsf S_p=S$ or $S^{-1}$ on layers $A$ or $B$. For distinct levels, take $\psi_q=r_{D_q,m}$ and $\psi_p=0$ for $p>q$. For $p<q$, the layer equation $(E_{q,m}-\zeta_p-D_p)\psi_p=g\psi_{p+1}$ gives the full transfer
\begin{equation}
 \psi_p=g\mathsf{S}_p\Phi\,\mathrm{diag}_{n}\!\left[
 \frac{1}{(E_m-E_n)+(q-p)\Delta}\right]\Phi^T \mathsf{S}_p^{-1}\psi_{p+1}.
 \label{eq:back}
\end{equation}

The $n=m$ term has detuning $(q-p)\Delta$. Co-directional chains preserve the spatial mode, so $x_m=|g/\Delta|$ gives the exact profile for distinct levels. Alternating the asymmetry enhances the resonant projection to $\sqrt{K_m}$ [main-text Eq.~\MainEq{Km_exact}], giving $x_m=|g|\sqrt{K_m}/|\Delta|$ in the single-mode approximation.

For $g\Delta\ne0$, retaining only $n=m$ at each step of Eq.~\eqref{eq:back} neglects paths that leave mode $m$ and later return. Writing $\psi_h^{(q)}\simeq\beta_h^{(q)}r_{D_h,m}$ gives $\beta_q^{(q)}=1$ and $\beta_h^{(q)}=g c_{h,m}\beta_{h+1}^{(q)}/[(q-h)\Delta]$ for $h<q$. The standing-wave convention makes $c_{h,m}=\ell_{D_h,m}^\dagger r_{D_{h+1},m}$ positive and independent of $h$ in either architecture. The detunings multiply to $(q-h)!\Delta^{q-h}$, so $\beta_h^{(q)}=e^{i(q-h)\theta}v_h^{(q)}$ with $\theta=\arg(g/\Delta)$ and $v_h^{(q)}=x_m^{q-h}/(q-h)!$.

Orthogonal layer subspaces and unit right modes give squared norm $\sum_{h=1}^q(v_h^{(q)})^2$. For origins $p,q$, the common layers $h\le\min(p,q)$ contribute with the same phase $e^{i(q-p)\theta}$. Taking the modulus and normalizing gives
\begin{equation}
 C_{p,q}^{(m)}\simeq
 \frac{\displaystyle\sum_{h=1}^{\min(p,q)}v_h^{(p)}v_h^{(q)}}
 {\displaystyle\left[\sum_{h=1}^p(v_h^{(p)})^2\sum_{h=1}^q(v_h^{(q)})^2\right]^{1/2}} .
 \label{eq:resonant_overlap}
\end{equation}

In Fig.~2(b), Eq.~\eqref{eq:resonant_overlap} at $m_c$ gives the pair average (solid) and the end pair $(1,M)$ (dashed). At small $x_m$, adjacent layers share an amplitude of order $x_m$, whereas the two ends first overlap through $M-1$ transfers. This difference explains the delayed rise of the end-to-end overlap for $M>2$. The result is exact for co-directional chains with distinct detuned levels. For alternating chains, off-resonant terms in Eq.~\eqref{eq:back} can change the spatial profile, especially near a band edge.

\section{Spectral branches and the meaning of the response measures}

In Fig.~3(a), $N=12$, $t=g=1$ and $\delta=1/2$. At $b=10^{-4}$ the orders $M=2,3,4$ have 2, 12 and 2 real eigenvalues, respectively. At even order, weak positive uniform feedback creates two real branches per energy. As neighboring clusters collide, real branches leave the axis in conjugate pairs. Sublattice symmetry pairs the collisions at opposite energies. Only the outer branches remain real at the plotted bias.

At $M=3$ each bare level supplies one real branch at small positive $b$. A simple real root can leave the real axis only at a degeneracy. To see why these branches survive in Fig.~3(a), let $x=2E$, $P=xI_N-2H_A$ and $y=8b$. The three coupled layers give $Q(x,y)=\det(PP^TP-yI_N)=0$. The sublattice sign change $\Sigma_{jj}=(-1)^j$ implies $Q(-x,-y)=Q(x,y)$, so $\operatorname{disc}_x Q$ is even in $y$. For this chain it has the form $u^{12}R(u)$ with $u=y^2$ and $\deg R=132$. The nonzero coefficients of $(1+v)^{132}R(v/[1250^2(1+v)])$ all have the same sign, with a nonzero leading coefficient. Hence $R$ has no zero for $0<u\le1250^{-2}$. All twelve real branches survive up to $b=10^{-4}$ even though the leading radii have reached the scale of the gaps. Overlap of the radii alone does not imply a collision.

In Fig.~3(d), $N_c$ is the first crossing of the target threshold with the budget $10^{-5}$, interpolated linearly in log threshold between adjacent lengths. The first integer length meeting the budget sets the physical chain length. For an alternating cascade with unrestricted perturbations, the minimum integer lengths are $41,20,14,10,8,7$ at $M=1,\ldots,6$. With the matched distributed return they are $21,14,11,9,7$ at $M=2,\ldots,6$. The $I_N$ and $J$ crossings at $M=5$ both require nine sites. The phase in Fig.~3(e) compensates the phase accumulated on the dominant loop. Two loops of equal gain can admit different phases at the same cost.

The diagonal sign operator $(-1)^{p+j}$ anticommutes with the open HN cascade. For real couplings, this symmetry and conjugation make the least singular value on $x+i\Gamma$ even in $x$. Off-center minima occur in pairs and can set the instability threshold below the cost of reaching $i\Gamma$.

In Fig.~4(a,c), the largest displacement measures how far the perturbed spectrum extends from the nearest bare resonance. At $s=10^{-8}$, linear fits of $\ln S_{\max}$ versus $N$ over $2\le N\le9$ give slopes $0.393$, $0.262$ and $0.431$ for uniform feedback at $M=2,3,4$. These slopes describe a finite interval, whereas main-text Eq.~\MainEq{env_slope} gives the local slope of the band-center envelope. The slope ratio for $M=3$ relative to $M=2$ is close to $2/3$, consistent with losing one amplification stage. Fitting $\ln(\Delta E_{\rm bw}/s)$ over the same interval at $M=2$ gives a smaller slope of $0.221$. The largest displacement can occur inside the band. In Fig.~4(d) a one-to-one comparison with the leading Puiseux branches reveals deviations that a distance to the nearest bare resonance cannot resolve.

In Fig.~5 the bias establishes the reference spectrum of $H_b=H_M+bF(W_b)$~\cite{li2026_offed}. Let $\mathcal B$ denote a reference level or cluster, counting multiplicity. If $d(\lambda,H')=\min_{\mu\in\mathrm{spec}(H')}|\mu-\lambda|$, the mean displacement is
\begin{equation}
 D(\mathcal B,H')=\frac{1}{|\mathcal B|}\sum_{\lambda\in\mathcal B}d(\lambda,H').
 \label{eq:shift_distances}
\end{equation}

In Fig.~5(a) the $M$ copies of $E_m$ coincide. A common on-site potential shifts them together. The biased response in Fig.~5(b) concerns a single real branch at $m=\lfloor(N+1)/2\rfloor$, the larger real root for even $M$. At $M=3$, open circles, open squares, and filled stars denote $(W_b,W_s)=(J,I_N),(I_N,J)$ and $(J,J)$, respectively. Filled triangles denote $(I_N,I_N)$ at finite bias and open triangles the uniform zero-bias response. In Fig.~5(c) the reference cluster contains the $M$ roots nearest $E_m$. Its mean displacement retains correlations between the branches when the noise acts on all of them at once. More than one reference level may have the same nearest neighbor.

Each noise ensemble in Fig.~5(a)--(c) contains 200 independent realizations. For a cluster we first average the distances within each realization and then take the root mean square over the ensemble. This preserves the correlations among shifts produced by a common perturbation. The pointwise $95\%$ intervals use the 2.5th and 97.5th percentiles of bootstrap estimates obtained by resampling complete realizations. For the paired bias comparisons at $M=3$ in Fig.~5(b) and at each order in Fig.~5(c), both configurations see the same noise matrix in each pair. Resampling the pairs together preserves this correlation in the uncertainty of the SNR difference.

The basis of the perturbation matters. A shared on-site potential preserves the layer ordering. Dense Gaussian fluctuations of the site-to-site matrix elements include the reverse paths that connect the first layer to the last, as well as perturbations within the open cascade. At fixed noise per entry these perturbations differ in both spatial support and total strength.

Figure~5(d) isolates a single path. The perturbation $V=\eta(\mathsf E_{p,q}\otimes e_i e_j^T)$ takes amplitude from $(q,j)$ to $(p,i)$. The ordinate is $\Delta E_{\max}/t$ with $\Delta E_{\max}=\max_{\lambda\in\mathrm{spec}(H_b)}d(\lambda,H_b+V)$. It measures the largest change of a reference resonance in units of the mean hopping $t$. Figure~4(a,c) starts from the perturbed spectrum. After a collision the two directions can give different distances.

For $M=3$, $N=7$ and $b/t=10^{-9}$ in Fig.~5(d), the forward link gives only $\Delta E_{\max}/t=7.99\times10^{-22}$. This link can act on the spectrum through the bias loop. At $b=s=0$ it preserves block triangularity and leaves the spectrum unchanged. A terminal return closes the loop by itself.

\section{Feedback costs, collisions and noise on split resonances}
\begin{figure}[!ht]
\centering
\includegraphics[width=.90\textwidth]{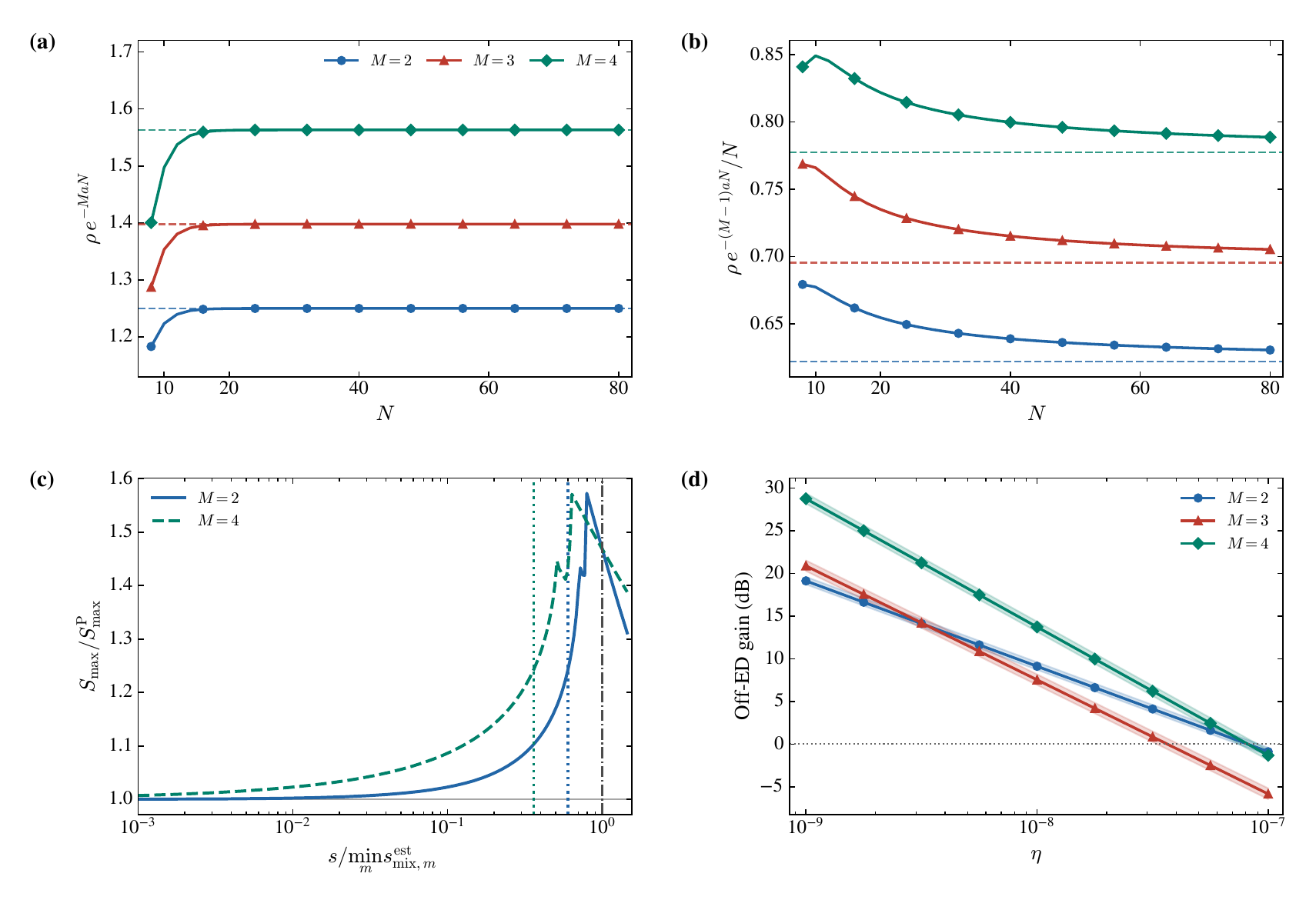}
\caption{Finite-size response at $t=g=1$, $\delta=0.5$. (a,b) Scaled feedback spectral radii at $\kappa_*=\xi/2$ for matched and mismatched broadband profiles. Dashed horizontal lines give $\mathcal L^M$ and $D_*\mathcal L^{M-1}$, respectively. A matched profile is $I_N$ at even order and $J$ at odd order. (c) Full-spectrum sensitivity relative to its leading prediction at $N=6$ under a positive uniform signal. The horizontal axis gives $s$ in units of the smallest half-spacing scale for that order. Colored dotted lines mark first collisions. The gray dash-dotted line at unity denotes the half-spacing estimate. (d) Biased minus zero-bias spectral SNR for the noise sweep of Fig.~5(c), with pointwise paired $95\%$ confidence intervals. The weak-bias crossover is a guide for isolated clusters.}
\label{fig:S1}
\end{figure}

At the target of Fig.~3(c), $t=g=1$, $\delta=0.5$, $\kappa_*=\xi/2$, $\zeta=\kappa_*+i\pi/2$ and $a=\xi-\kappa_*$. Write $D_*=(2t_{\rm eff}|\sinh\zeta|)^{-1}$ and $\rho=\rho(G_{1,M}W)$. Figure~\ref{fig:S1}(a,b) separates the contributions of the boundaries and the bulk. At $M=3$, matched feedback retains all three exponential stages, so $\rho e^{-3aN}$ approaches $\mathcal L^3$. Mismatched feedback retains two stages and a coherent sum over the chain, so $\rho e^{-2aN}/N$ approaches $D_*\mathcal L^2$ [main-text Eqs.~\MainEq{norm_prefactor}, \MainEq{radius_matched} and~\MainEq{radius_limits}]. The local left-end return $W=e_1e_1^T$ is consistent with the same two stages but has no sum over sites. Accordingly, $|b_1|e^{2aN}$ is nearly constant at $0.771$ for $N=16,30,60$.

At $N=48$ and $M=2,3,4$, the matched distributed and corner amplitudes are about $1.378$ and $1.465$ times the unrestricted radius at this target [main-text Eqs.~\MainEq{cost_ratios} and~\MainEq{cost_corner}]. For short chains the corner can instead require less amplitude. At $M=3$ the corner-to-distributed ratio is $0.862,1.150,0.973,1.114,1.024$ for $N=4,\ldots,8$. The three reversals show how strongly the finite-chain mode profiles affect the cost of an individual link.

A threshold for reaching $i\Gamma$ concerns a specified energy and an adjustable feedback phase. A collision instead requires two eigenvalues to meet as a real signal grows along a fixed feedback path. Their meeting point depends on the relative motion of the two branches. The radii alone contain no information about the directions in which the branches move.

For the collision problem set $b=0$. With $t=g=1$, $\delta=0.5$ and $W_s=I_N$, let $P(z,r)$ be the polynomial in main-text Eq.~\MainEq{collision_poly}. The double-chain discriminant is $\mathcal D_2(s)=\operatorname{disc}_z P(z,s)$. At order four both double-chain sectors enter the discriminant
\begin{equation}
 \label{eq:discriminants}
 \mathcal D_4(s)=\operatorname{disc}_z\!\left[P(z,\sqrt s)P(z,-\sqrt s)\right].
\end{equation}

The product is even in $\sqrt s$. A strictly positive zero of the discriminant signals a repeated root. For real $z$ the matrix $(zI_N-H_A)^T(zI_N-H_A)$ is positive semidefinite, so $P(z,-\sqrt s)$ cannot vanish at positive $s$. The real branches come entirely from the positive sector, which feels an effective return $\sqrt s$ in hopping units. A degeneracy away from the real axis could in principle occur earlier. The full discriminant in Eq.~\eqref{eq:discriminants} includes both sectors and their common roots. At $N=6$ the first such zeros are $1.8577184\times10^{-3}$ and $3.4511178\times10^{-6}$ at $M=2$ and 4, respectively. Both collisions involve the pairs $(1,2)$ and $(5,6)$ at $|\mathrm{Re}\,E|\simeq1.35154$. In each case four real eigenvalues form two conjugate pairs.

The ordering reverses at fixed total site count $MN=24$. For $(M,N)=(2,12)$ the first collision is at $s\simeq2.5096434\times10^{-6}$, below that for $(4,6)$. A longer chain allows more directional amplification per layer and has more closely spaced bare levels. Even at fixed $(4,6)$ the threshold changes to $6.49037\times10^{-6}$ for the matched single link $e_Ne_N^T$. A single link couples through the boundary weights of the modes. For even $M$, its leading splitting radius relative to that of the uniform return at the same $s$ is $w_{m,N}^{1/M}$, where $w_{m,N}$ is the probability on the last site of the normalized right state of chain $A$ (Appendix~B). The two signals retain the same exponential rate of spatial amplification, but these mode-dependent weights change the approach to a collision.

For the uniform return at $N=6$, the half-spacing scales of modes $m=2,5$ are $3.09\times10^{-3}$ at $M=2$ and $9.56\times10^{-6}$ at $M=4$. Both lie above the actual collision. At $M=4$, $s=3.16\times10^{-6}$, the response in Fig.~\ref{fig:S1}(c) already exceeds the leading $S_{\max}^{\rm P}=\max_m|A_mu_s|^{1/M}s^{1/M-1}$ by $22.1\%$. Hybridization with neighboring resonances affects the response before two eigenvalues coincide.

Although the negative sector at order four has no real root for $s>0$, it allows imaginary excursions beyond the single-chain periodic ellipse. At $(N,s)=(6,0.5)$ and $(12,0.1)$, $\max_j\mathrm{Im}\,E_j\simeq1.1190$ and $1.0047$, respectively, both above $2\delta=1$. The corresponding bulk limits are $1.3066$ and $1.1473$ (Appendix~C).

A bias changes the eigenvectors as well as the eigenvalues. A node of a bare standing wave can disappear when a return mixes that mode with its neighbors. Conversely, two signals that separately shift a resonance can cancel when they act on the same biased state.

For a nodal signal take $N=5$, $m=2$, $t=g=1$, $\delta=0.5$, $W_b=I_5$ and $W_s=P=e_3e_3^T$. The bare projection vanishes since $\sin(3q_m)=0$. For $p(z,s)=\det[zI_{MN}-H(b,s)]$, the signal changes a single matrix entry, making $p$ affine in $s$. At a simple biased root $\lambda$ this gives
\begin{equation}
 \label{eq:node_derivative}
 \left.\frac{dE}{ds}\right|_0=-\frac{p(\lambda,1)-p(\lambda,0)}{\partial_z p(\lambda,0)}
\end{equation}
in hopping units. At $b=10^{-8}$ the order-three and order-four roots $0.87061638$ and $0.89715543$ give slopes $-3.71949$ and $286.40238$, respectively. On the order-three branch write $D_W=\partial_sE|_{s=0}$. The uniform profile has $D_{I_5}\simeq1.53019\times10^5$. For $W=(P+aI_5)/(1+a)$, $D_W=(D_P+aD_{I_5})/(1+a)$ vanishes at $a=-D_P/D_{I_5}\simeq2.43074\times10^{-5}$ even though $u_s=a/(1+a)>0$.

At $M=3$, $N=8$ in Fig.~5(b), opposite bias projections place the two reference resonances on opposite sides of $E_4$. A positive uniform signal shifts both upward. The pairs $(I_N,I_N)$ and $(J,I_N)$ give $18.70$ and $18.67$~dB, respectively. The paired $95\%$ interval for the difference, $[-0.016,0.076]$~dB, includes zero, so the finite-signal SNRs are statistically unresolved.

With both profiles matched, the linearized real-branch SNR in Fig.~5(b) falls less than $0.001$~dB below $40$~dB at $M=2,3,4$ [main-text Eq.~\MainEq{finite_matched}]. The layer weights determine this small deficit. As $b/g$ grows, weight moves away from the first layer. At $b=g$ each layer carries the fraction $1/M$, so only this fraction of the maximal real-branch SNR survives. At the weak bias of Fig.~5(b), $(I_N,J)$ at $M=3$ also comes close to the ceiling because the signal connects the two occupied boundaries. On a nonreal branch the relative phases within the first layer give an additional factor $|v^Tv|/(v^\dagger v)$ for matched profiles [main-text Eq.~\MainEq{complex_matched}]. Destructive interference can then remove the entire first-order response while leaving the noise floor finite.

Figure~\ref{fig:S1}(d) and Table~\ref{tab:gain} show the difference in dB between the biased and zero-bias spectral SNRs of Fig.~5(c). For separate shifts in an isolated cluster, the weak-bias approximation predicts a loss of the bias advantage below $x_c$. Unequal branch responses at finite bias can move this crossing. A uniform return at odd order couples opposite skin profiles poorly. This lowers $x$ and explains the larger loss at $M=3$ at the high-noise end of the interval.

\begin{table}[!ht]
\caption{Spectral gain in dB for Fig.~5(c), with pointwise paired $95\%$ confidence intervals. The weak-bias estimate is $x_c=c_M^{-M/(M-1)}$.}
\label{tab:gain}
\begin{ruledtabular}
\begin{tabular}{cccc}
$M$ & $x_c$ & $\eta=10^{-9}$ & $\eta=10^{-7}$\\
\hline
2 & 1.2533 & $19.12\ [18.71,19.60]$ & $-0.88\ [-1.30,-0.40]$\\
3 & 1.1795 & $20.87\ [20.28,21.52]$ & $-5.83\ [-6.44,-5.17]$\\
4 & 1.1394 & $28.74\ [28.18,29.38]$ & $-1.32\ [-1.88,-0.68]$\\
\end{tabular}
\end{ruledtabular}
\end{table}

In the upper panel of Table~\ref{tab:ind_sim}, $t=g=1$, $\delta=0.5$, $b=0$ and $W_s=I_N$. The disorder medians in Tables~\ref{tab:ind_sim} and~\ref{tab:assign} use 200 disorder realizations per order. The disorder scale $\alpha_c=r_m^{(s)}\sqrt{2(N+1)}$ makes the single-layer root-mean-square (RMS) detuning equal to the clean splitting radius for this nonzero mode. Here $D_{{\rm sig},r}$ is the change in the cluster originating at $E_m$ when the signal is added to the same disordered system in realization $r$ [Eq.~\eqref{eq:shift_distances}]. Shared disorder leaves the near-resonance condition intact. Independent layer potentials separate the poles and suppress the normalized displacement most strongly at high order.

Near $\alpha_c$, two disordered reference levels can lie closest to the same shifted resonance. Requiring distinct partners raises the median at $M=4$ by $6.6\%$ [Table~\ref{tab:assign}]. Neither distance identifies the continuous history of each branch. A separate limitation concerns the clean residues in main-text Eq.~\MainEq{independent_sec}. At $M=4$, $\alpha=5\alpha_c$, one disorder configuration yields four real roots in the full cluster but two real roots and a conjugate pair in the reduced theory. Small corrections to the residues can change the character of a near-collision.

\begin{table}[!ht]
\caption{Upper panel, median normalized signal shift under independent disorder ($N=6$, $m=3$, $s=10^{-12}$). For common disorder the median is 1.000 except at $M=4$ for $5\alpha_c$ and $10\alpha_c$ (0.999 and 0.991). Lower panel, separate and simultaneous SNRs in dB ($N=4$, $m=2$, $s=10^{-7}$, $\eta=10^{-9}$) for $b=10^{-5}$ (Off) and $b=0$ (At). Parentheses give the total-shift ratio.}
\label{tab:ind_sim}
\begin{ruledtabular}
\begin{tabular}{cccccc}
\multicolumn{6}{c}{Independent layers, $\operatorname{median}_r[D_{{\rm sig},r}/r_m^{(s)}]$} \\
$M$ & $\alpha_c$ & $0.1\alpha_c$ & $1.0\alpha_c$ & $5.0\alpha_c$ & $10.0\alpha_c$ \\
\hline
2 & $1.85\times10^{-5}$ & 0.950 & 0.612 & 0.189 & 0.097 \\
3 & $1.09\times10^{-3}$ & 0.953 & 0.654 & 0.066 & 0.016 \\
4 & $1.85\times10^{-2}$ & 0.937 & 0.531 & 0.030 & 0.0030 \\
\hline
\multicolumn{6}{c}{Simultaneous vs.\ separate global noise at $\eta=10^{-9}$ (dB)} \\
$M$ & $20\log_{10}x$ & At sep & Off sep & Off sim & At diff proxy (At tot) \\
\hline
2 & 40.00 & 21.18 & 40.30 & 40.34 & 40.32 (46.34) \\
3 & 32.88 & 11.81 & 32.69 & 32.74 & 32.70 (42.24) \\
4 & 40.00 & 10.68 & 39.42 & 39.49 & 39.45 (51.50) \\
\end{tabular}
\end{ruledtabular}
\end{table}
The lower panel of Table~\ref{tab:ind_sim} concerns $t=g=1$, $\delta=0.5$ and $W_b=W_s=I_N$. Let $\mathcal B_u$ be the $M$ roots of $H_{b,u}=H_b+uF(W_s)$ nearest $E_m$, counting multiplicity. The signal displacement is $D_{\rm sig}=D(\mathcal B_0,H_{b,s})$. The noise floor is the RMS of $D(\mathcal B_u,H_{b,u}+\Omega)$, with $u=0$ for separate perturbations and $u=s$ for noise acting on the signal-split spectrum. Under bias the two SNRs differ by at most $0.07$~dB because the bias already resolves the cluster. At zero bias the signal itself separates the branches and changes their response to noise.

At zero bias the local slope of an isolated $M$th-root branch corresponds to a displacement $D_{\rm sig}/M$ to leading order [main-text Eq.~\MainEq{sim_noise_c}]. With the simultaneous noise floor, this ratio (At diff proxy) lies $20\log_{10}M$~dB below the total-displacement ratio (At tot) by definition. It agrees with the separate biased SNR within $0.04$~dB here. The factor $M$ comes from the fractional power of the displacement, $s\,\partial_s(s^{1/M})=s^{1/M}/M$ for $s>0$. A cluster-averaged displacement does not give the differential response of a specified branch.

\begin{table}[!ht]
\caption{Assignment dependence of the normalized medians in Table~\ref{tab:ind_sim} (upper panel). Nearest allows several reference levels to share a shifted resonance. Bijective denotes the least total displacement with a distinct partner for each of the $M$ levels.}
\label{tab:assign}
\begin{ruledtabular}
\begin{tabular}{cccccc}
$M$ & Assignment & $0.1\alpha_c$ & $\alpha_c$ & $5\alpha_c$ & $10\alpha_c$\\
\hline
2 & Both & 0.9502 & 0.6121 & 0.1888 & 0.09698\\
3 & Nearest   & 0.9527 & 0.6542 & 0.06635 & 0.01623\\
3 & Bijective & 0.9618 & 0.6672 & 0.06635 & 0.01623\\
4 & Nearest   & 0.9366 & 0.5305 & 0.03030 & 0.002975\\
4 & Bijective & 0.9508 & 0.5654 & 0.03030 & 0.002975\\
\end{tabular}
\end{ruledtabular}
\end{table}

\renewcommand{\bibsection}{\par\medskip\noindent\textbf{References}\par\nobreak}
\bibliography{references}